\documentclass{article}
\usepackage{color, xcolor, colortbl}
\usepackage{booktabs,tabularx}
\usepackage{graphicx,epstopdf}
\usepackage{geometry}
\usepackage{enumerate}
\usepackage{amsmath,amssymb,amsthm}
\usepackage{algorithm}
\usepackage{algorithmic}
\usepackage{caption}
\usepackage{array}
\usepackage{bm}
\usepackage{appendix}
\usepackage{multirow}
\usepackage{braket}
\usepackage[english]{babel}
\usepackage{aliascnt}
\usepackage{hyperref}
\usepackage[capitalize]{cleveref}
\usepackage[sort&compress,square,numbers]{natbib}
\usepackage{adjustbox}
\usepackage{xspace}
\usepackage[roman]{complexity}
\usepackage{soul}
\usepackage{tikz}
\usepackage{rotating}
\usepackage{setspace}
\usepackage{fancyhdr}
\usepackage{float}
\usepackage{placeins}
\usepackage{subfig}
\makeatletter
\renewcommand{\paragraph}{\@startsection{paragraph}{4}{\z@}%
    {.8ex \@plus .3ex \@minus .2ex}%
    {-1em}%
    {\normalfont\normalsize\bfseries}}
\makeatother

\usepackage{authblk}

\newcommand{\norm}[1]{\left\lVert#1\right\rVert}

\newcommand{\dd}{\,\mathrm{d}}
\newcommand{\Or}{\mathcal{O}}

\renewcommand{\Re}{\operatorname{Re}}

\theoremstyle{plain}

\newtheorem{thm}{\protect\theoremname}

\crefname{thm}{Theorem}{Theorems}
\Crefname{thm}{Theorem}{Theorems}

\newaliascnt{lemma}{thm}
\newtheorem{lemma}[lemma]{\protect\lemmaname}
\aliascntresetthe{lemma}

\newaliascnt{prop}{thm}
\newtheorem{prop}[prop]{\protect\propositionname}
\aliascntresetthe{prop}
\crefname{prop}{Proposition}{Propositions}
\Crefname{prop}{Proposition}{Propositions}

\newaliascnt{cor}{thm}

\aliascntresetthe{cor}

\newaliascnt{rem}{thm}

\aliascntresetthe{rem}

\newaliascnt{assumption}{thm}

\aliascntresetthe{assumption}

\newaliascnt{defn}{thm}

\aliascntresetthe{defn}

\newaliascnt{notation}{thm}

\aliascntresetthe{notation}

\newaliascnt{fact}{thm}

\aliascntresetthe{fact}

\theoremstyle{definition}

\crefname{problem}{Problem}{Problems}
\Crefname{problem}{Problem}{Problems}
\theoremstyle{plain}

\providecommand{\definitionname}{Definition}
\providecommand{\assumptionname}{Assumption}
\providecommand{\corollaryname}{Corollary}
\providecommand{\lemmaname}{Lemma}
\providecommand{\propositionname}{Proposition}
\providecommand{\remarkname}{Remark}
\providecommand{\theoremname}{Theorem}

\colorlet{ink}{black!80!blue}
\colorlet{slate}{black!62!blue!70!gray}
\colorlet{rulegray}{gray!38!white}
\colorlet{column}{teal!80!black}
\colorlet{columnbg}{teal!9!white}
\colorlet{row}{blue!58!black}
\colorlet{rowbg}{blue!6!white}
\colorlet{swapcolor}{orange!70!black}
\colorlet{swapbg}{orange!12!white}
\colorlet{lcubg}{gray!10!white}

\title{How continuum analysis guides circuit design \\for quantum chemistry}
 \author[1,2]{Di Fang}
 \author[1,2,3]{Yu Tong}

 \affil[1]{Department of Mathematics, Duke University}
 \affil[2]{Duke Quantum Center, Duke University}
\affil[3]{Department of Electrical and Computer Engineering, Duke University}

\date{}

\begin{document}
\maketitle

\begin{abstract}
Estimating the electronic ground-state energy is a central problem in quantum chemistry. The efficiency of quantum algorithms for this task is typically measured by how their gate complexity scales with the target precision $\epsilon$, the number of electrons $\eta$,
and the number of one-particle basis functions $M$. We develop a quantum algorithm that achieves the Heisenberg scaling of $1/\epsilon$ up to logarithmic factors, with only polylogarithmic dependence on $M$. 
It also achieves the best known scaling in the number of electrons. In particular, for neutral systems with uniformly separated nuclei of bounded charge, we achieve a subquadratic end-to-end gate complexity of $\widetilde{\Or}(\eta^{5/3}/\epsilon)$, even after accounting for both finite-domain and basis-set errors. Our algorithm is inspired by the continuum analysis of many-body Coulomb systems. A key observation is that, despite the Coulomb singularity, low total energy imposes a quantitative constraint on the kinetic energy. This motivates us to suppress high-energy contributions to the trial state by filtering according to the kinetic energy alone, an operation that can be implemented efficiently in the momentum basis. 
We show that the continuum estimates underlying this approach remain valid upon discretization, with constants independent of the basis size. More broadly, our work illustrates how mathematical insights into the physics of continuum systems can be translated into computational advantages in quantum circuit design.
\end{abstract}

\tableofcontents

\section{Introduction}

Quantum chemistry is widely regarded as one of the most promising applications of quantum computing. Computing the electronic ground-state energy is a central task on both classical and quantum computers. Together with the nuclear repulsion, this energy determines the potential energy surface, which is fundamental to understanding molecular structures and chemical reactions. Recent years have witnessed remarkable advances in quantum circuit design for chemistry in both first quantization~\cite{Wiesner1996,AbramsLloyd1997,Zalka1998,KassalJordanLoveMohseniAspuru-Guzik2008,TolouiLove2013,KivlichanWiebeBabbushEtAl2017,BabbushBerrySandersKivlichanSchererWeiLoveAspuru-Guzik2017,BerryKieferovaSchererEtAl2018,BabbushBerryMcCleanNeven2019,SuBerryWiebeRubinBabbush2021,ChildsLengEtAl2022,BabbushHugginsBerryUngZhaoEtAlBaczewskiLee2023,GeorgesBotheSunderhaufEtAl2025,HugginsLeimkuhlerStetinaWhaley2025,BerryWanBaczewskiEklundTikkuEtAl2026,EklundTikkuSinnottHugginsLowEtAl2026,DutkiewiczWhiteLowDePrinceHarriganEtAl2026,KhattarRubinGidneyBroughtonLowBabbush2026} and second quantization~\cite{AspuruGuzikDutoiLoveHead-Gordon2005,BabbushBerryDominicKivlichanWeiLoveAspuru-Guzik2016,BabbushWiebeMcCleanMcClainNevenChan2018,KivlichanMcCleanWiebeGidneyAspuru-GuzikChanBabbush2018,BabbushGidneyBerryWiebeEtAl2018,BerryGidneyMottaMcCleanBabbush2019,MottaYeMcCleanLiEtAl2021,LeeBerryGidneyHugginsMcCleanEtAl2021,LowKingBerryHanDePrinceEtAl2025,LiuZhuLowLinYang2025,GuKemenyYelinLukin2026,GuntherHarrow2026}, as well as increasingly sophisticated resource estimates for applications in chemistry and materials science~\cite{McCleanBabbushLoveAspuru-Guzik2014,ReiherWiebeSvoreWeckerTroyer2017,KivlichanGidneyBerryWiebeEtAl2020,VonBurgLowHaenerSteigerReiherEtAl2021,DelgadoCasaresDosReisShokrianZiniCamposEtAl2022,ShokrianZiniDelgadoDosReisMorenoCasaresMuellerEtAl2023,BabbushHugginsBerryUngZhaoEtAlBaczewskiLee2023,BerryRubinElnabawyEtAl2024,RubinBerryKononovEtAlLeeNevenBabbushBaczewski2024,DaJornadaLostaglioPallisterSahinogluSeetharam2025,PocrnicLoaizaArrazolaWiebeMotlagh2026,DutkiewiczWhiteLowDePrinceHarriganEtAl2026,PathakKononovBaczewski2026,MantillaCalderonGonthierZookEtAl2026}.

For any ground state energy estimation algorithm, a central question is
how many gates it takes to estimate this energy to accuracy $\epsilon$. For a fixed basis, quantum algorithms can achieve the Heisenberg scaling of $1/\epsilon$ up to logarithmic factors~\cite{LinTong2020,LinTong2022,DongLinTong2022,GeTuraCirac2019,BabbushGidneyBerryWiebeEtAl2018,BerryGidneyMottaMcCleanBabbush2019,DingLin2023,JefferyWitteveen2026,martyn2021grand}. The physical quantity of interest, however, is the ground-state energy of the (continuum) Coulomb Hamiltonian. The basis size must therefore be chosen according to the target accuracy $\epsilon$. Here the Coulomb singularity enters the computational cost twice.
First, the operator norm of even a single Coulomb interaction grows polynomially in $M$ at fixed volume, where $M$ is the number of one-particle plane waves. Despite this difficulty, remarkable advances in first-quantized quantum algorithms have enabled ground-state energy estimation with gate complexity sublinear in $M$~\cite{BabbushBerryMcCleanNeven2019,SuBerryWiebeRubinBabbush2021,DutkiewiczWhiteLowDePrinceHarriganEtAl2026}.
Second, the singularity limits how fast the energy converges with $M$. Recent work~\cite{FangZhang2026,BerryTikkuSimonBabbush2026} establishes an $\Or(M^{-1})$ bound on the ground-state energy error for the plane-wave discretization at fixed volume. This rate is sharp even for a single electron~\cite{FangZhang2026,Dupuy2019PlaneWaveCoulomb}. Thus, $M$ may have to grow at least as $1/\epsilon$. Consequently, even a sublinear polynomial dependence on $M$ introduces an additional polynomial dependence on $1/\epsilon$, and the Heisenberg scaling is lost in the resulting end-to-end gate complexity bounds.

Recently, one of the authors developed the first quantum algorithm for many-body Coulomb dynamics with a gate count only polylogarithmic in $M$~\cite{Fang2026}. By using this algorithm as a subroutine in quantum phase estimation, the improvement in basis-size dependence carries over directly to ground-state energy estimation. For molecules with $\eta$ electrons and fixed nuclei, the resulting end-to-end gate complexity is $\widetilde{\Or}(\eta^5/\epsilon)$, retaining the Heisenberg scaling up to logarithmic factors even after accounting for all spatial discretization errors. This improves upon previous state-of-the-art end-to-end gate complexity bounds in both the system size and the target precision~\cite{FangZhang2026,Fang2026}.
However, when $M$ and $\eta$ are treated as independent parameters, the state-of-the-art algorithm based on sum-of-squares spectral amplification~\cite{DutkiewiczWhiteLowDePrinceHarriganEtAl2026} achieves a remarkably favorable dependence on the electron number, with a gate cost of $\widetilde{\Or}((\eta^2 M^{1/2}+\eta^{5/2}M^{1/3})/\epsilon)$ at fixed volume (see~\cref{tab:gse-comparison}).

The basis improvement in ground-state energy estimation in~\cite{Fang2026} comes entirely from faster time evolution. The circuit must accurately propagate \emph{every} initial state, including wave packets concentrated near a collision on the smallest length scale resolved by the basis. 
By the uncertainty principle, however, such strong localization requires a large kinetic energy.
This observation suggests a different approach when we are interested only in the low-energy properties.
This raises the main question:
\begin{center}
\emph{Can we exploit the low-energy structure of continuum Coulomb systems to estimate the ground-state energy directly, with improved particle-number dependence and polylogarithmic scaling in the basis size?}
\end{center}

We answer this question affirmatively. For $\eta$ electrons with fixed nuclei, we obtain a gate count of $\widetilde{\Or}(\eta^{10/3}  \polylog(M) /\epsilon)$. For neutral systems with separated nuclei, the bound improves to $\widetilde{\Or}(\eta^2  \polylog(M) /\epsilon)$. By further exploiting fermionic antisymmetry directly in the circuit design, we achieve a subquadratic gate count of $\widetilde{\mathcal O}(\eta^{5/3}\operatorname{polylog}(M)/\epsilon)$ for these systems in the full fermionic space. Our approach also applies to general systems of $N$ moving particles, including coupled electron-nuclear systems, with a gate count of $\widetilde{\Or}(N^4  \polylog(M) /\epsilon)$. 
Remarkably, even after accounting for both finite-domain and finite-basis errors, all these bounds retain their respective particle-number dependence and the Heisenberg scaling up to logarithmic factors.
The gate count comparison is summarized in \cref{tab:gse-comparison}.

\begin{table*}[htbp]
\centering
\small
\setlength{\tabcolsep}{5pt}
\resizebox{\linewidth}{!}{%
\begin{tabular}{@{}lcc@{}}
\hline\hline
Algorithm & Gate count with basis size $M$ & End-to-end gate count \\
\hline
Real-space Trotter (second quantization)~\cite{LowSuTongTran2023}
& $\widetilde{\Or}\left(
\frac{\eta^{2/3}M^{4/3}+M^{5/3}}{\epsilon}
(M/\epsilon)^{o(1)}
\right)$
& --- \\[5pt]

Atomic-orbital Trotter (second quantization)~\cite{GuntherHarrow2026}
& $\widetilde{\Or}\left(
\frac{M^{5/3}}{\epsilon}(M/\epsilon)^{o(1)}
\right)$ $\quad(M\asymp\eta)$
& --- \\[5pt]
\hline

$p$-th order Trotter~\cite{FangZhang2026,ChildsSuTranEtAl2020}
& $\widetilde{\Or}_p\left(
\frac{\eta^3M^{1/3}}{\epsilon}
+\frac{\eta^{1+2/p}M^{2/3+1/(3p)}}{\epsilon^{1+1/p}}
\right)$
& $\widetilde{\Or}_p\left(
\eta^{11/2+17/(4p)}\epsilon^{-5/3-4/(3p)}
\right)$ \\[5pt]

Qubitization~\cite{LowChuang2019,SuBerryWiebeRubinBabbush2021}
& $\widetilde{\Or}\left(
(\eta^2M^{2/3}+\eta^3M^{1/3})/\epsilon
\right)$
& $\widetilde{\Or}\left(\eta^{13/2}\epsilon^{-5/3}\right)$ \\[5pt]

SOS spectral amplification~\cite{DutkiewiczWhiteLowDePrinceHarriganEtAl2026} (assumptions see caption)
& $\widetilde{\Or}\left(
(\eta^2M^{1/2}+\eta^{5/2}M^{1/3})/\epsilon
\right)$
& $\widetilde{\Or}\left(\eta^{43/8}\epsilon^{-3/2}\right)$ \\[5pt]

Interaction picture~\cite{BabbushBerryMcCleanNeven2019,SuBerryWiebeRubinBabbush2021}
& $\widetilde{\Or}\left(\eta^3M^{1/3}/\epsilon\right)$
& $\widetilde{\Or}\left(\eta^{21/4}\epsilon^{-4/3}\right)$ \\[5pt]

High-order Trotter with QFMM~\cite{BerryWanBaczewskiEklundTikkuEtAl2026}
& $\widetilde{\Or}\left(
\frac{\eta^{5/3}M^{1/3}+\eta M^{2/3}}{\epsilon}
(\eta M/\epsilon)^{o(1)}
\right)$
& --- \\[5pt]

Continuum-inspired interaction picture~\cite{Fang2026}
& $\widetilde{\Or}\left(\eta^5\epsilon^{-1}\polylog(M)\right)$
& $\widetilde{\Or}\left(\eta^5\epsilon^{-1}\right)$ \\[5pt]
\hline

\textbf{This work (general; \cref{thm:cayley})}
& {\boldmath $\widetilde{\Or}\left(
\eta^{10/3}\epsilon^{-1}\polylog(M)
\right)$}
& {\boldmath $\widetilde{\Or}\left(
\eta^{10/3}\epsilon^{-1}
\right)$} \\[5pt]

\textbf{This work (neutral, separated nuclei; \cref{thm:cayley})}
& {\boldmath $\widetilde{\Or}\left(
\eta^2\epsilon^{-1}\polylog(M)
\right)$}
& {\boldmath $\widetilde{\Or}\left(
\eta^2\epsilon^{-1}
\right)$} \\[5pt]

\textbf{This work (neutral, separated nuclei; \cref{thm:fc})}
& {\boldmath $\widetilde{\Or}\left(
\eta^{5/3}\epsilon^{-1}\polylog(M)
\right)$}
& {\boldmath $\widetilde{\Or}\left(
\eta^{5/3}\epsilon^{-1}
\right)$} \\[2pt]

\hline\hline
\end{tabular}%
}
\caption{Gate complexity of first- and second-quantized state-of-the-art quantum algorithms for ground-state energy estimation with $\eta$ electrons and fixed nuclei. Here $M$ denotes the number of one-particle basis functions and $\epsilon$ is the target precision. The middle column gives the grid and plane-wave bounds at fixed simulation volume. The atomic-orbital bound assumes a fixed number of localized orbitals per nucleus. The last column accounts for both finite-domain and basis-set errors. 
A dash indicates that, to our knowledge, no comparable end-to-end bound is available.
We assume a prepared trial state with constant ground-state overlap and constant success probability. The first two rows use phase estimation with the cited simulation algorithms. For real-space Trotter, we assume that the external potential in~\cite[Eq.~(147)]{LowSuTongTran2023} is $\Or(\eta^{2/3}M^{1/3})$ on the grid. For prior plane-wave algorithms, we assume charge neutrality and use the spatial discretization estimates in~\cite{FangZhang2026}. The SOS bound assumes charge neutrality, bounded nuclear charges, extensive Hartree-Fock energy and an extensive nuclear contribution to the SOS shift at fixed spatial resolution~\cite[Sec.~III]{DutkiewiczWhiteLowDePrinceHarriganEtAl2026}. Our general fermionic result assumes $Z_{\rm tot}=\Or(\eta)$, while the last two rows further assume charge neutrality, bounded nuclear charges and a uniform lower bound on the internuclear distances. The last row uses the full fermionic space as in \cref{thm:fc}. Here $\widetilde{\Or}(g)=\Or(g\,\polylog(g))$.}
\label{tab:gse-comparison}
\end{table*}

Although ground-state energy estimation requires access only to
the low-lying spectrum of the Hamiltonian, many quantum algorithms
require rescaling its entire spectrum to fit within a fixed interval.
For instance, block encoding requires normalizing the Hamiltonian
so that its spectrum lies in $[-1,1]$, whereas quantum phase
estimation typically requires choosing a time step sufficiently
small to avoid phase wrapping over the entire spectrum.
In both cases, a larger spectral width leads to a finer resolution
requirement for distinguishing nearby energies and hence a higher
computational cost that depends on the entire spectral width.
A natural idea is to filter out the high-energy components of the
initial state before performing energy estimation. However, this
approach faces an apparent circularity: constructing a spectral
filter of the Hamiltonian typically requires rescaling its entire
spectrum to a bounded interval, thereby reintroducing the very
dependence on the spectral width that we wish to avoid.

Our key insight is that we can break this circularity by filtering
according to the kinetic energy alone, an operation that can be
implemented efficiently in the momentum basis. Why should such
a filter be effective when the kinetic and potential operators
do not commute and the Coulomb potential is unbounded? The answer
comes from the continuum analysis of Coulomb systems. We exploit
quantitative estimates relating the kinetic energy to the total
energy, to design a circuit that suppresses unwanted high-energy
contributions while preserving the low-energy signal, with
guarantees independent of the basis size $M$.

Our starting point is to ask whether we can detect an eigenvalue of $H=A+B$ by transforming $A$ and $B$ separately. This leads to our first ingredient, \emph{Cayley splitting}. Given a trial energy $E$, we apply the Cayley transform (defined in \cref{eq:def_caylay_transform}), a spectral transformation that maps a Hermitian operator to a unitary operator, with the energy scale $b>0$ separately to $A-EI$ and $B$, and denote the product of the resulting unitaries by $U_E$. 
Both factors are easy to implement since they are diagonal in the momentum and position bases, respectively. Remarkably, even when $A$ and $B$ do not commute, the two factors exhibit \emph{exact phase cancellation}, in the sense that $U_E$ has eigenvalue $1$ if and only if $E$ is an eigenvalue of $H$.

The ground-state energy is thus the smallest $E$ for which $U_E$ has eigenphase zero. To locate this energy, we employ our second ingredient, \emph{fuzzy bisection}~\cite{LinTong2020,DongLinTong2022}. In each round, we use quantum eigenvalue transformation of unitary matrices (QET-U)~\cite{DongLinTong2022} to detect spectral weight near eigenphase zero after kinetic filtering.

The exact cancellation holds for any choice of the energy scale $b>0$ in the Cayley transforms. The query complexity, however, is $\Or(b/\epsilon)$ for constant ground-state overlap. How small can we choose $b$ while still reliably resolving the low-lying spectrum? In particular, can we achieve a gate complexity that depends only polylogarithmically on the basis size $M$?
This brings us to the third ingredient, the \emph{mathematical and physical structure of continuum Coulomb systems}. 
Our key observation is that although the Coulomb potential is unbounded, we can use the many-body Coulomb-Hardy inequality~[\citenum{FangWuSoffer2025}, \citenum{FangZhang2026}] to control its action on any state in the Hamiltonian domain in terms of the full Hamiltonian.
The resulting bound grows polynomially with the number of particles and determines our choice of $b$. By exploiting fermionic antisymmetry, we establish a sharper version of the many-body Coulomb-Hardy inequality (see \cref{lem:fermionic-hardy}), further improving the particle-number dependence of $b$. For neutral systems with separated nuclei, stability of matter and electrostatic screening~\cite{DysonLenard1967,LiebThirring1975} allow us to choose $b$ linear in $\eta$, even though the number of interactions grows quadratically.
Crucially, we show that these continuum estimates carry over to the discretized Hamiltonian with the same particle-number dependence and \textit{with constants independent of the basis size $M$}. Thus, although the operator norm of the discretized Coulomb potential grows polynomially with $M$, the energy scale $b$ required by our algorithm does not.

\subsection{Problem Setup}

We consider a system of $\eta$ electrons interacting with $N_{\rm nuc}$ fixed nuclei at positions $R_\kappa\in\mathbb R^3$ with positive integer charges $Z_\kappa$. In atomic units, the electronic Hamiltonian in the Born-Oppenheimer approximation is given by
\begin{equation}\label{eq:continuum-hamiltonian}
    H = A+B=-\frac12\sum_{i=1}^{\eta}\Delta_{x_i}+V(x),
    \quad
    V(x)=\sum_{1\leq i<j\leq\eta}\frac{1}{|x_i-x_j|}
    -\sum_{i=1}^{\eta}\sum_{\kappa=1}^{N_{\rm nuc}}
    \frac{Z_\kappa}{|x_i-R_\kappa|},
\end{equation}
where $x=(x_1,\ldots,x_\eta)\in\mathbb R^{3\eta}$. We write $Z_{\rm tot}=\sum_\kappa Z_\kappa$ for the total nuclear charge. A neutral system has $Z_{\rm tot}=\eta$. Our algorithm also applies to general many-body Coulomb systems of $N$ moving particles, including coupled electron-nuclear systems with $N=\eta+N_{\rm nuc}$. 
We impose bosonic symmetry or fermionic antisymmetry within each species of identical particles, with no symmetry constraints on distinguishable particles. For fixed nuclei, we restrict to the fermionic subspace of the electrons.

We work in the first-quantized plane-wave representation
(see, e.g.,~\cite{BabbushBerryMcCleanNeven2019,SuBerryWiebeRubinBabbush2021,DutkiewiczWhiteLowDePrinceHarriganEtAl2026,FangZhang2026,BerryTikkuSimonBabbush2026}).
We consider a periodic box of side length $\ell$, with
$M=(2m+1)^3$ plane waves per particle and momentum cutoff
$\Lambda_m=2\pi(m+1)/\ell$.
In this work, we adopt a Fourier pseudospectral discretization
so that the kinetic and potential operators are diagonal in
the momentum and position bases, respectively.
The discretized Hamiltonian takes the form
\begin{equation}\label{eq:cayley-grid-H}
    H_M=A_M+B_M,\quad
    B_M=\mathcal F^\dagger(V_{\rm grid}+sI)\mathcal F,
\end{equation}
where $A_M$ is the kinetic energy operator diagonal in the plane-wave basis, $V_{\rm grid}$ is the Coulomb potential evaluated on the position grid, and $\mathcal F$ is the quantum Fourier transform (QFT) from momentum to position. Details of the spatial discretization are given in \cref{sec:cayley-phases}.
By default, we take $s=0$. For neutral systems with well-separated fixed nuclei, we obtain an improved gate bound by adding back the nuclear repulsion as a scalar energy shift, motivated by the stability of matter (see \cref{sec:energy-scale-from-continuum,sec:comparison_of_spectral_weights}). This shift is subtracted classically at the end to obtain the electronic ground-state energy, or can be kept if the target is the potential energy surface.
For these systems, the improved gate bound also requires $\Lambda_m\geq C_{\rm grid}\eta^4$, a condition automatically satisfied when we choose the momentum cutoff to control the spatial discretization error (see \cref{eq:cayley-spatial-choice}).

Our goal is to estimate the lowest eigenvalue $E_M$ of $H_M$ in the prescribed symmetry sector. Given $\epsilon>0$, we seek an estimate $\widehat E$ satisfying
\begin{equation}
    |\widehat E-E_M|\leq\epsilon
\end{equation}
with probability at least $2/3$.
Taking the median of independent estimates reduces the failure probability to $\delta$ with a multiplicative overhead of $\Or(\log(1/\delta))$.

Here we assume access to copies of a normalized trial state $\psi_{\rm trial}$ with constant overlap with the ground space of $H_M$. In practice, it has been shown that a large overlap can oftentimes be achieved using methods such as DMRG~\cite{BerryTongKhattarEtAl2025}. No lower bound on the spectral gap is required.

\subsection{Main Results}

We construct a quantum algorithm based on the Cayley transform and show that the same algorithm can exploit the low-energy structure of many-body Coulomb systems to improve the particle-number dependence while retaining polylogarithmic dependence on the basis size $M$.

We consider three cases. Case~1 covers general Coulomb systems of $N$ moving particles, including electrons and nuclei, with bounded charges and masses. In Case~2, we consider $\eta$ fermionic electrons with fixed nuclei and $Z_{\rm tot}=\Or(\eta)$, and exploit fermionic antisymmetry to improve the particle-number dependence. In Case~3, we obtain a further improvement for charge-neutral systems with bounded nuclear charges and a minimum internuclear distance $d>0$ independent of $\eta$.

\begin{thm}[Ground-state energy estimation via the Cayley splitting]
\label{thm:cayley}
Let $\ell\geq1$, $m\geq1$ and $0<\epsilon<1/2$.
Let $P_0$ be the orthogonal projector onto the ground space of $H_M$ in the prescribed symmetry sector.
Given copies of a normalized trial state $\psi_{\rm trial}$ in this sector satisfying $\norm{P_0\psi_{\rm trial}}\geq\gamma$ for a known constant $\gamma>0$, our algorithm estimates $E_M$ to additive error $\epsilon$ with probability at least $2/3$.
The number of one- and two-qubit gates is
\begin{equation}\label{eq:cayley-gates}
\begin{cases}
    \Or\!\left(\dfrac{N^4}{\epsilon}
    \polylog\dfrac{2NM}{\epsilon}\right)
        & \text{for general Coulomb systems},\\[6pt]
    \Or\!\left(\dfrac{\eta^{10/3}}{\epsilon}
    \polylog\dfrac{2\eta M}{\epsilon}\right)
        & \text{for fermionic electrons with fixed nuclei},\\[6pt]
    \Or\!\left(\dfrac{\eta^2}{\epsilon}
    \polylog\dfrac{2\eta M}{\epsilon}\right)
        & \text{for neutral systems with separated fixed nuclei}.
\end{cases}
\end{equation}
\end{thm}
To understand the gate complexity in \cref{eq:cayley-gates}, we consider separately the query complexity and the gate cost per query. The query complexity is determined by the energy scale $b$ in the two Cayley transforms. For constant initial overlap, our algorithm requires $\Or(b/\epsilon)$ controlled applications of the product of two Cayley transforms and its adjoint in total. The continuum estimates in \cref{sec:energy-scale-from-continuum} and their discrete counterparts in \cref{app:cayley} allow us to choose $b$ of order $N^3$, $\eta^{7/3}$ and $\eta$ in the three cases, respectively, \emph{independently of the basis size $M$} (see \cref{eq:cayley-parameters}).

We next consider the gate cost per query. A direct evaluation of the Coulomb potential would require summing $\Or(N^2)$ pair interactions for general systems and $\Or(\eta^2)$ for fixed nuclei. By employing the fast multipole methods~\cite{BerryWanBaczewskiEklundTikkuEtAl2026},
we reduce the gate cost per query to be nearly linear in the
particle number (see \cref{sec:cayley-circuit}).

Combining both, we obtain the gate counts in \cref{thm:cayley} from
\begin{equation}\label{eq:cayley-final}
    \underbrace{\Or\left(\frac{b}{\epsilon}\right)}_{\text{number of queries}}
    \times
    \underbrace{
    \begin{cases}
        \Or\left(N\,\polylog\frac{2NM}{\epsilon}\right)
            & \text{in Case~1},\\[6pt]
        \Or\left(\eta\,\polylog\frac{2\eta M}{\epsilon}\right)
            & \text{in Cases~2 and~3}.
    \end{cases}
    }_{\text{gates per query}}
\end{equation}

In Case~3, can we achieve a gate count that is \emph{subquadratic} in the number of electrons $\eta$, even though there are $\binom{\eta}{2}$ electron-electron interactions? By \cref{eq:cayley-final}, it suffices to use a sublinear number of queries in $\eta$ while keeping the cost per query nearly linear.
This is possible by exploiting fermionic antisymmetry in the design of the splitting itself (see \cref{sec:fc}).

\begin{thm}[Subquadratic gate complexity via fermionic Cayley splitting]\label{thm:fc}
Under the assumptions of Case~3 of \cref{thm:cayley}, consider the full fermionic space with no restriction on the total spin. Then fermionic Cayley splitting estimates $E_M$ to additive error $\epsilon$ with probability at least $2/3$ using
\begin{equation}\label{eq:fc-gates}
    \Or_\gamma\!\left(\frac{\eta^{5/3}}{\epsilon}\polylog\frac{2\eta M}{\epsilon}\right)
\end{equation}
one- and two-qubit gates.
\end{thm}

Finally, in \cref{sec:end-to-end}, we account for the spatial discretization overhead required to achieve accuracy $\epsilon$ for the continuum ground-state energy. Thanks to the polylogarithmic dependence on $M$, both variants of our algorithm retain their respective particle-number dependence and the Heisenberg-limited $1/\epsilon$ scaling up to polylogarithmic factors, as summarized in \cref{tab:gse-comparison}.

In what follows, we first present the key ideas behind our algorithm in \cref{sec:cayley}, emphasizing how the mathematical and physical structure of continuum Coulomb systems guides the circuit design. We then give the detailed circuit construction and complexity analysis in \cref{sec:cayley-circuit}. In \cref{sec:fc}, we introduce fermionic Cayley splitting and prove \cref{thm:fc}.

\section{Key Ideas Behind the Algorithm}\label{sec:cayley}

We first explain the algorithm for a finite-dimensional
Hamiltonian $H=A+B$. We then return to the continuum Coulomb
problem in \cref{sec:energy-scale-from-continuum} to guide
the choice of the energy scale $b$.

\subsection{From the Ground-State Energy to a Zero Eigenphase}
Can we turn the eigenvalue problem $(H-EI)\psi=0$ into a search for a zero eigenphase of a unitary that is easy to implement? We use the Cayley transform, familiar from numerical linear algebra and spectral theory,
\begin{equation}\label{eq:def_caylay_transform}
\mathcal{C} (x) : =  \frac{1-i x/b}{ 1+ ix/b}   
= e^{-2 i \arctan \frac{x}{b}},
\end{equation}
where $b>0$ is some constant to be determined. It is easy to check that the Cayley transform maps any Hamiltonian (self-adjoint) operator to a unitary operator, including unbounded ones. 
The Cayley transform is closely related to the quantum walk in qubitization through their spectral transformations~\cite{LowChuang2019,Low2026}. While the standard quantum walk in qubitization encodes an eigenvalue $\lambda$ through the eigenphase $\pm\arccos(\lambda/\alpha)$, with $\alpha\geq\norm{H}$, the Cayley transform encodes it through $-2\arctan(\lambda/b)$ for any $b>0$. A particularly attractive feature
is that it maps the entire real line to a bounded eigenphase interval $(-\pi,\pi)$, making it well suited for unbounded operators.
Cayley transform can also be derived from Crank-Nicolson and other numerical treatments to deal with stiffness. More recently, it has found applications in a variety of quantum algorithms (see, e.g.,~\cite{ChenGaoWangZhou2026,ChenGaoJiLiWangZhou2026,WangYe2026,ChenGaoWangZhou2026Lindblad,WangWangLiLiuJi2026,AnDongShaoZhangZhao2026,Low2026,LiWang2026,BerryRawatSimonLow2026,ShenWuYuanZhang2026,DelCorso2026,Patel2026}).

\paragraph{Cayley splitting and exact phase cancellation.}

If we apply the rescaled Cayley transform directly to $H-EI$,
the resulting unitary has eigenvalue $1$ if and only if $E$
is an eigenvalue of $H$. However, it is unclear how to
implement this unitary efficiently.
On the other hand, note that the kinetic and potential operators are
diagonal in the momentum and position bases, respectively.
Can we apply the Cayley transform to these two operators
separately and still preserve this exact correspondence?

The answer is yes. We consider the following product of two
Cayley transforms, which we call \emph{Cayley splitting},
\begin{equation}\label{eq:cayley-product}
    U_E:=\mathcal C(A-EI)\mathcal C(B).
\end{equation}
Both terms are unitary and can be
efficiently implemented in their respective bases. As we will see, Cayley splitting admits a quantum walk interpretation that provides a geometric explanation for the exact phase cancellation underlying our algorithm.

What is the relationship of $U_E$ with our target eigenvalue problem?
Let $\psi_0$ be a normalized ground state of $H=A+B$ with energy $E_0$. In the neutral case with separated nuclei, $H$ includes the constant nuclear repulsion as specified in \cref{eq:cayley-shift}. We then have
\begin{equation}
    H \psi_0 = E_0\psi_0  \quad \Rightarrow \quad
    (A-E_0) \psi_0 = - B \psi_0,
\end{equation}
so the two terms act on the ground state with opposite signs. In particular,
\begin{equation}
\left(I\pm i\frac{A-E_0I}{b}\right)\psi_0
=
\left(I\mp i\frac{B}{b}\right)\psi_0.
\end{equation}
It is therefore easy to check that 
\begin{equation}
\begin{aligned}
     & \mathcal{C}(B) \left(I + i\frac{B}{b}\right)\psi_0 
    =  \left(I - i\frac{B}{b} \right)\psi_0 
    = \left(I +  i\frac{A-E_0I}{b}\right)\psi_0
    \\
    = & \mathcal{C}(A-E_0)^{-1} \left(I -  i\frac{A-E_0I}{b}\right)\psi_0
    = \mathcal{C}(A-E_0)^{-1} \left(I + i\frac{B}{b}\right)\psi_0.
\end{aligned}
\end{equation}
Therefore, we have a new eigenvalue problem
\begin{equation}\label{eq:eigenvalue_prob_U_E}
    \underbrace{\mathcal{C}(A-E_0)\mathcal{C}(B)}_{ = U_{E_0}}   \underbrace{\left(I + i\frac{B}{b}\right)\psi_0}_{: = \tilde \psi_0}
    =
    \underbrace{\left(I + i\frac{B}{b}\right)\psi_0}_{= \tilde \psi_0}.
\end{equation}
Note that here $\tilde \psi_0$ is not normalized. 

\paragraph{Exact eigenvalue correspondence.} The same argument applies to any eigenstate of $H$.
But could Cayley splitting introduce a zero eigenphase at
an energy $E$ that is not an eigenvalue of $H$?

To answer this question, let us take a closer look at the relationship between $I-U_E$ and $H-EI$. By the definition of the Cayley transform, we have
\begin{equation}
\begin{aligned}
    (I-U_E)\left(I+i\frac{B}{b}\right)
    &=\left(I+i\frac{B}{b}\right)
    -\mathcal C(A-E)\left(I-i\frac{B}{b}\right)\\
    &=\frac{i}{b}(I+\mathcal C(A-E))(H-EI).
\end{aligned}
\end{equation}
Since $(I+iB/b)^{-1}=(I+\mathcal C(B))/2$, we obtain the following \textit{exact operator identity},
\begin{equation}\label{eq:cayley-identity}
    I-U_E
    =\frac{i}{2b}
    (I+\mathcal C(A-E))
    (H-EI)
    (I+\mathcal C(B)).
\end{equation}
Note that this identity holds without any commutativity assumption on $A$ and $B$. 
For the discretized Hamiltonian, both $I+\mathcal C(A-EI)$
and $I+\mathcal C(B)$ are invertible. Consequently,
\begin{equation}\label{eq:exact-correspondence}
    E\text{ is an eigenvalue of }H
    \quad\Longleftrightarrow\quad
    U_E\text{ has eigenphase zero}.
\end{equation}
Remarkably, this exact correspondence holds for every $b>0$. 

We can now see the geometric origin of the exact phase cancellation. Recall that the graph of an operator $T$ consists of all pairs $(\psi,T\psi)$. Since $H\psi=E\psi$ is equivalent to $(A-EI)\psi=-B\psi$, the graphs of $-B/b$ and $(A-EI)/b$ have a nontrivial intersection if and only if $E$ is an eigenvalue of $H$. Reflecting successively about these two subspaces leaves every vector in their intersection unchanged, giving rise to a zero eigenphase. As shown in \cref{prop:cayley-walk}, the resulting quantum walk, restricted to an invariant subspace, is precisely our Cayley splitting $U_E$.

\paragraph{From energy precision to phase resolution.}
Our goal is therefore to find the smallest $E$ for which $U_E$ has eigenvalue $1$. To locate this energy, we follow the fuzzy bisection approach~\cite{LinTong2020,DongLinTong2022} (see \cref{sec:cayley-search}). For a given trial energy $E$, how far is $\tilde\psi_0$ from being an eigenvector of $U_E$ with eigenvalue $1$?

To see this, we first apply both sides of \cref{eq:cayley-identity} to
$\tilde\psi_0$, which gives
\begin{equation}\label{eq:I-U_E_acting_on_psi0}
    (I-U_E)\tilde\psi_0
    =\frac{i(E_0-E)}{b}
    (I+\mathcal C(A-EI))\psi_0.
\end{equation}
Since $\mathcal C(A-EI)$ is unitary, it follows that
\begin{equation}
    \norm{(I-U_E)\tilde\psi_0}
    \leq\frac{2|E_0-E|}{b}.
\end{equation}
What does this estimate tell us about the eigenphases of $U_E$?
Writing $U_E=\sum_j e^{i\theta_j}\ket{u_j}\bra{u_j}$
and recalling that
\begin{equation}\label{eq:cayley-singular}
    |1-e^{i\theta_j}|=2\left|\sin\frac{\theta_j}{2}\right|,
\end{equation}
we obtain
\begin{equation}
    \norm{(I-U_E)\tilde\psi_0}^2
    =4\sum_j\sin^2\left(\frac{\theta_j}{2}\right)
    |\braket{u_j|\tilde\psi_0}|^2
    \leq\frac{4|E_0-E|^2}{b^2}.
\end{equation}
Thus, as $E$ approaches $E_0$, the spectral weight of
$\tilde\psi_0$ becomes concentrated near eigenphase zero.

We use quantum eigenvalue transformation of unitary matrices
(QET-U)~\cite{DongLinTong2022} to detect eigenphases close to zero.
To resolve an energy difference of order $\epsilon$, the above
estimate suggests selecting eigenphases for which
$|\sin(\theta_j/2)|$ is of order $\epsilon/b$ or smaller.
With a transition interval of width $\Theta(\epsilon/b)$,
it suffices to use an even QET-U polynomial of degree
$\Or(b/\epsilon)$ for constant approximation
accuracy. The task is therefore to choose suitable $b$, and this is where continuum comes in.

\subsection{Choosing the Energy Scale from Continuum Estimates}\label{sec:energy-scale-from-continuum}
Let us now consider how to choose $b$, which affects the degree of the QET-U polynomial. 
Taking $\psi_0$ to be the normalized projection of $\psi_{\rm trial}$ onto the ground space, we have
\begin{equation}
   \left|\braket{\psi_\mathrm{trial},\psi_0} \right| \geq \gamma.
\end{equation}
The eigenvector $\tilde\psi_0$ in \cref{eq:eigenvalue_prob_U_E} satisfies
\begin{equation} \label{eq:norm_diff_tilde_psi0_psi0}
 \norm{\tilde{\psi}_0 - \psi_0}
 = \norm{\left( I + i\frac{B}{b}\right)\psi_0 - \psi_0}
    = b^{-1} \norm{B \psi_0}.
\end{equation}
Thus the size of $\norm{B\psi_0}$ suggests how to choose $b$. What can we learn about this quantity from the continuum problem?

\paragraph{The many-body Coulomb-Hardy inequality.}
For general moving particles, let $V_\infty$ include all Coulomb pairs and let $c_0$ be the largest absolute pair charge product. The many-body Coulomb-Hardy inequality of~\cite{FangWuSoffer2025} gives
\begin{equation}
    \norm{V_\infty |p|^{-1}}_{L^2\to L^2}\leq 2c_0 N^{3/2},\quad |p|=(-\Delta)^{1/2}.
\end{equation}
For fermionic electrons with fixed nuclei and $Z_{\rm tot}=\Or(\eta)$, the exponent improves from $3/2$ to $7/6$, as we prove in \cref{sec:pf_fermionic_hardy}.
\begin{lemma}[Many-body fermionic Coulomb-Hardy Inequality]
\label{lem:fermionic-hardy}
Let $\eta\in\mathbb{N}^+$ and let $V_\infty$ be the electronic potential in \cref{eq:continuum-hamiltonian}.
On the fermionic subspace with fixed spin multiplicity, we have
\begin{equation}\label{eq:fermionic-hardy}
    \norm{V_\infty |p|^{-1}}_{L^2\to L^2}
    \leq C\eta^{1/6}(\eta-1+Z_{\rm tot}),
\end{equation}
where $|p|=(-\Delta)^{1/2}$, $Z_{\rm tot}=\sum_{\kappa=1}^{N_{\rm nuc}}Z_\kappa$, and $C$ is an absolute constant. 
\end{lemma}

To see intuitively where the gain of a factor of $\eta^{1/3}$ comes from, consider confining $\eta$ electrons to a region of linear size $d$. By the Pauli exclusion principle, filling $\eta$ distinct spin orbitals in three dimensions raises the characteristic momentum scale from $1/d$ to $\eta^{1/3}/d$. The kinetic energy thus increases from order $\eta/d^2$ to order $\eta^{5/3}/d^2$, while the Coulomb energy scale remains of order $\eta^2/d$. This suggests the scaling $(\eta^2/d)/\sqrt{\eta^{5/3}/d^2}=\eta^{7/6}$.

Let $C_{\mathrm{CH}}$ denote the corresponding Coulomb-Hardy bound. To see how it determines $b$, consider the continuum Hamiltonian $H=A+V$ with $A=-\Delta/2$ and $V=V_\infty$. For a normalized ground state $\psi_0$, we have
\begin{equation}
    \norm{V\psi_0} \leq 2 C_{\mathrm{CH}}^2.
\end{equation}
The proof follows in only a few lines. By Hardy, we have
\begin{equation}
\begin{aligned}
    & \norm{V \psi_0}^2 \leq C_{\mathrm{CH}}^2 \norm{\nabla \psi_0}^2
    = 2 C_{\mathrm{CH}}^2  \braket{\psi_0, A\psi_0}
    \\
    = & 2 C_{\mathrm{CH}}^2 \left(E_0 -  \braket{\psi_0, V\psi_0}\right)
    \leq  2 C_{\mathrm{CH}}^2 \norm{\psi_0}\norm{V\psi_0}.
\end{aligned}
\end{equation}
where the first equality uses $A=-\Delta/2$, and the last inequality follows from $E_0\leq0$ by the Hunziker-van Winter-Zhislin (HVZ) theorem (see, e.g.,~\cite[Theorems~2.1 and~3.1]{Lewin2011}). This immediately implies that
\begin{equation}\label{eq:V_psi0_choice_b}
    \norm{V\psi_0} \leq 2 C_{\mathrm{CH}}^2 \quad \Rightarrow \quad
    b = \Or(C_{\mathrm{CH}}^2).
\end{equation}
More generally, for $H=A+B$ with $B=V$, the same Coulomb-Hardy inequality gives $\norm{Bf}\lesssim\norm{Hf}+C_{\mathrm{CH}}^2\norm f$ for every $f\in H^2$.

For bounded positive masses, the same argument changes only the constant since $\norm{\nabla f}_2^2\leq 2(\max_i\mu_i)\braket{f,Af}$. For neutral systems with separated nuclei, we include the nuclear repulsion in $V$ and use stability of matter and charge screening to show directly that $\norm{V\psi_0}_2\leq C\eta$ (see \cref{lem:neutral-potential}). The corresponding estimates on the grid are proved in \cref{app:cayley}. They allow the following choices of $b$ for constant initial overlap,
\begin{equation}\label{eq:choice_b_continuum}
    b = \begin{cases}
       \Or(N^3), & \text{general many-body systems},\\
        \Or(\eta^{7/3}), & \text{fermionic electronic systems},\\
        \Or(\eta), & \text{neutral systems with separated nuclei},
    \end{cases}.
\end{equation}
For constant initial overlap, the QET-U polynomial in the final round has degree $\Or(b/\epsilon)$. A degree-$d$ polynomial requires $d$ controlled applications of $U_E$ and $U_E^\dagger$ in total. Combining the query count over all rounds with the cost per query in \cref{sec:cayley-phases}, we obtain
\begin{equation}
    \underbrace{\Or\left(\frac b\epsilon\right)}_{\text{queries}}
    \times
    \underbrace{\begin{cases}
        \Or\left(N\,\polylog\frac{2NM}{\epsilon}\right), & \text{general systems}\\
        \Or\left(\eta\,\polylog\frac{2\eta M}{\epsilon}\right), & \text{fixed nuclei}
    \end{cases}}_{\text{gates per query}}.
\end{equation}

\subsection{Kinetic Filtering}
There is, however, one remaining difficulty. Although we have ensured a sufficiently large overlap with the desired eigenvector, can we simply apply QET-U to $-U_E$ and interpret a near-zero eigenphase of $U_E$ as evidence that $E$ is close to $E_0$?

Recall that the Cayley transform satisfies
\begin{equation}
    \lim_{|x|\to\infty}\mathcal C(x)=-1.
\end{equation}
Thus, when both the kinetic and potential energies are large in magnitude, their Cayley phases may both be close to $-1$, giving rise to a product close to $1$. Consequently, an eigenphase close to zero may also arise from high-energy states. How to suppress those high-energy states?

Our idea is to suppress the high kinetic energy components of the input state before applying QET-U. A natural kinetic filter is
\begin{equation}\label{eq:kinetic-filter}
    F_E:=\frac{I+\mathcal C(A-E)}{2}
    =\left(I+i\frac{A-EI}{b}\right)^{-1},
\end{equation}
which suppresses the high kinetic energy contributions. In plane-wave basis, we have
\begin{equation}
    \norm{F_E\ket{k}}
    =\frac{1}{\sqrt{1+(E_k-E)^2/b^2}}.
\end{equation}

But would this filter also suppress the ground-state contribution? In fact, our choice of $b$ already addresses this concern. Recalling that $\tilde\psi_0=(I-i(A-E_0I)/b)\psi_0$, we have $F_{E_0}^\dagger\tilde\psi_0=\psi_0$, and hence
\begin{equation}
    \left| \braket{\tilde\psi_0|F_{E_0}|\psi_{\rm trial}} \right|
    =\left| \braket{\psi_0|\psi_{\rm trial}}\right| \geq \gamma.
\end{equation}
To quantify the signal after kinetic filtering, we need to consider the overlap with the normalized eigenvector $\tilde\psi_0/\norm{\tilde\psi_0}$. Here we use the continuum estimates again.
Choosing $b\geq\norm{B\psi_0}$ as motivated in \cref{sec:energy-scale-from-continuum}, we have
\begin{equation}
    \norm{\tilde\psi_0}
    =\sqrt{1+\frac{\norm{B\psi_0}^2}{b^2}}
    \leq\sqrt{2}.
\end{equation}
Consequently, the overlap of $F_{E_0}\psi_{\rm trial}$ with $\tilde\psi_0/\norm{\tilde\psi_0}$ is at least $\gamma/\sqrt{2}$.

We can now summarize the main idea of the algorithm. In each round of fuzzy bisection, we consider a trial energy $E$ at energy resolution $h$. We first apply the kinetic filter $F_E$ to suppress high kinetic energy contributions. We then apply QET-U to $-U_E$ to select eigenphases of $U_E$ within $\Or(h/b)$ of zero. Denoting the corresponding even polynomial by $p_h$, whose construction we defer to \cref{sec:cayley-test}, we obtain the following success branch of the circuit,
\begin{equation*}
    \ket{\psi_{\rm trial}}
    \xrightarrow{\text{kinetic filter}}
    F_E\ket{\psi_{\rm trial}}
    \xrightarrow{\text{QET-U on }-U_E}
    \sum_j p_h\!\left(\sin\frac{\theta_j}{2}\right)\ket{u_j}\braket{u_j|F_E|\psi_{\rm trial}}.
\end{equation*}
Two questions remain. How faithfully does the spectral weight of the filtered trial state near eigenphase zero of $U_E$ reflect the spectral weight of the original trial state near energy $E$ of $H$? And how do we choose the trial energy $E$ to locate the ground-state energy? We next address the first question, including the precise choice of the phase window, and defer the second to \cref{sec:cayley-search}.

\subsection{Comparison of Spectral Weights}
\label{sec:comparison_of_spectral_weights}

We want to infer how much weight an input state $\psi$ has near energy $E$ from the weight of $F_E\psi$ near eigenphase zero of $U_E$.
In \cref{sec:energy-scale-from-continuum}, we have seen how controlling $\norm{B\psi_0}$ on the ground state guides our choice of $b$. To compare these spectral weights for arbitrary input states, we need a stronger estimate that bounds $\norm{B\psi}$ in terms of $\norm{H\psi}$ and $\norm{\psi}$. As we will see, the energy scale appearing in this bound determines our choice of $b$.

\paragraph{Adding back the nuclear repulsion in Case~3.}
For fixed nuclei, the nuclear repulsion is conventionally omitted from the electronic Hamiltonian since it is a constant. In Case~3, however, we add it back through the scalar energy shift $s$ in \cref{eq:cayley-grid-H}. Specifically, we take
\begin{equation}\label{eq:cayley-shift}
    s=\begin{cases}
        0, & \text{in Cases~1 and~2},\\
        E_{\rm nn}^{(\ell)}, & \text{in Case~3},
    \end{cases}
\end{equation}
where $E_{\rm nn}^{(\ell)}$ is the periodic nuclear repulsion evaluated at the original nuclear positions,
\begin{equation*}
    E_{\rm nn}^{(\ell)}=\sum_{\kappa<\lambda}Z_\kappa Z_\lambda G_\ell(R_\kappa-R_\lambda),
\end{equation*}
and $G_\ell$ denotes the mean-zero periodic Coulomb kernel.

We now apply the definitions of $U_E$ and $F_E$ in \cref{eq:cayley-product,eq:kinetic-filter} with $A_M$ and $B_M$ in place of $A$ and $B$, respectively. Thus, the ground-state energy $E_0$ in the preceding discussion is precisely $E_M$.

Why would adding a constant improve the complexity of our algorithm? Although the shift leaves the eigenvectors of the Hamiltonian unchanged, it changes the potential entering the Cayley transform and hence our choice of $b$. As discussed in \cref{sec:energy-scale-from-continuum}, including the nuclear repulsion allows us to exploit the cancellation between attractive and repulsive interactions, leading to the sharper bound $\norm{V\psi_0}\leq C\eta$ (see \cref{lem:neutral-potential}). This allows us to reduce the energy scale $b$ from order $\eta^{7/3}$ to order $\eta$, and hence the total gate counts from order $\eta^{10/3}$ to $\eta^2$.

\paragraph{Choice of the energy scale.}
To bound the signal that energies far from $E$ can produce near eigenphase zero, we need to control $B_M$ on the entire symmetry sector. The following grid estimate bounds $\norm{B_M\psi}$ in terms of $\norm{H_M\psi}$ and an energy scale independent of the grid size. In the first two cases we take the Coulomb-Hardy bounds $C_{\mathrm{CH}}$ of order $N^{3/2}$ and $\eta^{7/6}$, respectively, with prefactors at least one. In the third case we retain the cutoff $\Lambda_m\geq C_{\rm grid}\eta^4$.

\begin{lemma}[Potential bound on the grid]\label{lem:cayley-energy}
Under the system and grid assumptions of \cref{thm:cayley}, every vector $\psi$ in the prescribed symmetry sector satisfies
\begin{equation}\label{eq:cayley-energy}
    \norm{B_M\psi}\leq
    \begin{cases}
        C\big(\norm{H_M\psi}+C_{\mathrm{CH}}^2\norm{\psi}\big)
        & \text{in the first two cases},\\
        C\big(\norm{H_M\psi}+\eta\norm{\psi}\big)
        & \text{in the third case}.
    \end{cases}
\end{equation}
Here $C\geq1$ is independent of the particle number, $M$ and $\ell$.
\end{lemma}

The energy scale in \cref{eq:cayley-energy} also bounds the magnitude of the ground-state energy. In \cref{app:cayley}, \cref{lem:grid-general,lem:grid-fermions,lem:grid-neutral} give \cref{eq:cayley-energy} together with $|E_0|\leq C C_{\mathrm{CH}}^2$ in the first two cases and $|E_0|\leq C\eta$ in the third. We take $C\geq1$ to be a known upper bound on the constants in both estimates.

We choose $b$ so that the correction $iB_M\psi_0/b$ to a normalized ground state is small compared with the overlap bound $\gamma$. For $0<\gamma\leq1$, set
\begin{equation}\label{eq:cayley-parameters}
    b=\frac{128C^2}{\gamma}
    \begin{cases}
        C_{\mathrm{CH}}^2 & \text{in the first two cases of \cref{thm:cayley}},\\
        \eta & \text{in the third case of \cref{thm:cayley}}.
    \end{cases}
\end{equation}
With this choice of $b$, the ground-state energy bounds in all
three cases of \cref{thm:cayley} (established in \cref{lem:grid-general,lem:grid-fermions,lem:grid-neutral}) can be expressed in the form
\begin{equation}\label{eq:cayley-scales}
    E_0\in[-R,R],\qquad R:=\frac{b\gamma}{128C}.
\end{equation}
In particular, \cref{eq:cayley-energy} gives $\norm{B_M\psi_0}/b\leq 2CR/b=\gamma/64$.

\paragraph{Energy and eigenphase windows.}
With $b$ chosen as in \cref{eq:cayley-parameters}, we are now ready to quantify how faithfully the spectral weight of $F_E\psi$ near eigenphase zero of $U_E$ reflects the spectral weight of $\psi$ near energy $E$ of $H_M$.
At resolution $h>0$, we want the phase measurement to detect energies within $h$ of $E$ and suppress contributions from energies at distance at least $3h$. Let $P_{\leq h}$ and $P_{<3h}$ be the spectral projectors of $H_M$ onto $[E-h,E+h]$ and $(E-3h,E+3h)$, respectively. The corresponding input weights are $\norm{P_{\leq h}\psi}^2$ and $\norm{P_{<3h}\psi}^2$.

We now introduce two nested eigenphase windows around zero for $U_E$ to compare the spectral weights of the unnormalized state $F_E\psi$ in these windows with the corresponding energy spectral weights of $\psi$.
Since $|1-e^{i\theta_j}|=2|\sin(\theta_j/2)|$ by \cref{eq:cayley-singular}, we define the phase projector for $a>0$ by
\begin{equation}\label{eq:cayley-window}
    \Pi_a=\sum_{j:\,|\sin(\theta_j/2)|\leq ah/b}\ket{u_j}\bra{u_j},
    \qquad U_E\ket{u_j}=e^{i\theta_j}\ket{u_j}.
\end{equation}
The inner and outer phase windows have weights $\norm{\Pi_{3/2}F_E\psi}^2$ and $\norm{\Pi_2F_E\psi}^2$, respectively.

The comparison must account for interference between different energy components of $\psi$. Even if $\psi_1$ and $\psi_2$ are eigenstates of $H_M$ with distinct energies, $\Pi_a F_E\psi_1$ and $\Pi_a F_E\psi_2$ need not be orthogonal. We therefore bound the projected norms directly for an arbitrary superposition.

\begin{thm}[Spectral comparison]\label{thm:comparison}
Under the system and grid assumptions of \cref{thm:cayley}, fix $0<\gamma\leq1$ and choose $b$ as in \cref{eq:cayley-parameters}. If $h>0$ and $\max\{|E|,3h\}\leq b\gamma/(128C)$, then every normalized state $\psi$ in the prescribed symmetry sector satisfies
\begin{equation}\label{eq:comparison}
    \norm{P_{\leq h}\psi}-\frac{\gamma}{16}
    \leq \norm{\Pi_{3/2}F_E\psi}
    \leq \norm{\Pi_2F_E\psi}
    \leq \norm{P_{<3h}\psi}+\frac{\gamma}{16}.
\end{equation}
\end{thm}

The two phase windows in \cref{eq:comparison} allow the polynomial filter to have a finite transition width. The inner window already captures the amplitude from energies within $h$ of $E$ up to a loss of $\gamma/16$. Even in the outer window, the amplitude exceeds that of the input in $(E-3h,E+3h)$ by at most $\gamma/16$. We prove \cref{thm:comparison} in \cref{app:comparison}.

\section{Circuit Construction and Complexity Analysis}\label{sec:cayley-circuit}

To locate $E_0$, we exploit the fact that $\psi_{\rm trial}$ has spectral weight at least $\gamma^2$ at $E_0$ and no spectral weight below it. By \cref{thm:comparison}, measuring the spectral weight near eigenphase zero of $U_E$ after kinetic filtering with $F_E$ allows us to distinguish a trial energy within $h$ of $E_0$ from one at least $3h$ below $E_0$. How can we use this information to estimate $E_0$?

One subtlety is that \cref{thm:comparison} applies equally well to excited states. Consequently, a large spectral weight near eigenphase zero may also arise when $E$ is close to an excited-state energy. We show that a suitable choice of the trial energy $E$ in each round of a binary search allows us to resolve this ambiguity.

\subsection{Fuzzy Binary Search}\label{sec:cayley-search}

Our algorithm for estimating $E_0$ is based on the binary search approach in \cite{LinTong2020}.
This binary search procedure proceeds iteratively. For each iteration, suppose we already have $E_0\in[x-3h,x+3h]$. We will discard one of the outer thirds of the interval, and determine whether $E_0\in [x-3h,x+h]$ or $E_0\in [x-h,x+3h]$. 
When $E_0\in [x-h,x+h]$, i.e., in the overlapping part of these two subintervals, either choice is correct.
We therefore refer to this problem as a \emph{fuzzy decision problem}.
Therefore we only need to distinguish $E_0\leq x-h$ from $E_0\geq x+h$~\cite[Definition~7 and the proof of Theorem~4]{DongLinTong2022}. 
This fact allows us to use finite energy resolution on the scale of $h$.

To solve this fuzzy decision problem, it suffices to distinguish the following two cases, with $E=x-2h$: 
\begin{equation}
\label{eq:cayley-two-cases}
\begin{aligned}
    \text{Case 1:}\quad & |E-E_0|\leq h,\\
    \text{Case 2:}\quad & E_0-E\geq 3h.
\end{aligned}
\end{equation}
When we know $E_0\in [x-3h,x+3h]$, Case 1 is equivalent to $E_0\in [x-3h,x-h]$ and Case 2 is equivalent to $E_0\in [x+h,x+3h]$. Below we will design quantum circuits to distinguish these two cases.

\subsection{A Quantum Circuit for the Energy Threshold Test}\label{sec:cayley-test}

\begin{figure}[htbp]
\centering
\resizebox{.96\linewidth}{!}{%
\begin{tikzpicture}[x=1pt,y=-1pt,
    wire/.style={draw=slate,line width=.75pt},
    box/.style={rounded corners=2pt,draw=ink,fill=lcubg,text=ink,line width=.8pt,minimum height=22pt,minimum width=27pt,inner sep=4pt},
    kin/.style={box,draw=row,fill=rowbg,text=row},
    pot/.style={box,draw=column,fill=columnbg,text=column},
    read/.style={box,draw=swapcolor,fill=swapbg,text=swapcolor},
    title/.style={anchor=west,font=\sffamily\bfseries\large,text=ink},
    lab/.style={font=\sffamily\small,text=slate}]
\node[title] at (0,0) {(a)\quad One application of $U_E$};
\draw[wire] (49,36)--(451,36);
\node[anchor=east] at (49,36) {$\ket{k}$};
\node[anchor=west] at (451,36) {$U_E\ket{k}$};
\node[box] at (79,36) {$\mathcal F$};
\node[pot,minimum width=148pt] at (178,36) {$e^{-2i\arctan((V_{\rm grid}(x)+s)/b)}$};
\node[box] at (277,36) {$\mathcal F^\dagger$};
\node[kin,minimum width=130pt] at (369,36) {$e^{-2i\arctan((E_k-E)/b)}$};
\draw[column,line width=.65pt] (65,54)--(65,58)--(291,58)--(291,54);
\draw[row,line width=.65pt] (304,54)--(304,58)--(434,58)--(434,54);
\node[text=column] at (178,68) {$\mathcal C(B_M)$};
\node[text=row] at (369,68) {$\mathcal C(A_M-E)$};
\node[title] at (0,94) {(b)\quad Testing a trial energy $E$};
\foreach \y in {124,156,188}{\draw[wire] (69,\y)--(375,\y);}
\node[anchor=east] at (69,124) {$\ket{0}$};
\node[anchor=east] at (69,156) {$\ket{\psi_{\rm trial}}$};
\node[anchor=east] at (69,188) {$\ket{0}$};
\node[box] at (99,124) {$\mathsf H$};
\draw[wire] (166,124)--(166,156);
\fill[ink] (166,124) circle (2.7pt);
\node[kin,minimum width=78pt] at (166,156) {$\mathcal C(A_M-E)$};
\node[box] at (233,124) {$\mathsf H$};
\node[read,minimum width=92pt,minimum height=54pt,align=center] at (306,172) {QET-U on $-U_E$\\[3pt]$p_h(\sin(\theta_j/2))$};
\node[anchor=west] at (375,124) {$\bra{0}$};
\node[lab,anchor=west] at (375,156) {Output for $00$};
\node[anchor=west] at (375,188) {$\bra{0}$};
\node[lab] at (166,208) {Kinetic filter};
\node[lab] at (306,208) {Phase detection};
\end{tikzpicture}}
\caption{The quantum circuit for the Cayley splitting algorithm. (a) The input $\ket{k}$ encodes the momenta of the moving particles (the electrons in the case of fixed nuclei). We compute $V_{\rm grid}(x)$ by summing the Coulomb interactions using the reversible fast multipole-type method described in \cref{sec:cayley-phases,app:cayley-sum}. (b) Gates involving the upper ancilla (two Hadamard gates and control-$\mathcal{C}(A_M-E)$) implement $F_E$ in the $\ket{0}$ branch of that ancilla.
The lower ancilla is used to implement QET-U on $-U_E$. The system output shown for outcome $00$ is unnormalized.}
\label{fig:cayley}
\end{figure}
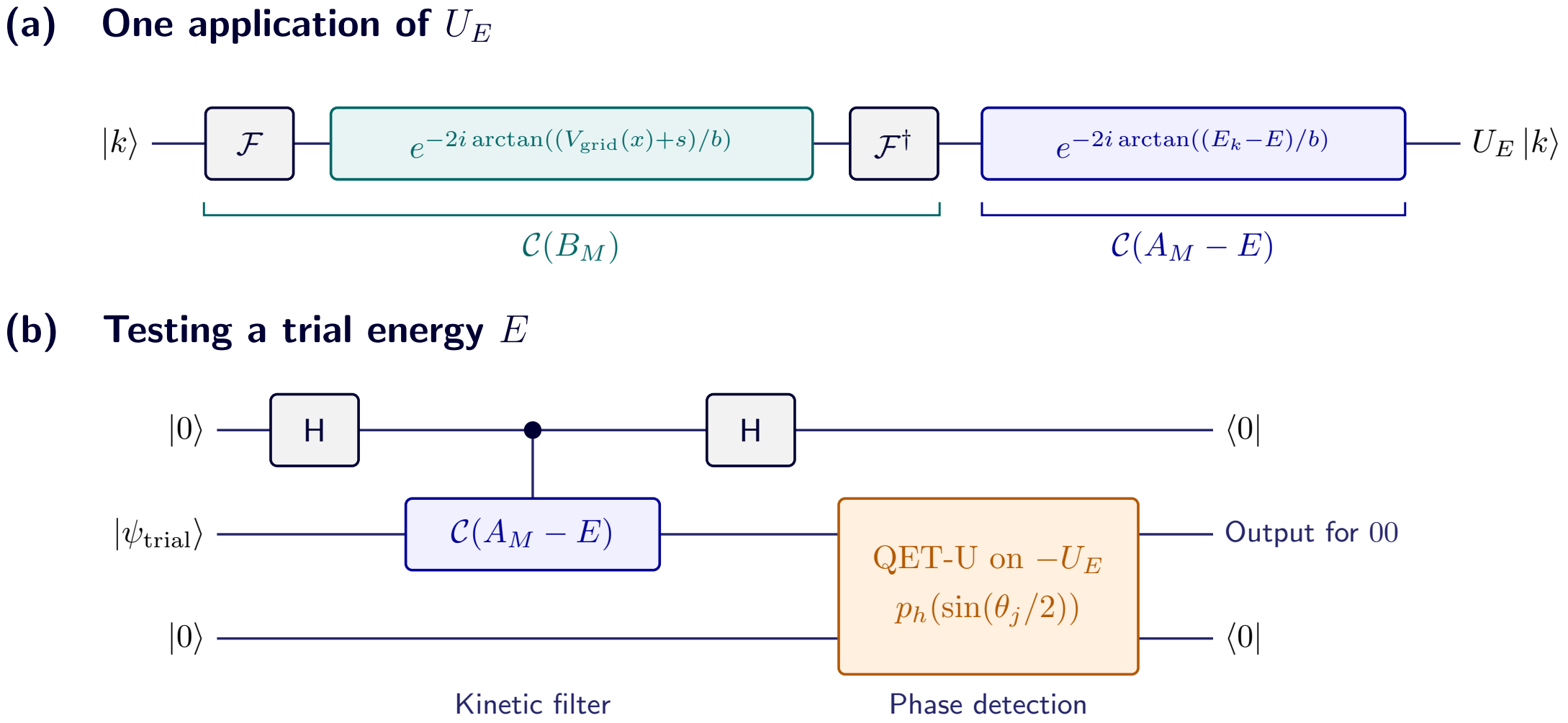

We distinguish the two cases in \cref{eq:cayley-two-cases} by estimating the probability of measuring $00$ on the ancillas in \cref{fig:cayley}(b). The first ancilla implements the kinetic filter $F_E$. The second uses QET-U to select eigenphases of $U_E$ near zero.

\paragraph{Applying the kinetic filter.}
In Figure~\ref{fig:cayley} (b), the gates involving the upper ancilla
implement the kinetic filter
\[
    F_E=\frac{1}{2}\bigl(I+\mathcal{C}(A_M-E)\bigr)
    =\left(I+i\frac{A_M-EI}{b}\right)^{-1}
\]
in the $\ket{0}$ branch of the upper ancilla. This follows from the linear combination of unitaries (LCU) construction with equal weights on $I$ and $\mathcal{C}(A_M-E)$.

\paragraph{Choosing the polynomial for phase detection.}
We choose $p_h$ to preserve the inner phase window of \cref{thm:comparison} and suppress phases outside the outer window. 
More precisely, writing $z=\sin(\theta_j/2)$, we seek a real even
polynomial $p_h$ satisfying
\begin{equation}\label{eq:cayley-poly}
\begin{aligned}
    |p_h(z)| &\leq 1
    && \text{for all } z\in[-1,1],\\
    |p_h(z)-1| &\leq \frac{\gamma}{32}
    && \text{for } |z|\leq \frac{3h}{2b},\\
    |p_h(z)| &\leq \frac{\gamma}{32}
    && \text{for } \frac{2h}{b}\leq |z|\leq 1.
\end{aligned}
\end{equation}
By the polynomial approximation of the rectangle
function~\cite[Lemma~29 in the arXiv version]{GilyenSuLowEtAl2019},
such a polynomial exists with degree
$d_h=\Or((b/h)\log(32/\gamma))$.

We apply QET-U to $-U_E$ so that the amplitude of each eigenvector
$\ket{u_j}$ of $U_E$ with eigenphase $\theta_j$ is multiplied by
$p_h(\sin(\theta_j/2))$. To see why we get $\sin$ on th QET-U variable instead of $\cos$ in \cite{DongLinTong2022}, for an eigenphase $\theta_j$ of $U_E$, the QET-U variable becomes $\cos((\theta_j+\pi)/2)=-\sin(\theta_j/2)$. Since $p_h$ is even, the block in which the second ancilla starts and ends in $\ket{0}$ is, according to~\cite[Theorem~1]{DongLinTong2022},
\begin{equation}\label{eq:cayley-qetu}
    \sum_j p_h\!\left(\sin\frac{\theta_j}{2}\right)\ket{u_j}\bra{u_j}.
\end{equation}
We implement controlled-$(-U_E)$ by applying a Pauli $Z$ gate to the control qubit in addition to controlled-$U_E$.

\paragraph{Measuring the weight selected by both filters.}
The probability of $00$ is the squared norm of the vector obtained by applying \cref{eq:cayley-qetu} to the unnormalized state $F_E\psi_{\rm trial}$. Orthogonality of the $\ket{u_j}$ gives
\begin{equation}\label{eq:cayley-prob}
    p_E=\Pr(00)=\sum_j\left|p_h\!\left(\sin\frac{\theta_j}{2}\right)\right|^2
    \left|\braket{u_j|F_E|\psi_{\rm trial}}\right|^2.
\end{equation}
The observed frequency $\widehat p_E$ is the number of $00$ outcomes divided by the total number of trials.

\begin{thm}[Energy threshold test]\label{thm:cayley-test}
Under the hypotheses of \cref{thm:comparison}, let $\psi_{\rm trial}$ be a normalized state in the symmetry sector of \cref{thm:cayley} with $\norm{P_0\psi_{\rm trial}}\geq\gamma$. The ideal circuit in \cref{fig:cayley}(b) satisfies
\begin{equation}\label{eq:cayley-decision}
\begin{aligned}
    |E_0-E|\leq h &\quad\Longrightarrow\quad p_E\geq\gamma^2/5,\\
    E_0-E\geq3h &\quad\Longrightarrow\quad p_E\leq\gamma^2/32.
\end{aligned}
\end{equation}
Each trial uses one kinetic filter and $\Or((b/h)\log(32/\gamma))$ controlled applications of $U_E$ and $U_E^\dagger$ in total.
\end{thm}

\begin{proof}

Let $z_j=\sin(\theta_j/2)$ and
$a_j=\bra{u_j}F_E\ket{\psi_{\rm trial}}$.
By \cref{eq:cayley-prob,eq:cayley-poly}, we have
\begin{align*}
    p_E
    &= \sum_j |p_h(z_j)|^2 |a_j|^2 
    \geq \sum_{j:\,|z_j|\leq 3h/(2b)} |p_h(z_j)|^2 |a_j|^2 \\
    &\geq (1-\gamma/32)^2
    \sum_{j:\,|z_j|\leq 3h/(2b)} |a_j|^2 
    = (1-\gamma/32)^2
    \norm{\Pi_{3/2}F_E\psi_{\rm trial}}^2
\end{align*}
and
\begin{align*}
    p_E
    &= \sum_{j:\,|z_j|\leq 2h/b} |p_h(z_j)|^2 |a_j|^2
    + \sum_{j:\,|z_j|>2h/b} |p_h(z_j)|^2 |a_j|^2 \\
    &\leq \sum_{j:\,|z_j|\leq 2h/b} |a_j|^2
    + (\gamma/32)^2 \sum_{j:\,|z_j|>2h/b} |a_j|^2 
    \leq \norm{\Pi_2 F_E\psi_{\rm trial}}^2+(\gamma/32)^2,
\end{align*}
where the last inequality follows from
$\sum_j |a_j|^2=\norm{F_E\psi_{\rm trial}}^2\leq 1$.
In other words, we obtain
\begin{equation*}
    (1-\gamma/32)^2\norm{\Pi_{3/2}F_E\psi_{\rm trial}}^2
    \leq p_E
    \leq\norm{\Pi_2 F_E\psi_{\rm trial}}^2+(\gamma/32)^2.
\end{equation*}

If $|E_0-E|\leq h$, we have $P_{\leq h}P_0=P_0$, where $P_0$ is the projection operator into the ground space. Thus $\norm{P_{\leq h}\psi_{\rm trial}}\geq\gamma$ by the overlap assumption in \cref{thm:cayley}, and \cref{eq:comparison} gives $\norm{\Pi_{3/2}F_E\psi_{\rm trial}}\geq15\gamma/16$. Substitution yields $p_E\geq(1-\gamma/32)^2(15\gamma/16)^2\geq\gamma^2/5$.

If $E_0-E\geq3h$,  we have $(E-3h,E+3h)\subseteq(-\infty,E_0)$ and hence $P_{<3h}=0$. Thus the upper bound in \cref{eq:comparison} gives $\norm{\Pi_2 F_E\psi_{\rm trial}}\leq\gamma/16$. Hence $p_E\leq(\gamma/16)^2+(\gamma/32)^2\leq\gamma^2/32$.

The query count follows from the degree of $p_h$. After one kinetic filter, QET-U uses $d_h/2$ controlled applications of $U_E$ and $d_h/2$ of $U_E^\dagger$ in alternation~\cite[Theorem~1]{DongLinTong2022}.
\end{proof}

The probability gap in \cref{eq:cayley-decision} allows us to choose a fixed threshold to distinguish the two cases in \eqref{eq:cayley-two-cases} for all rounds. If $\widehat p_E\geq\gamma^2/8$, we keep $[x-3h,x+h]$. Otherwise we keep $[x-h,x+3h]$.

\subsection{Implementation of the Cayley Transforms}\label{sec:cayley-phases}

To convert the query count in \cref{thm:cayley-test} into a gate count, we implement each Cayley transform in the basis in which it is diagonal. In \cref{fig:cayley} (a), the QFT takes us to the position basis for the potential phase. The inverse QFT returns us to the momentum basis for the kinetic phase. Thus
\begin{equation}\label{eq:cayley-unitary}
\begin{aligned}
    &U_E=\mathcal C(A_M-E)\mathcal C(B_M),\\
    &\mathcal C(B_M)=\mathcal F^\dagger
    \operatorname{diag}_x\!\left(e^{-2i\arctan((V_{\rm grid}(x)+s)/b)}\right)\mathcal F,\\
    &\mathcal C(A_M-E)=\operatorname{diag}_k\!\left(e^{-2i\arctan((E_k-E)/b)}\right).
\end{aligned}
\end{equation}
Here $\operatorname{diag}_x$ and $\operatorname{diag}_k$ denote diagonal matrices whose entries are indexed by position $x$ and momentum $k$, respectively. Both bases have $M$ states per particle, and the ideal circuit in \cref{fig:cayley}(a) implements $U_E$ exactly.

\paragraph{Computing the total potential.}
Here we will discuss how to compute $V_{\mathrm{grid}}(x)$ coherently. Computing the potential directly would require $\Or(N^2)$ pair evaluations for general systems (Case~1 in \cref{thm:cayley}) or $\Or(\eta^2)$ for fixed nuclei (Cases~2 and 3 in \cref{thm:cayley}).

We avoid the quadratic cost by grouping charges into cells at several length scales, as in fast multipole methods~\cite{GreengardRokhlin1987,BerryWanBaczewskiEklundTikkuEtAl2026}. For a separable term $f(y)g(y')$ in the interaction between cells $C$ and $C'$, the double sum factors as
\begin{equation}\label{eq:cayley-cells}
    \sum_{a\in C}\sum_{a'\in C'}q_a q_{a'} f(y_a)g(y_{a'})
    =\left(\sum_{a\in C}q_a f(y_a)\right)
     \left(\sum_{a'\in C'}q_{a'}g(y_{a'})\right),
\end{equation}
where $q_a$ is the signed charge and $y_a$ its local coordinate. Each sum on the right is a moment of one cell, which we reuse in interactions with other cells. At each scale there are $\Or(N)$ occupied cells for general systems (Case 1) and $\Or(\eta)$ for fixed nuclei (Cases~2 and 3). The expansion in \cref{app:cayley-sum} needs only a polylogarithmic number of moment products per occupied cell and scale. A coherent implementation of this computation, together with controlled rotations and uncomputation, implements the phase $e^{-2i\arctan((V_{\rm grid}(x)+s)/b)}$ in \cref{eq:cayley-unitary}.

\paragraph{Implementing the kinetic Cayley transform.}
The kinetic Cayley transform $\mathcal C(A_M-E)$, which is diagonal in the momentum basis, appears in both $U_E$ and the kinetic filter $F_E$. To implement it, we compute the eigenvalue $E_k$ of $A_M$ corresponding to the momentum basis state $\ket{k}$.
We compute $E_k$ by
\begin{equation*}
    E_k=\left(\frac{2\pi}{\ell}\right)^2
    \begin{cases}
        \displaystyle\sum_{i=1}^{N}\frac{|k_i|^2}{2\mu_i},
        & \text{in Case~1},\\[6pt]
        \displaystyle\frac{1}{2}\sum_{i=1}^{\eta}|k_i|^2,
        & \text{in Cases~2 and~3},
    \end{cases}
    \qquad k_i\in\{-m,\ldots,m\}^3.
\end{equation*}
We then compute the angle $-2\arctan((E_k-E)/b)$, apply the corresponding phase using controlled rotations, and uncompute the work registers.

\paragraph{Precision and gate count per query.}
To implement $U_E$ to operator-norm error $\epsilon_{\rm op}$,
it suffices to implement each of the two Cayley transforms in
\cref{eq:cayley-unitary} to operator-norm error
$\epsilon_{\rm op}/2$.

We first consider the cost of the changes of basis. Each change of basis requires $3N$ QFTs of length $n=2m+1$ in Case~1 and $3\eta$ in Cases~2 and~3. By the construction of \cite{MoscaZalka2004exact}, each QFT can be implemented exactly using $\polylog(n)$ one- and two-qubit gates.

It remains to determine the precision required to implement
the two diagonal phase operators. Let $\phi(y)=-2\arctan(y/b)$,
where $y=E_k-E$ or $y=V_{\rm grid}(x)+s$. If $\widetilde y$
is the computed energy and $\widetilde\phi$ is the computed
approximation to $\phi(\widetilde y)$, then
\begin{equation*}
    \left|e^{i\widetilde\phi}-e^{i\phi(y)}\right|
    \leq |\widetilde\phi-\phi(y)|
    \leq |\widetilde\phi-\phi(\widetilde y)|
    +\frac{2}{b}|\widetilde y-y|,
\end{equation*}
where we have used $|\phi'(y)|\leq 2/b$. It therefore suffices
to ensure that
\begin{equation*}
    |\widetilde y-y|\leq\frac{b\epsilon_{\rm op}}{8},
    \qquad
    |\widetilde\phi-\phi(\widetilde y)|
    \leq\frac{\epsilon_{\rm op}}{4}.
\end{equation*}

The required precision for the energy calculations is achieved
using arithmetic registers of size polylogarithmic in the
particle number, $M$ and $1/\epsilon_{\rm op}$, as detailed
in \cref{app:cayley-sum}. To evaluate the arctangent, we first
reduce its argument to $[-1,1]$ (For $|t|>1$, we use the identity
$
    \arctan t=\operatorname{sgn}(t)\frac{\pi}{2}
    -\arctan(1/t)
$
to reduce the argument of the arctangent to $[-1,1]$). Applying the half-angle identity
\begin{equation*}
    \arctan t
    =2\arctan\left(\frac{t}{1+\sqrt{1+t^2}}\right)
\end{equation*}
further reduces the magnitude of the argument to at most
$\sqrt{2}-1<1$, which ensures that the Taylor series converges geometrically,
so $\Or(\log(1/\epsilon_{\rm op}))$ terms suffice. We apply
the resulting phase using controlled rotations and uncompute
the work registers.

\Cref{tab:cayley-gates} summarizes the resulting gate counts,
including the costs of controls, routing and uncomputation.

\begin{table}[htbp]
\centering
\small
\setlength{\tabcolsep}{3pt}
\begin{tabularx}{\linewidth}{@{}l>{\raggedright\arraybackslash}Xcc@{}}
\toprule
Operation & Implementation & \multicolumn{2}{c@{}}{Gate count}\\
\cmidrule(l){3-4}
& & General systems (Case~1) & Fixed nuclei (Cases~2 and 3)\\
\midrule
$\mathcal C(B_M)$ & QFT, fast multipole-type summation, phase rotation and uncomputation & $\Or(N\,\polylog(2NM/\epsilon_{\rm op}))$ & $\Or(\eta\,\polylog(2\eta M/\epsilon_{\rm op}))$\\
$\mathcal C(A_M-E)$ & Kinetic energy arithmetic and phase rotation & $\Or(N\,\polylog(2NM/\epsilon_{\rm op}))$ & $\Or(\eta\,\polylog(2\eta M/\epsilon_{\rm op}))$\\
\midrule
$U_E$ or $U_E^\dagger$ & One controlled query & $\Or(N\,\polylog(2NM/\epsilon_{\rm op}))$ & $\Or(\eta\,\polylog(2\eta M/\epsilon_{\rm op}))$\\
\midrule
$F_E$ & One controlled kinetic phase and two Hadamard gates & $\Or(N\,\polylog(2NM/\epsilon_{\rm op}))$ & $\Or(\eta\,\polylog(2\eta M/\epsilon_{\rm op}))$\\
\bottomrule
\end{tabularx}
\caption{Gate counts for implementing a controlled application of $U_E$
or $U_E^\dagger$ and the kinetic filter $F_E$. The first two operations together implement one query. QET-U alternates controlled applications of $-U_E$ and $-U_E^\dagger$. The kinetic filter $F_E$ is applied only once per trial, before the QET-U sequence.}
\label{tab:cayley-gates}
\end{table}

\subsection{Proof of the Main Theorem}\label{sec:cayley-total}

To prove \cref{thm:cayley}, we must keep the probability of discarding $E_0$ small over the entire search while using only $\Or(b/\epsilon)$ queries for constant $\gamma$. We achieve this by demanding higher confidence in the early rounds, when each trial costs less.

\paragraph{Accuracy of the final estimate.}
It suffices to retain $E_0$ until the interval has width at most $\epsilon$. Starting from $[-R,R]$ in \cref{eq:cayley-scales}, we choose the trial energy $E=x-2h$ in each round of the fuzzy binary search and update the interval using the threshold $\gamma^2/8$ as described in \cref{sec:cayley-test}. If the final interval contains $E_0=E_M$, its midpoint is within $\epsilon/2$ of $E_M$, leaving $\epsilon/2$ for classical postprocessing and rounding.

\paragraph{Choosing the circuit precision.}
We allow for two sources of error in the decision. Approximating the gates changes the ideal probability $p_E$ to $\widetilde p_E$, and sampling introduces a further deviation of $\widehat p_E$ from $\widetilde p_E$.

To bound the first error, let $D_h$ count the operations in one trial. We count each controlled query and the kinetic filter once per use, and all remaining gates individually. Since QET-U uses a constant number of single-qubit gates per query, \cref{thm:cayley-test} gives $D_h=\Or(b/h)$. We set the operator-norm error tolerance per operation to
\begin{equation*}
    \epsilon_{\rm op}=\frac{\gamma^2}{128D_h}.
\end{equation*}
Telescoping the product of operations bounds the change in the output state by $D_h\epsilon_{\rm op}$. The corresponding change in the probability of $00$ is at most twice as large,
\begin{equation*}
    |\widetilde p_E-p_E|\leq 2D_h\epsilon_{\rm op}=\gamma^2/64.
\end{equation*}
In either case of \cref{eq:cayley-decision}, $\widetilde p_E$ is still on the correct side of $\gamma^2/8$ by at least $\gamma^2/20$.

\paragraph{Choosing the number of trials at each resolution.}
We choose the number of trials so that the probability of discarding $E_0$ at resolution $h$ is at most $\epsilon/(100h)$. Condition on any sequence of earlier updates that retained $E_0$. Since either update is valid in the middle third, discarding $E_0$ requires a sampling error of at least $\gamma^2/20$. With
\begin{equation*}
    T_h=\left\lceil\frac{200}{\gamma^4}\log\frac{200h}{\epsilon}\right\rceil
\end{equation*}
independent trials, Hoeffding's inequality gives
\begin{equation*}
    \Pr\!\left(|\widehat p_E-\widetilde p_E|\geq\gamma^2/20\right)
    \leq 2\exp\!\left(-2T_h(\gamma^2/20)^2\right)
    \leq\frac{\epsilon}{100h}.
\end{equation*}

The bounds on the failure probabilities form a geometric series. In the last round, at resolution $h_*$, the width drops from $6h_*>\epsilon$ to $4h_*\leq\epsilon$. Thus $\epsilon/6<h_*\leq\epsilon/4$. The resolution $j$ rounds earlier is $h_*(3/2)^j$, so summing over the possible rounds of first failure gives
\begin{equation*}
    \Pr(\text{the search discards }E_0)
    \leq \frac{\epsilon}{100h_*}\sum_{j\geq0}(2/3)^j
    \leq\frac{9}{50}.
\end{equation*}
Consequently, $|\widehat E-E_M|\leq\epsilon$ with probability at least $1-9/50>2/3$.

\paragraph{Summing the query and gate costs.}
The cost per trial decreases geometrically as we count backwards, while the number of trials grows only linearly. At $h=h_*(3/2)^j$ we use $\Or(j+1)$ trials, each costing $\Or((b/\epsilon)(2/3)^j)$ queries by \cref{thm:cayley-test}. The total number of controlled applications of $U_E$ and $U_E^\dagger$ is therefore
\begin{equation}\label{eq:cayley-queries}
    \Or\left(\sum_h\frac{b}{h}\log\frac{200h}{\epsilon}\right)
    =\Or\left(\frac{b}{\epsilon}\sum_{j\geq0}(j+1)(2/3)^j\right)
    =\Or\left(\frac{b}{\epsilon}\right).
\end{equation}
Summing $T_h$ over the $\Or(\log(2b/\epsilon))$ rounds gives $\Or(\log^2(2b/\epsilon))$ copies of the trial state and one kinetic filter per copy. The filters add at most $\Or(b/\epsilon)$ operations of the same asymptotic cost as a query.

We can use a single upper bound on the gate cost per query in all rounds. Indeed, $1/\epsilon_{\rm op}=\Or(b/h)=\Or(b/\epsilon)$ and $b$ grows at most polynomially in the particle number. Excluding trial-state preparation, the total gate count from \cref{eq:cayley-queries} and \cref{tab:cayley-gates} is
\begin{equation}
    \underbrace{\Or\left(\frac b\epsilon\right)}_{\text{queries}}
    \times
    \underbrace{\begin{cases}
        \Or\left(N\,\polylog\frac{2NM}{\epsilon}\right), & \text{general systems}\\
        \Or\left(\eta\,\polylog\frac{2\eta M}{\epsilon}\right), & \text{fixed nuclei}
    \end{cases}}_{\text{gates per query}}.
\end{equation}
By \cref{eq:cayley-parameters}, multiplying $b$ by the number of moving particles gives $\Or(N^4)$ for general systems, $\Or(\eta^{10/3})$ for fermionic electrons with fixed nuclei and $\Or(\eta^2)$ for neutral systems with separated nuclei. This proves \cref{thm:cayley}.

Alternatively, given coherent access to the trial-state preparation circuit and its inverse, we can use binary amplitude estimation~\cite[Lemma~7]{LinTong2020}\cite[Lemma~12]{DongLinTong2022}. Indeed, the two cases in \cref{eq:cayley-decision} have a success amplitude gap of order $\gamma$. Thus, at each resolution $h$, it suffices to apply the circuit in \cref{fig:cayley}(b), including trial-state preparation, and its inverse a total of $\Or(\gamma^{-1}\log(200h/\epsilon))$ times to achieve the same failure probability. Summing over all resolutions as in \cref{eq:cayley-queries} gives a total query complexity of $\Or((b/(\gamma\epsilon))\log(32/\gamma))$.

\subsection{End-to-End Gate Complexity}\label{sec:end-to-end}

\Cref{thm:cayley} gives the gate complexity for a fixed spatial discretization. We now account for the spatial discretization errors and derive the end-to-end gate complexity for estimating the ground-state energy of the continuum Coulomb Hamiltonian.

Let $E_\ell$ and $E_{\rm cont}$ denote the ground-state energies in the periodic box and in the whole space, respectively. For fixed nuclei, both exclude the nuclear repulsion. Recall that in Case~3, we subtract the nuclear repulsion $s$ classically to recover the electronic ground-state energy, while $s=0$ in Cases~1 and~2. By the triangle inequality,
\begin{equation}\label{eq:cayley-total-error}
    |(\widehat E-s)-E_{\rm cont}|
    \leq \underbrace{|\widehat E-E_M|}_{\text{energy estimation}}
    +\underbrace{|E_M-(E_\ell+s)|}_{\text{spatial grid}}
    +\underbrace{|E_\ell-E_{\rm cont}|}_{\text{finite box}}.
\end{equation}

The spatial error bounds in \cref{lem:grid-energy} of \cref{app:cayley-spatial} tell us how to choose $\ell$ and $\Lambda_m$. Under the system and grid assumptions of \cref{thm:cayley}, suppose $\Lambda_m\geq1$ and the fixed nuclei, if present, lie in $[-\ell/8,\ell/8]^3$. Then
\begin{equation}\label{eq:cayley-spatial-errors}
\begin{aligned}
    |E_M-E_\ell|&\leq\frac{C N^2 b}{\sqrt{\Lambda_m}}, & |E_\ell-E_{\rm cont}|&\leq\frac{C N^3}{\ell} &&\text{for general systems},\\
    |E_M-(E_\ell+s)|&\leq\frac{C \eta^2 b}{\sqrt{\Lambda_m}}, & |E_\ell-E_{\rm cont}|&\leq\frac{C \eta^3}{\ell} &&\text{for fixed nuclei},
\end{aligned}
\end{equation}
where $C$ denotes the constant in \cref{lem:grid-energy} and $b$ is given by \cref{eq:cayley-parameters}. The grid error accounts for the momentum cutoff, sampling of the Coulomb potential, the treatment of collisions and the rounding of nuclear positions.

We allocate $\epsilon/3$ to each term in \cref{eq:cayley-total-error}. We run the algorithm at precision $\epsilon/3$ and choose the spatial discretization parameters to satisfy
\begin{equation}\label{eq:cayley-spatial-choice}
\begin{aligned}
    \ell&\geq\frac{3C N^3}{\epsilon}, &\Lambda_m&\geq\left(\frac{3C N^2 b}{\epsilon}\right)^2 &&\text{for general systems},\\
    \ell&\geq\frac{3C \eta^3}{\epsilon}, &\Lambda_m&\geq\left(\frac{3C \eta^2 b}{\epsilon}\right)^2 &&\text{for fixed nuclei}.
\end{aligned}
\end{equation}
In Case~3, since $b$ is of order $\eta$, the required momentum cutoff is of order $\eta^6/\epsilon^2$. Thus, taking $C\geq\sqrt{C_{\rm grid}}$ in \cref{eq:cayley-spatial-choice} also ensures that $\Lambda_m\geq C_{\rm grid}\eta^4$. With the assumed ground-space overlap on the chosen grid, we obtain
\begin{equation}
    |(\widehat E-s)-E_{\rm cont}|\leq\epsilon
\end{equation}
with probability at least $2/3$.

Since $\ell\Lambda_m=2\pi(m+1)$, the above choices allow us to take $M=(2m+1)^3$ polynomial in $N$ and $1/\epsilon$ for general systems. For fixed nuclei, the same conclusion holds with $N$ replaced by $\eta$, provided that the diameter of the nuclear configuration is polynomial in $\eta$ and $1/\epsilon$. Substituting these choices into \cref{eq:cayley-gates}, we obtain the end-to-end gate complexity
\begin{equation}\label{eq:cayley-end-to-end}
    \begin{cases}
        \widetilde{\Or}\left(N^4/\epsilon\right)
        & \text{for general Coulomb systems},\\[6pt]
        \widetilde{\Or}\left(\eta^{10/3}/\epsilon\right)
        & \text{for fermionic electrons with fixed nuclei},\\[6pt]
        \widetilde{\Or}\left(\eta^2/\epsilon\right)
        & \text{for neutral systems with separated nuclei}.
    \end{cases}
\end{equation}
Thanks to the polylogarithmic dependence on the basis size $M$, our algorithm retains both the particle-number dependence and the Heisenberg-limited $1/\epsilon$ scaling up to logarithmic factors, even after accounting for all spatial discretization errors.

\section{Fermionic Cayley Splitting with Kinetic Filtering}
\label{sec:fc}

We now prove \cref{thm:fc}. The question is how to exploit the cancellation between kinetic and potential energies while keeping both Cayley transforms easy to implement.

\subsection{Redistributing the kinetic energy}\label{sec:fc-split}

For $0<\lambda\leq1$, consider the splitting
\begin{equation}\label{eq:fc-redistribute}
    H_M-EI=\lambda(A_M-EI)+\big[B_M+(1-\lambda)(A_M-EI)\big].
\end{equation}
At $E=E_M$, the second term acting on $\psi_0$ gives $-\lambda(A_M-E_MI)\psi_0$. By \cref{lem:grid-neutral}, its norm is at most $C\lambda\eta$. How small can we take $\lambda$ while keeping both Cayley transforms easy to implement?

Let $P$ be the orthogonal projection onto the fermionic subspace, with permutations acting on both spatial and spin variables. We distinguish $P$ from the ground-space projection $P_0$. We take $\eta\geq4$, since for fewer electrons the original algorithm already gives \cref{eq:fc-gates}. Put $n_p=\lfloor\eta/2\rfloor$ electrons in the momentum basis and the remaining $n_x=\eta-n_p$ electrons in the position basis. Let $S$ denote the fixed set of electron registers represented in the position basis. With $A_i$ the kinetic energy of electron $i$, write
\begin{equation*}
    G_{ij}=G_\ell(x_i-x_j),\quad v_i=\sum_\kappa Z_\kappa G_\ell(x_i-\bar R_\kappa),\quad
    V_i=\sum_{j\ne i}G_{ij}-v_i.
\end{equation*}
Here $\bar R_\kappa$ is the grid point nearest to $R_\kappa$, and $G_\ell(0)=0$ on the grid. The potential $V_i$ includes the full interaction of electron $i$ with each of the other charges. Define
\begin{equation}\label{eq:fc-half}
\begin{aligned}
    H_{\rm half}&=A_{\rm half}+B_{\rm half},
    \quad
    A_{\rm half}=\frac{\eta}{n_p}\sum_{i\notin S} A_i,
    \\
    B_{\rm half}&=\frac{\eta(\eta-1)}{n_x(n_x-1)}
    \sum_{\substack{i<j\\ i,j\in S}}G_{ij}
    -\frac{\eta}{n_x}\sum_{i\in S}v_i+sI .
\end{aligned}
\end{equation}
We retain the full nuclear repulsion $s$ in \cref{eq:cayley-shift}. Since $A_{\rm half}$ and $B_{\rm half}$ act on disjoint sets of electron registers, they are diagonal in the same basis.

Why do we use these coefficients? Averaging over all choices of $S$ of size $n_x$, each electron belongs to $S$ with probability $n_x/\eta$, and each pair belongs to $S$ with probability $n_x(n_x-1)/(\eta(\eta-1))$. Note that averaging is only used in the proof, and the circuit uses a single fixed partition throughout. Between any two fermionic vectors the matrix elements are the same for every choice of $S$, since the signs from permuting the two vectors cancel. Thus for \emph{any fixed choice} of $S$,
\begin{equation}\label{eq:fc-compression}
    PA_{\rm half}P=A_MP,\quad PB_{\rm half}P=B_MP.
\end{equation}
Indeed, for any permutation $\sigma$ of the electrons, the
corresponding permutation operator $P_\sigma$ satisfies
\begin{equation}
    PP_\sigma=P_\sigma P=\operatorname{sgn}(\sigma)P.
\end{equation}
Thus, for any $i$, choosing $\sigma$ such that $\sigma(1)=i$,
we have
\begin{equation}
    PA_iP=PP_\sigma A_1P_\sigma^{-1}P=PA_1P,
\end{equation}
because $
P_\sigma P=\operatorname{sgn}(\sigma)P$. Consequently,
\begin{equation}
    PA_{\rm half}P
    =\frac{\eta}{n_p}\sum_{i\notin S}PA_iP
    =\eta PA_1P
    =PA_MP=A_MP,
\end{equation}
where the last equality follows from the permutation symmetry
of $A_M$. Similarly, since
\begin{equation}
    PG_{ij}P=PG_{12}P,\quad Pv_iP=Pv_1P,
\end{equation}
we obtain
\begin{equation}
\begin{aligned}
    PB_{\rm half}P
    &=\frac{\eta(\eta-1)}{n_x(n_x-1)}
    \binom{n_x}{2}PG_{12}P
    -\frac{\eta}{n_x}n_x Pv_1P+sP\\
    &=\binom{\eta}{2}PG_{12}P-\eta Pv_1P+sP\\
    &=PB_MP=B_MP.
\end{aligned}
\end{equation}

The choice of $\lambda$ is determined by how far $H_{\rm half}f$ can lie outside the fermionic subspace. Indeed, by \cref{eq:fc-compression}, $(H_{\rm half}-H_M)f=(I-P)H_{\rm half}f$ for every fermionic $f$.

\begin{lemma}[Fluctuation of the energy of a fixed partition]\label{lem:fc-fluctuation}
Under the assumptions of \cref{thm:fc}, for $\eta\geq4$ every fermionic grid vector $f$ satisfies
\begin{equation}\label{eq:fc-fluctuation}
    \norm{(H_{\rm half}-H_M)f}
    \leq C\eta^{2/3}\big(\norm{(H_M-E_MI)f}+\norm f\big),
\end{equation}
where $C$ is independent of $\eta$, $M$ and $\ell$.
\end{lemma}

Where does the power $2/3$ come from? By antisymmetry, averaging the squared norm in \cref{eq:fc-fluctuation} over all partitions of the same size leaves it unchanged. Consider first a normalized ground state on the continuous torus. The individual kinetic and potential energies contribute at most $C\eta\polylog(2\eta)$ to this average. The long-range part of the squared Coulomb interactions gives the larger bound $C\eta^{4/3}$. Taking the square root gives $\eta^{2/3}$. In \cref{app:fc}, we extend this argument to arbitrary fermionic states in the Hamiltonian domain and show that the same bound holds on the grid.

We therefore take
\begin{equation}\label{eq:fc-potential}
    \lambda=\eta^{-1/3},\quad
    V_E=B_{\rm half}+(1-\lambda)(A_{\rm half}-EI).
\end{equation}
Indeed, on the ground state,
\begin{equation*}
    V_{E_M}\psi_0=(H_{\rm half}-H_M)\psi_0-\lambda(A_{\rm half}-E_MI)\psi_0.
\end{equation*}
The first term is of order at most $\eta^{2/3}$ by \cref{lem:fc-fluctuation}. Recall that in the original Cayley splitting, we have $\norm{B_M\psi_0}=\Or(\eta)$ in Case~3. By exploiting the cancellation between kinetic and potential energies within a single Cayley transform, we now obtain $\norm{V_{E_M}\psi_0}=\Or(\eta^{2/3})$. This improvement allows us to reduce the energy scale $b$ from order $\eta$ to order $\eta^{2/3}$ at the final search resolution, leading to a corresponding reduction in the query complexity and ultimately in the gate count from quadratic to subquadratic in $\eta$, up to logarithmic factors. The second has the same bound since $\norm{A_{\rm half} f}\leq3\norm{A_M f}$ in the momentum basis and $\norm{A_M\psi_0}+|E_M|\leq C\eta$ by \cref{lem:grid-neutral}. This is where the improvement over the energy scale of order $\eta$ enters.

\subsection{Exact phase cancellation and kinetic filtering}\label{sec:fc-filter}

There is one subtlety in using \cref{eq:fc-compression}. Applying the Cayley transform of $V_E$ can take a fermionic state out of the fermionic subspace. We specify the kinetic phase on the orthogonal complement as well. With $\mathcal C$ as in \cref{eq:def_caylay_transform}, set
\begin{equation}\label{eq:fc-unitary}
    U_A=\mathcal C\big(\lambda(A_M-EI)\big)P-(I-P),\quad
    U_E=U_A\mathcal C(V_E).
\end{equation}
In this section $U_E$ and $F_E$ denote the operators for this variant. Since $A_M$ commutes with $P$, $U_A$ is unitary. We use the kinetic Cayley transform on the fermionic subspace and extend it by $-I$ on its orthogonal complement. This makes $I+U_A$ vanish on that complement. In particular, the filter in \cref{eq:kinetic-filter} becomes
\begin{equation}\label{eq:fc-filter}
    F_E=\frac{I+U_A}{2}
    =\left(I+i\frac{\lambda(A_M-EI)}{b}\right)^{-1}P.
\end{equation}
On the fermionic input it still suffices to compute the total kinetic energy in the momentum basis. The kinetic filter acts on the scale $b/\lambda$. Thus, when $b$ is of order $\eta^{2/3}$, the filter still acts on the original energy scale of order $\eta$.

To see why the extension in \cref{eq:fc-unitary} preserves the exact eigenvalue correspondence, use the notation of \cref{app:comparison-identity} with $G=I+iV_E/b$ and $D_E=b(I-U_E)/(2i)$. Expanding the product on the full register space gives
\begin{equation}\label{eq:fc-full}
    D_E G=-ib(I-P)+F_E\big(\lambda(A_M-EI)+V_E\big).
\end{equation}
By \cref{eq:fc-compression}, for every fermionic $f$ we recover precisely the identity used in \cref{eq:cayley-factor},
\begin{equation}\label{eq:fc-identity}
    D_E Gf=F_E(H_M-EI)f .
\end{equation}
Conversely, if $U_E Gf=Gf$, applying $I-P$ to \cref{eq:fc-full} gives $f=Pf$. Since $G$ is invertible and $F_E$ is injective on the fermionic subspace, $U_E$ has eigenvalue $1$ if and only if $E$ is a fermionic eigenvalue of $H_M$.

\paragraph{Comparison of spectral weights.}
We retain the initial search interval in \cref{eq:cayley-scales} for Case~3. At resolution $h$, the choice $E=x-2h$ in \cref{sec:cayley-search} gives $|E-E_M|\leq5h$ whenever the current interval contains $E_M$. We use this information to choose the Cayley scale separately at each resolution. By \cref{lem:fc-fluctuation,lem:grid-neutral} and
\begin{equation*}
    V_E=(H_{\rm half}-H_M)+(H_M-EI)-\lambda(A_{\rm half}-EI),
\end{equation*}
we may choose $\beta=C\eta^{2/3}$ with a sufficiently large fixed $C\geq1$ so that for all fermionic $f$,
\begin{equation}\label{eq:fc-local}
    \norm{V_E f}\leq\beta\big(\norm{(H_M-EI)f}+2R_h\norm f\big),\quad
    R_h=1+3h .
\end{equation}
Indeed, the norm of the first term acting on $f$ is at most $C\eta^{2/3}(\norm{(H_M-EI)f}+(1+5h)\norm f)$. For the last term we use $|E|\leq C\eta$ throughout the search and $\norm{A_M f}\leq C(\norm{(H_M-EI)f}+\eta\norm f)$. We take
\begin{equation}\label{eq:fc-scale}
    b=b_h=\frac{128\beta R_h}{\gamma}.
\end{equation}

With this choice, the spectral comparison in \cref{eq:comparison} holds with the same phase windows as in \cref{eq:cayley-window}. The energy projectors act on the fermionic subspace, whereas the phase projectors act on the full space. We prove the comparison in \cref{app:fc-comparison}.

\subsection{Circuit implementation and gate count}\label{sec:fc-circuit}

\begin{proof}[Proof of \cref{thm:fc} assuming \cref{lem:fc-fluctuation}]
We use the circuit of \cref{sec:cayley-test} with \cref{eq:fc-unitary,eq:fc-filter,eq:fc-scale}. Only the implementation of a query and the sum over resolutions change.

\emph{The mixed basis.} Apply the QFT only to the electrons in $S$. The kinetic part of $V_E$ is evaluated on the remaining momentum registers. To compute $B_{\rm half}$, use \cref{app:cayley-sum} once for the electrons in $S$ interacting with each other and the fixed nuclei, and once for these electrons alone. The difference gives the electron-nucleus interaction, with the nucleus-only term removed as in \cref{sec:cayley-phases}. After isolating the two interaction sums, we apply the weights in \cref{eq:fc-half}, add $s$ once at the original nuclear positions, compute the Cayley phase and undo the arithmetic and QFTs.

\emph{The kinetic phase.} For the initial filter, $P\psi_{\rm trial}=\psi_{\rm trial}$, so the implementation in \cref{sec:cayley-test} only requires replacing $b$ by $b_h/\lambda$. Inside $U_E$, we must implement \cref{eq:fc-unitary} on arbitrary inputs. We use reversible sorting to test antisymmetry coherently. We apply the kinetic Cayley phase on the accepting branch and $-I$ on the other branch, then undo the test. As shown in \cref{app:fc-sorting}, each controlled query to $U_E$ or its adjoint costs
\begin{equation*}
    \Or\!\left(\eta\polylog\frac{2\eta M}{\epsilon_{\rm op}}\right)
\end{equation*}
one- and two-qubit gates.

\emph{Summing over the search.} The spectral comparison in \cref{app:fc-comparison} gives \cref{eq:cayley-decision} by the proof of \cref{thm:cayley-test}. We keep $T_h$ and $\epsilon_{\rm op}$ from \cref{sec:cayley-total}, now with $D_h=\Or_\gamma(b_h/h)$. If $h_*$ is the final resolution, the round $j$ steps earlier has $h=h_*(3/2)^j$, $T_h=\Or_\gamma(j+1)$ and $b_h/h=\Or_\gamma(\eta^{2/3}(1+1/h))$. Over $J_{\rm search}=\Or(\log(2\eta/\epsilon))$ rounds the total number of queries is
\begin{equation*}
    \Or_\gamma\!\left(\eta^{2/3}\sum_{j=0}^{J_{\rm search}-1}(j+1)
        \left(1+\frac{(2/3)^j}{\epsilon}\right)\right)
    =\Or_\gamma\!\left(\eta^{2/3}\left(\log^2\frac{2\eta}{\epsilon}+\frac1\epsilon\right)\right).
\end{equation*}
Since $\epsilon_{\rm op}^{-1}=\Or_\gamma(\eta^{2/3}(1+1/\epsilon))$ uniformly over the search, multiplying by the gate count per query gives \cref{eq:fc-gates}. The trial copy count is $\Or_\gamma(\log^2(2\eta/\epsilon))$. The Hamiltonian being discretized is unchanged. We retain the Case~3 spatial scale of order $\eta$ in \cref{eq:cayley-spatial-choice}, independently of $b_h$. In particular, $\Lambda_m$ of order $\eta^6/\epsilon^2$ suffices. The end-to-end bound follows from \cref{sec:end-to-end}.
\end{proof}

\section*{Acknowledgments}

This material is based upon work supported by the U.S. Department of Energy, Office of Science, Accelerated Research in Quantum Computing Centers, Quantum Utility through Advanced Computational Quantum Algorithms, Grant No. DE-SC0025572 (D.F. and Y.T.).
D.F. acknowledges the support from  National Science Foundation via the NSF CAREER award DMS-2438074.
This work was partially funded by an unrestricted gift from the Google Academic Research Awards (Y.T.).
Derivations in this work were developed with the assistance of GPT-6.2 and GPT-6.3.

\bibliographystyle{unsrt}
\bibliography{ref}

\appendix

\section{A quantum walk interpretation of Cayley splitting}
\label{app:cayley-walk}

In this section, we show that Cayley splitting admits a geometric interpretation as a quantum walk defined by two reflections.

Recall that for a Hermitian operator $T$ on a Hilbert space $\mathcal H$, its graph is the subspace
\begin{equation}
    \operatorname{graph}(T)
    :=\left\{
    \begin{pmatrix}
        \psi\\ T\psi
    \end{pmatrix}
    :\psi\in\mathcal H
    \right\}
    \subset\mathcal H\oplus\mathcal H.
\end{equation}
We denote by $R_T$ the reflection about $\operatorname{graph}(T)$, i.e., $R_T=2P_{\operatorname{graph}(T)}-I$, where $P_{\operatorname{graph}(T)}$ is the orthogonal projection onto $\operatorname{graph}(T)$. Identifying $\mathcal H\oplus\mathcal H$ with $\mathbb C^2\otimes\mathcal H$, we write
\begin{equation}
    \ket{\pm i}:=\frac{\ket{0}\pm i\ket{1}}{\sqrt{2}}.
\end{equation}

\begin{prop}[Quantum walk interpretation of Cayley splitting]
\label{prop:cayley-walk}
Let $A$ and $B$ be Hermitian matrices and let $b>0$ and $E\in\mathbb R$. Consider the quantum walk defined by the product of two reflections
\begin{equation}
    W_E:=R_{(A-EI)/b}R_{-B/b}.
\end{equation}
Then, for every $\psi\in\mathcal H$,
\begin{equation}
    W_E(\ket{+i}\otimes\psi)
    =\ket{+i}\otimes U_E\psi,
\end{equation}
where $U_E=\mathcal C(A-EI)\mathcal C(B)$ is the Cayley splitting defined in \cref{eq:cayley-product}. In particular, $\ket{+i}\otimes\mathcal H$ is an invariant subspace of $W_E$, on which the quantum walk acts precisely as $U_E$.
\end{prop}

\begin{proof}
By the Hermiticity of $T$, we have
\begin{equation}
    \begin{pmatrix}
        \psi\\ T\psi
    \end{pmatrix}
    \in\operatorname{graph}(T),
    \quad
    \begin{pmatrix}
        -T\psi\\ \psi
    \end{pmatrix}
    \in\operatorname{graph}(T)^\perp.
\end{equation}
The reflection $R_T$ therefore leaves the first vector unchanged and reverses the sign of the second. Observing that
\begin{equation}
    \sqrt{2}\ket{\pm i}\otimes(I\mp iT)\psi
    =
    \begin{pmatrix}
        \psi\\ T\psi
    \end{pmatrix}
    \pm i
    \begin{pmatrix}
        -T\psi\\ \psi
    \end{pmatrix},
\end{equation}
we immediately obtain
\begin{equation}
    R_T\big(\ket{\pm i}\otimes(I\mp iT)\psi\big)
    =\ket{\mp i}\otimes(I\pm iT)\psi.
\end{equation}
Since $I\mp iT$ is invertible, it follows that
\begin{equation}
    R_T(\ket{\pm i}\otimes\psi)
    =\ket{\mp i}\otimes
    (I\pm iT)(I\mp iT)^{-1}\psi.
\end{equation}
Applying this identity with $T=-B/b$ and $T=(A-EI)/b$, respectively, gives
\begin{equation}
\begin{aligned}
    R_{-B/b}(\ket{+i}\otimes\psi)
    &=\ket{-i}\otimes\mathcal C(B)\psi,\\
    R_{(A-EI)/b}(\ket{-i}\otimes\psi)
    &=\ket{+i}\otimes\mathcal C(A-EI)\psi.
\end{aligned}
\end{equation}
Consequently,
\begin{equation}
\begin{aligned}
    W_E(\ket{+i}\otimes\psi)
    &=R_{(A-EI)/b}R_{-B/b}(\ket{+i}\otimes\psi)\\
    &=\ket{+i}\otimes\mathcal C(A-EI)\mathcal C(B)\psi\\
    &=\ket{+i}\otimes U_E\psi,
\end{aligned}
\end{equation}
which completes the proof.
\end{proof}
This geometric interpretation also explains the exact phase cancellation in \cref{eq:eigenvalue_prob_U_E}. Indeed, if $H\psi_0=E_0\psi_0$, then
\begin{equation}
    \begin{pmatrix}
        \psi_0\\ -B\psi_0/b
    \end{pmatrix}
    \in
    \operatorname{graph}((A-E_0I)/b)
    \cap
    \operatorname{graph}(-B/b).
\end{equation}
Both reflections leave this vector unchanged, so it is an eigenvector of $W_{E_0}$ with eigenvalue $1$. Its component in the invariant subspace $\ket{+i}\otimes\mathcal H$ is given by
\begin{equation}
    (\bra{+i}\otimes I)
    \begin{pmatrix}
        \psi_0\\ -B\psi_0/b
    \end{pmatrix}
    =\frac{1}{\sqrt{2}}
    \left(I+i\frac{B}{b}\right)\psi_0
    =\frac{1}{\sqrt{2}}\tilde\psi_0.
\end{equation}
Thus, we recover precisely the eigenvector of $U_{E_0}$ derived algebraically in \cref{eq:eigenvalue_prob_U_E}.

\section{Continuum estimates}\label{app:cayley-continuum}

For general Coulomb systems, we derived \cref{eq:V_psi0_choice_b} from the many-body Coulomb-Hardy inequality in \cref{sec:cayley}. We prove the remaining two continuum estimates here.

\subsection{The fermionic Coulomb-Hardy inequality}\label{sec:pf_fermionic_hardy}

We now establish a fermionic improvement of the many-body Hardy estimates in~\cite{FangWuSoffer2025,FangWu2026,FangZhang2026}, as anticipated in~\cite{FangZhang2026}. By exploiting fermionic antisymmetry, we improve the dependence on the particle number from $\eta^{3/2}$ to $\eta^{7/6}$.
\begin{proof}[Proof of \cref{lem:fermionic-hardy}]
We first show that for every $y\in\mathbb{R}^3$ and every fermionic wave function $f\in H^1(\mathbb{R}^{3\eta})$, suppressing the spin variables, we have
\begin{equation}\label{eq:fermionic-hardy-one-center}
    \norm{\sum_{i=1}^{\eta}\frac{f}{|x_i-y|}}_2
    \leq C\eta^{1/6}\norm{\nabla f}_2.
\end{equation}
By translation invariance, it suffices to consider $y=0$.

We recall that the eigenvalues of the hydrogenic Hamiltonian $-\Delta/2-Z/|x|$ are $-Z^2/(2n^2)$, with spatial multiplicity $n^2$, $n\in\mathbb{N}^+$. By the Pauli exclusion principle, summing the lowest $\eta$ one-particle eigenvalues gives, for every $Z>0$,
\begin{equation}
    \sum_{i=1}^{\eta}
    \left(-\frac12\Delta_{x_i}-\frac{Z}{|x_i|}\right)
    \geq -CZ^2\eta^{1/3}
\end{equation}
on the fermionic subspace (see, e.g.,~\cite{Lieb1976,Nam2012}). Consequently,
\begin{equation}
    \sum_{i=1}^{\eta}
    \left\langle f,\frac{1}{|x_i|}f\right\rangle
    \leq \frac{1}{2Z}\norm{\nabla f}_2^2
    +CZ\eta^{1/3}\norm{f}_2^2.
\end{equation}
Optimizing over $Z>0$, we obtain
\begin{equation}\label{eq:fermionic-hardy-form}
    \sum_{i=1}^{\eta}
    \left\langle f,\frac{1}{|x_i|}f\right\rangle
    \leq C\eta^{1/6}\norm{f}_2\norm{\nabla f}_2.
\end{equation}

We now derive \cref{eq:fermionic-hardy-one-center} from \cref{eq:fermionic-hardy-form}. The case $\eta=1$ follows directly from the three-dimensional Hardy inequality. For $\eta\geq 2$, we divide the electrons into two groups of approximately equal size and let $\eta_1=\lfloor\eta/2\rfloor$. By antisymmetry, all the cross terms in the following expansion are equal. Thus,
\begin{equation}
\begin{aligned}
    \norm{\sum_{i=1}^{\eta}\frac{f}{|x_i|}}_2^2
    = & \sum_{i=1}^{\eta}\norm{\frac{f}{|x_i|}}_2^2
    +\frac{\eta(\eta-1)}{\eta_1(\eta-\eta_1)}
    \left\langle\sum_{i=1}^{\eta_1}\frac{f}{|x_i|},
    \sum_{j=\eta_1+1}^{\eta}\frac{f}{|x_j|}\right\rangle\\
    \leq & 4\norm{\nabla f}_2^2
    +4\left\langle\sum_{i=1}^{\eta_1}\frac{f}{|x_i|},
    \sum_{j=\eta_1+1}^{\eta}\frac{f}{|x_j|}\right\rangle,
\end{aligned}
\end{equation}
where we used the three-dimensional Hardy inequality and the fact that $\eta(\eta-1)\leq 4\eta_1(\eta-\eta_1)$.

For fixed $x_{\eta_1+1},\ldots,x_\eta$ and their spin variables, $f$ remains antisymmetric in the first $\eta_1$ electrons. Applying \cref{eq:fermionic-hardy-form} to the first $\eta_1$ electrons and then the Cauchy-Schwarz inequality in the remaining variables, we obtain
\begin{equation}
   \left\langle\sum_{i=1}^{\eta_1}\frac{f}{|x_i|},
    \sum_{j=\eta_1+1}^{\eta}\frac{f}{|x_j|}\right\rangle
    \leq  C\eta_1^{1/6}
    \norm{\sum_{j=\eta_1+1}^{\eta}\frac{f}{|x_j|}}_2
    \left(\sum_{i=1}^{\eta_1}\norm{\nabla_{x_i}f}_2^2\right)^{1/2}
    \leq C\eta^{1/6}
    \norm{\sum_{i=1}^{\eta}\frac{f}{|x_i|}}_2
    \norm{\nabla f}_2.
\end{equation}
Combining the above two estimates and applying Young's inequality yields
\begin{equation}
    \norm{\sum_{i=1}^{\eta}\frac{f}{|x_i|}}_2^2
    \leq C\eta^{1/3}\norm{\nabla f}_2^2,
\end{equation}
which completes the proof of \cref{eq:fermionic-hardy-one-center}.

For the electron-nucleus interactions, applying \cref{eq:fermionic-hardy-one-center} with $y=R_\kappa$ and summing over $\kappa$ gives
\begin{equation}
    \norm{\sum_{i=1}^{\eta}\sum_{\kappa=1}^{N_{\rm nuc}}
    \frac{Z_\kappa f}{|x_i-R_\kappa|}}_2
    \leq C Z_{\rm tot}\eta^{1/6}\norm{\nabla f}_2.
\end{equation}
Similarly, for the electron-electron interactions, fixing $x_j$ and its spin variable and applying \cref{eq:fermionic-hardy-one-center} to the remaining $\eta-1$ electrons with $y=x_j$, we obtain, after integration in $x_j$ and summation over its spin,
\begin{equation}
    \norm{\sum_{i\ne j}\frac{f}{|x_i-x_j|}}_2
    \leq C(\eta-1)^{1/6}
    \left(\sum_{i\ne j}\norm{\nabla_{x_i}f}_2^2\right)^{1/2}.
\end{equation}
Summing over $j$ yields
\begin{equation}
    \norm{\sum_{i<j}\frac{f}{|x_i-x_j|}}_2
    \leq \frac12\sum_{j=1}^{\eta}
    \norm{\sum_{i\ne j}\frac{f}{|x_i-x_j|}}_2
    \leq C(\eta-1)\eta^{1/6}\norm{\nabla f}_2.
\end{equation}
Combining the electron-electron and electron-nucleus estimates and using $\norm{\nabla f}_2=\norm{|p|f}_2$ proves \cref{eq:fermionic-hardy} by density.
\end{proof}

\subsection{Stability of matter and charge screening}\label{app:cayley-energy}

\begin{lemma}\label{lem:neutral-potential}
Consider $\eta$ electrons interacting with $N_{\rm nuc}$ fixed nuclei at $R_\kappa\in\mathbb R^3$ with positive integer charges $Z_\kappa$. Suppose that $Z_{\rm tot}=\eta$, $Z_\kappa\leq Z_{\max}$ and $|R_\kappa-R_\lambda|\geq d>0$ for $\kappa\ne\lambda$. Adding the nuclear repulsion to the electronic potential in \cref{eq:continuum-hamiltonian} gives the whole-space Hamiltonian $A+V$, where
\begin{equation*}
    A=-\frac12\sum_{i=1}^\eta\Delta_{x_i},\quad
    V(x)=\sum_{i<j}\frac1{|x_i-x_j|}
    -\sum_{i,\kappa}\frac{Z_\kappa}{|x_i-R_\kappa|}
    +\sum_{\kappa<\lambda}\frac{Z_\kappa Z_\lambda}{|R_\kappa-R_\lambda|}.
\end{equation*}
Let $\psi_0$ be a normalized fermionic ground state of $A+V$ on $\mathbb R^{3\eta}$ with energy $E_0$. Then
\begin{equation}\label{eq:neutral-potential}
    \norm{V\psi_0}_2\leq C\eta,
\end{equation}
where $C$ depends only on $Z_{\max}$ and $d$. Here and below we suppress the spin variables.
\end{lemma}

\begin{proof}
We first show that $|E_0|+\norm{\nabla\psi_0}_2^2\leq C\eta$. For the upper bound on $E_0$, we construct a trial state consisting of neutral atoms (see also~\cite[Sec.~3.3.1]{HainzlLewinSolovej2009}). Around each $R_\kappa$, we place $Z_\kappa$ electrons in smooth, normalized radial orbitals supported on disjoint concentric annuli in $B(R_\kappa,d/4)$, chosen by translating a fixed family of $Z_{\max}$ orbitals. By neutrality, we have exactly $\eta$ orbitals. In the corresponding Slater determinant, the direct Coulomb interaction between distinct atoms vanishes by Newton's theorem, and the exchange terms vanish by disjointness of the supports. Since each atom contributes at most a constant, $E_0\leq C N_{\rm nuc}\leq C\eta$.

For the lower bound, we apply stability of matter~\cite{LiebThirring1975} to $\frac12 A+V$, keeping half of the kinetic energy. Since the stability bound is uniform in the nuclear positions, a dilation by a factor of two gives $\frac12 A+V\geq-C\eta I$. Thus
\begin{equation}\label{eq:neutral-kinetic}
    \frac14\norm{\nabla\psi_0}_2^2-C\eta
    \leq \braket{\psi_0,(A+V)\psi_0}=E_0\leq C\eta.
\end{equation}

To estimate $\norm{V\psi_0}_2$, we use the smooth cutoff decomposition in~\cite[Eqs.~(16)--(18)]{FangWuSoffer2025} only for the attractive interactions. Let $0\leq\chi\leq1$ be smooth, equal to one on $B(0,d/4)$ and supported in $B(0,d/3)$. Write $V=V_r+V_s$, where
\begin{equation*}
    V_s(x)=-\sum_{i,\kappa}Z_\kappa\frac{\chi(x_i-R_\kappa)}{|x_i-R_\kappa|}.
\end{equation*}
By Cauchy-Schwarz in $i$, disjointness of the nuclear neighborhoods and the three-dimensional Hardy inequality, we have
\begin{equation}\label{eq:neutral-local}
\begin{aligned}
    \norm{V_s\psi_0}_2^2
    &\leq 4Z_{\max}^2\eta\sum_{i,\kappa}
    \norm{\nabla_{x_i}\big(\chi(x_i-R_\kappa)\psi_0\big)}_2^2\\
    &\leq C\eta\big(\norm{\nabla\psi_0}_2^2+\eta\big)\leq C\eta^2,
\end{aligned}
\end{equation}
where the last inequality follows from \cref{eq:neutral-kinetic}.

For $V_r$, we apply the electrostatic inequality of Dyson-Lenard~\cite[Theorem~6]{DysonLenard1967} with all radii equal to $d/8$. Since the correction in~\cite[Eq.~(4.3)]{DysonLenard1967} is bounded between zero and $\mathbf 1_{\{r\leq d/4\}}/r$, all the attractive corrections are covered by $V_s$. Hence
\begin{equation*}
    V_r\geq-\frac4d\left(\eta+\sum_\kappa Z_\kappa^2\right)\geq-C\eta.
\end{equation*}
Moreover, $\Delta V_r\leq C\eta$ in the sense of distributions. Indeed, the electron-electron repulsion contributes $-8\pi\sum_{i<j}\delta(x_i-x_j)$, while the Laplacian of each remaining electron-nucleus term is bounded and supported on $d/4\leq |x_i-R_\kappa|\leq d/3$. For each $i$ these annuli are disjoint. Thus, for $\psi\in C_c^\infty(\mathbb R^{3\eta})$, integration by parts gives
\begin{equation}\label{eq:neutral-cross}
    2\Re\braket{A\psi,V_r\psi}
    =\int V_r|\nabla\psi|^2\dd x-\frac12\langle\Delta V_r,|\psi|^2\rangle
    \geq-C\eta\big(\norm{\nabla\psi}_2^2+\norm{\psi}_2^2\big).
\end{equation}
By Hardy's inequality and density, the lower bound extends to $H^2(\mathbb R^{3\eta})$. Taking $\psi=\psi_0$ and using \cref{eq:neutral-kinetic,eq:neutral-local}, we obtain
\begin{equation*}
    \norm{V_r\psi_0}_2^2
    \leq\norm{(A+V_r)\psi_0}_2^2+C\eta^2
    =\norm{(E_0-V_s)\psi_0}_2^2+C\eta^2\leq C\eta^2.
\end{equation*}
Combining this with \cref{eq:neutral-local} gives \cref{eq:neutral-potential}.
\end{proof}

\section{Estimates for the discretized Hamiltonian}\label{app:cayley}

For each of the three systems in \cref{thm:cayley}, we prove the discrete potential bound in \cref{lem:cayley-energy} and the energy bound used in \cref{eq:cayley-scales}. On the continuous torus, let $H_\ell=A_\ell+V_\ell$ be the periodic Hamiltonian obtained by replacing each Coulomb kernel by $G_\ell$, and let $E_\ell$ be its lowest energy in the prescribed symmetry sector. For fixed nuclei, $V_\ell$ excludes the nuclear repulsion. Since the grid Hamiltonian $H_M$ in \cref{eq:cayley-grid-H} includes the shift $s$ in \cref{eq:cayley-shift}, we compare $H_M$ with $H_\ell+sI$ and $E_M$ with $E_\ell+s$.

Write $\mathbb T_\ell=\mathbb R/(\ell\mathbb Z)$ and suppress the product dimension in the many-particle norm $\norm{\cdot}_{2,\mathbb T_\ell}$. The grid has $n=2m+1=M^{1/3}$ points in each direction and spacing $a=\ell/n$. We identify a grid state $\psi$ with its trigonometric interpolant $f$ in the retained plane-wave space. The position amplitudes of $\psi$ are the sampled values of $f$ multiplied by $a^{3/2}$ per particle. Thus the grid norm of $f$ uses weight $a^3$ per particle. This identification is unitary by Parseval, and $A_M f=A_\ell f$. In $V_{\rm grid}$, we round each fixed nucleus to a nearest grid point and set the contribution of coincident pairs to zero. We evaluate $s$ at the original nuclear positions.

For general systems, the masses are uniformly bounded above and away from zero. In Case~3, the separation condition on the torus refers to periodic distances. The constants in these bounds are independent of the particle number, $M$ and $\ell$. We prove the spatial discretization error bounds in \cref{app:cayley-spatial}.

\subsection{Case 1. General Coulomb systems}\label{app:cayley-hardy}

\begin{lemma}\label{lem:grid-general}
Consider the $N$ moving particles in the first case of \cref{thm:cayley}. For every $\psi$ in the prescribed discrete symmetry sector, we have
\begin{equation*}
    \norm{B_M\psi}\leq C\left(N^{3/2}\norm{A_M^{1/2}\psi}+\frac{N^2}{\ell}\norm{\psi}\right).
\end{equation*}
In particular,
\begin{equation*}
    \norm{B_M\psi}\leq C\big(\norm{H_M\psi}+N^3\norm{\psi}\big),\quad
    |E_M|\leq CN^3.
\end{equation*}
\end{lemma}

\begin{proof}
Let $|x-y|$ denote periodic distance. For a grid point $y$ and a one-particle function $u$ in the retained plane-wave space, we claim that
\begin{equation}\label{eq:cayley-interpolation}
    a^3\sum_{x\ne y}\frac{|u(x)|^2}{|x-y|^p}
    \leq C\int_{\mathbb T_\ell^3}\frac{|u(z)|^2}{|z-y|^p}\dd z,\quad p=1,2.
\end{equation}
Indeed, inserting a smooth Fourier cutoff equal to one on the retained modes gives
\begin{equation*}
    |u(x)|^2\leq C a^{-3}\int_{\mathbb T_\ell^3}
    (1+|x-z|/a)^{-6}|u(z)|^2\dd z.
\end{equation*}
To see this, take a fixed smooth compactly supported multiplier equal to one on $[-1,1]^3$ and evaluate it at the Fourier indices divided by $n$. By Poisson summation its convolution kernel is the periodization of a Schwartz function rescaled by $a$, so the inequality follows by Cauchy-Schwarz. For $x\ne y$, we have $|z-y|/|x-y|\leq1+|x-z|/a$. Summing over $x$ gives \cref{eq:cayley-interpolation} since $\sum_x(1+|x-z|/a)^{-4}\leq C$.

By the periodic Hardy inequality~\cite[Eq.~(99)]{FangZhang2026}, for every $y$ on the torus,
\begin{equation*}
    \left\|\frac{u}{|x-y|}\right\|_{2,\mathbb T_\ell^3}
    \leq C\big(\norm{\nabla u}_{2,\mathbb T_\ell^3}+\ell^{-1}\norm{u}_{2,\mathbb T_\ell^3}\big).
\end{equation*}
By \cref{eq:cayley-interpolation} with $p=2$, the same bound holds on the grid for a grid point $y$, with the contribution at $x=y$ set to zero.

For general particles, we apply the one-particle bound with the other particle held fixed. Each particle occurs in at most $N-1$ pairs, and $\sum_i\norm{\nabla_{x_i}f}\leq\sqrt{N}\norm{\nabla f}$. On the grid, Parseval in the remaining coordinates gives the same bound on the gradients as on the torus. Summing over pairs therefore gives a gradient term of order $N^{3/2}\norm{\nabla f}$ and a localization error of order $N^2\ell^{-1}\norm f$.

By scaling, $G_\ell(x)=\ell^{-1}G_1(x/\ell)$, and subtracting the Coulomb singularity leaves a bounded function on the unit cell. Replacing $1/|x|$ by $G_\ell$ therefore costs at most $C/\ell$ per unit charge product away from a collision. On the grid both contributions are set to zero at a collision. Using the upper bound on the masses and taking $C_{\mathrm{CH}}$ of order $N^{3/2}$, we obtain
\begin{equation}\label{eq:cayley-grid-general}
    \norm{B_M\psi}\leq C\big(C_{\mathrm{CH}}\norm{A_M^{1/2}\psi}+N^2\ell^{-1}\norm{\psi}\big).
\end{equation}
The same estimate holds for $V_\ell$ on the continuous torus, with $A_M$ replaced by $A_\ell$ (see also~\cite[Eqs.~(90) and~(325)]{FangZhang2026}).

\paragraph{Energy and potential bounds.}
Since $\ell\geq1$ and $N^2\lesssim C_{\mathrm{CH}}^2$, applying Young's inequality to \cref{eq:cayley-grid-general} with $\norm{A_M^{1/2}\psi}^2\leq\norm{A_M\psi}\norm{\psi}$ gives the first estimate below. For the second, apply Young's inequality to $|\braket{\psi,B_M\psi}|\leq\norm{\psi}\norm{B_M\psi}$ using the same bound on $\norm{B_M\psi}$. Thus
\begin{equation*}
    \norm{B_M\psi}\leq\tfrac12\norm{A_M\psi}+C C_{\mathrm{CH}}^2\norm{\psi},\quad
    H_M\geq A_M/2-C C_{\mathrm{CH}}^2 I.
\end{equation*}
Substituting $A_M=H_M-B_M$ in the first inequality and absorbing $\norm{B_M\psi}/2$ on the left gives the claimed bound on $\norm{B_M\psi}$. The second gives the lower bound on $E_M$. For the upper bound, use zero momentum for distinguishable particles and bosons, and fill the lowest available plane waves for each fermionic species. The occupied momentum indices have magnitude at most $CN^{1/3}$, so the kinetic energy is at most $CN^{5/3}/\ell^2$. Applying \cref{eq:cayley-grid-general} to this trial state gives $E_M\leq C C_{\mathrm{CH}}^2$. The same argument gives $|E_\ell|\leq C C_{\mathrm{CH}}^2$ and $\norm{A_\ell f}\leq C(\norm{H_\ell f}+C_{\mathrm{CH}}^2\norm f)$ on the torus.
\end{proof}

\subsection{Case 2. Fermionic electrons with fixed nuclei}\label{app:cayley-fermions}

\begin{lemma}\label{lem:grid-fermions}
Consider the $\eta$ fermionic electrons in the second case of \cref{thm:cayley}, with $Z_{\rm tot}=\Or(\eta)$. For every fermionic grid state $\psi$, we have
\begin{equation*}
    \norm{B_M\psi}\leq C\left(\eta^{7/6}\norm{A_M^{1/2}\psi}+\frac{\eta^2}{\ell}\norm{\psi}\right).
\end{equation*}
In particular,
\begin{equation*}
    \norm{B_M\psi}\leq C\big(\norm{H_M\psi}+\eta^{7/3}\norm{\psi}\big),\quad
    |E_M|\leq C\eta^{7/3}.
\end{equation*}
\end{lemma}

On the torus, fermionic antisymmetry refines the periodic Hardy estimate in~\cite[Lemma~8]{FangZhang2026} by reducing the coefficient of the gradient from order $\eta^{3/2}$ to order $\eta^{7/6}$. We show that the same improvement holds on the grid.

\begin{proof}
The key observation is that, after squaring the norm of a sum of one-center potentials, each term involves a weight in at most two particle coordinates. Thus the constant in passing from an integral to a grid sum need not grow with the number of particles.

For every grid point $y$ and every retained plane-wave function $f$, \cref{eq:cayley-interpolation} gives
\begin{equation}\label{eq:cayley-grid-hardy}
    \left\|\sum_{i=1}^\eta\frac{f}{|x_i-y|}\right\|_{\rm grid}^2
    \leq C\left\|\sum_{i=1}^\eta\frac{f}{|x_i-y|}\right\|_{2,\mathbb T_\ell}^2,
\end{equation}
where the contribution at $x_i=y$ is set to zero on the grid. Indeed, for the diagonal terms we use $p=2$ once, and for the cross terms we use $p=1$ in each of the two coordinates. In all other coordinates the grid sum is exact by Parseval.

\paragraph{Applying the continuum Coulomb-Hardy inequality.}
By translation take $y=0$. To apply \cref{eq:fermionic-hardy-one-center}, choose a smooth compactly supported function $\chi$ on $\mathbb R^3$ with $\sum_{j\in\mathbb Z^3}\chi(z+j)^2=1$ and $\chi\geq c>0$ on $[-1/2,1/2]^3$. Such a function is obtained by normalizing a bump positive on this cube. Extend $f$ periodically and put
\begin{equation*}
    g(x)=f(x)\prod_{i=1}^\eta\chi(x_i/\ell).
\end{equation*}
Then $g$ is fermionic whenever $f$ is. Summing over translates and differentiating the partition of unity gives
\begin{equation*}
    \norm{g}_2=\norm{f}_{2,\mathbb T_\ell},\quad
    \norm{\nabla g}_2^2\leq\norm{\nabla f}_{2,\mathbb T_\ell}^2+C\eta\ell^{-2}\norm{f}_{2,\mathbb T_\ell}^2.
\end{equation*}
In each term of the squared norm, keep the central cube for the one or two weighted coordinates and sum over all translates in the remaining coordinates. Thus, for fermionic $f$,
\begin{equation*}
    \left\|\sum_i\frac{f}{|x_i|}\right\|_{2,\mathbb T_\ell}^2
    \leq c^{-4}\left\|\sum_i\frac{g}{|x_i|}\right\|_2^2
    \leq C\eta^{1/3}\norm{\nabla g}_2^2,
\end{equation*}
where the last inequality follows from \cref{eq:fermionic-hardy-one-center}.

For fermionic electrons, the preceding estimates give a one-center bound of $C\eta^{1/6}(\norm{\nabla f}+\sqrt{\eta}\,\ell^{-1}\norm f)$ on both the grid and the torus. Apply it at the rounded nuclear positions on the grid and at the original positions on the torus. Then, with $x_j$ and its spin fixed, apply it to the remaining $\eta-1$ electrons centered at $x_j$. For this last step, Parseval in $x_j$ gives the same norm for the remaining gradients on summing over the grid as on integrating over $x_j$. Since $Z_{\rm tot}=\Or(\eta)$, the gradient term is bounded by $C\eta^{7/6}\norm{\nabla f}$ and the localization error by $C\eta^{5/3}\ell^{-1}\norm f$.

As in \cref{app:cayley-hardy}, replacing $1/|x|$ by $G_\ell$ contributes at most $C\eta^2\ell^{-1}\norm f$. This proves the first bound in \cref{lem:grid-fermions}. The argument in the proof of \cref{lem:grid-general} gives the remaining bounds since $C_{\mathrm{CH}}^2$ is of order $\eta^{7/3}$. The same argument on the torus gives $|E_\ell|\leq C\eta^{7/3}$ and $\norm{A_\ell f}\leq C(\norm{H_\ell f}+\eta^{7/3}\norm f)$.
\end{proof}

\subsection{Case 3. Neutral systems with separated fixed nuclei}\label{app:cayley-grid}

\begin{lemma}\label{lem:grid-neutral}
Consider the neutral system in the third case of \cref{thm:cayley}, with $Z_\kappa\leq Z_{\max}$ and periodic distances at least $d>0$ between distinct nuclei. If $\Lambda_m\geq C_{\rm grid}\eta^4$, then for every fermionic grid state $\psi$,
\begin{equation*}
    \norm{B_M\psi}\leq C\big(\norm{H_M\psi}+\eta\norm{\psi}\big),\quad
    |E_M|\leq C\eta.
\end{equation*}
Here $s$ is the nuclear repulsion in \cref{eq:cayley-shift}, and $C$ and $C_{\rm grid}$ depend only on $Z_{\max}$ and $d$.
\end{lemma}

\begin{proof}
\emph{Stability and charge screening in a periodic box.}
We first consider $H_\ell+sI$ on the continuous torus, with the nuclear repulsion $s$ from \cref{eq:cayley-shift}. To control the error when we sample the potential on the grid, we need an estimate for arbitrary fermionic $f\in H^2$ on the torus. We show that
\begin{equation}\label{eq:cayley-torus}
    |E_\ell+s|\leq D\eta,\quad
    \norm{A_\ell f}\leq D\big(\norm{(H_\ell+sI)f}+\eta\norm f\big),
\end{equation}
where $D\geq1$ depends only on $d$ and $Z_{\max}$. We use periodic distances and replace $d$ by $\min(d,1)$ in the construction below.

We first explain how to apply Newton's theorem on the torus. For a smooth radial probability density $\tau$ supported in a ball of radius $d/4$ about the origin, spherical averaging gives
\begin{equation}\label{eq:cayley-average}
    G_\ell=G_\ell*\tau-c_\tau+R_\tau,\quad
    c_\tau=\frac{2\pi}{3\ell^3}\int |y|^2\tau(y)\dd y,\quad
    0\leq R_\tau(x)\leq\frac{\mathbf 1_{\{|x|\leq d/4\}}}{|x|}.
\end{equation}
Indeed, $\Delta G_\ell=4\pi(\ell^{-3}-\delta_0)$. Subtracting a quadratic of Laplacian $4\pi/\ell^3$ and the Coulomb pole, if present, leaves a harmonic function on the averaging ball. The spherical average of the pole at radius $r$ is $1/\max(|x|,r)$.

\emph{Upper bound.} Take the Slater determinant $g$ constructed in the proof of \cref{lem:neutral-potential}. By \cref{eq:cayley-average}, each neutral atom produces a constant potential outside its ball. Its interaction with any other neutral atom therefore vanishes. Since $G_\ell(x)=1/|x|+\Or(1/\ell)$ near the origin, $E_\ell+s\leq\braket{g,(H_\ell+sI)g}\leq C\eta$.

\emph{Lower bound.} Write $V_\ell+s=V_r+V_s$ with the same cutoff as in \cref{lem:neutral-potential}, using the ordinary Coulomb singularity $1/|x_i-R_\kappa|$ in $V_s$. To obtain the periodic version of the Dyson-Lenard bound, smear each charge with a smooth radial probability density $\sigma$ supported in $B(0,d/8)$. Put $\tau=\sigma*\sigma$ and $\rho=\sum_\kappa Z_\kappa\sigma(\cdot-R_\kappa)-\sum_i\sigma(\cdot-x_i)$. By \cref{eq:cayley-average},
\begin{equation}\label{eq:cayley-field}
    V_\ell+s=\frac12\int\rho(G_\ell*\rho)
    +\sum_{i<j}R_\tau(x_i-x_j)
    -\sum_{i,\kappa}Z_\kappa R_\tau(x_i-R_\kappa)+c,\quad |c|\leq C\eta.
\end{equation}
Indeed, the self-energies sum to $\Or(\eta)$ since $\sum_\kappa Z_\kappa^2\leq Z_{\max}\eta$. By neutrality the sum of the pair charge products is $-(\eta+\sum_\kappa Z_\kappa^2)/2$, and the nuclear correction terms vanish by separation. The field energy is nonnegative by positivity of the Fourier coefficients of $G_\ell$. As in the continuum, $V_s$ covers all the attractive corrections, so $V_r\geq-C\eta$. The argument in \cref{eq:neutral-local} gives
\begin{equation}\label{eq:cayley-local-hardy}
    \norm{V_s f}^2\leq C\eta\big(\braket{f,A_\ell f}+\eta\norm f^2\big).
\end{equation}
By Cauchy-Schwarz and Young's inequality, $|\braket{f,V_s f}|\leq\braket{f,A_\ell f}/2+C\eta\norm f^2$. Together with $V_r\geq-C\eta$, this gives $H_\ell+sI\geq A_\ell/2-C\eta I$.

\emph{Control of the kinetic energy.}\label{app:cayley-graph}
By neutrality, the periodic background contributes $4\pi(\eta(\eta-1)-\eta Z_{\rm tot})/\ell^3=-4\pi\eta/\ell^3$ to $\Delta V_r$. Thus $\Delta V_r\leq C\eta$ still holds. Integrating by parts as in \cref{eq:neutral-cross} gives
\begin{equation*}
\begin{aligned}
    \norm{A_\ell f}^2
    &\leq \norm{(A_\ell+V_r)f}^2+C\eta\big(\braket{f,A_\ell f}+\norm f^2\big)\\
    &\leq C\big(\norm{(H_\ell+sI)f}^2+\eta\braket{f,A_\ell f}+\eta^2\norm f^2\big),
\end{aligned}
\end{equation*}
where we used $(A_\ell+V_r)f=(H_\ell+sI)f-V_s f$ and \cref{eq:cayley-local-hardy}. Using $C\eta\braket{f,A_\ell f}\leq\norm{A_\ell f}^2/2+C^2\eta^2\norm f^2/2$ proves \cref{eq:cayley-torus}.

\paragraph{From the continuous torus to the grid.}
In the position basis, $B_M$ multiplies the grid values of $f$ by $V_{\rm grid}+s$. Thus $B_M f$ is the trigonometric interpolant of this product. Since the interpolant of $sf$ is exactly $sf$, the shift cancels when we compare $H_M f$ with $(H_\ell+sI)f$.

For $\Lambda_m\geq1$, we use the spatial discretization error bound in \cref{lem:grid-spatial} with $\alpha=C_{\rm a}\eta^2/\sqrt{\Lambda_m}$. We prove this bound for all three systems in \cref{app:cayley-spatial}.

\paragraph{Ground-state energy on the grid.}
Let $g$ be a normalized ground state of $H_\ell$ in the prescribed sector and let $g_m$ be its Fourier truncation to the retained modes. Such a ground state exists and belongs to $H^2$ since the Coulomb potential is infinitesimally bounded relative to $A_\ell$ by the torus estimate in the proof of \cref{lem:grid-fermions}, and the torus is compact. The truncation preserves exchange symmetry.

By \cref{eq:cayley-torus}, $\norm{A_\ell g}\leq C\eta$. Every omitted mode has kinetic energy at least $c\Lambda_m^2$, and $\norm{A_M g_m}=\norm{A_\ell g_m}\leq\norm{A_\ell g}$ (see~\cite[Lemmas~10 and~36]{FangZhang2026}). Thus, increasing $D$ in \cref{eq:cayley-torus} to include the constants in the following bounds, we have
\begin{equation*}
    \norm{A_\ell g}\leq D\eta,\quad
    \norm{g-g_m}\leq D\eta/\Lambda_m^2,\quad
    \norm{V_\ell g_m}\leq D\eta^3.
\end{equation*}
The last bound follows from the torus estimate in the proof of \cref{lem:grid-fermions} and $\norm{A_\ell^{1/2}g_m}^2\leq\norm{A_\ell g}$. We take
\begin{equation}\label{eq:cayley-grid-cutoff}
    C_{\rm grid}=16D^2C_{\rm a}^2,\quad \Lambda_m\geq C_{\rm grid}\eta^4.
\end{equation}
Then $\alpha\leq1/(4D)$, $\norm{g_m}\geq1/2$ and $\eta^3/\Lambda_m^2\leq\alpha$.

Following the variational argument in~\cite[proof of Theorem~13]{FangZhang2026}, we use the grid values of $g_m$ as a trial state for the upper bound. Since $g_m$ and $g-g_m$ have disjoint Fourier supports,
\begin{equation*}
    \braket{g_m,(H_\ell-E_\ell)g_m}
    =-\braket{V_\ell g_m,g-g_m}.
\end{equation*}
By the variational principle and \cref{eq:cayley-grid-error},
\begin{equation*}
    E_M-(E_\ell+s)
    \leq \alpha\left(\frac{\norm{A_M g_m}}{\norm{g_m}}+1\right)
    +\frac{\norm{V_\ell g_m}\norm{g-g_m}}{\norm{g_m}^2}
    \leq 7D^2\alpha\eta.
\end{equation*}

For the reverse bound, we need to control the kinetic energy of the grid ground state. For every interpolant $f$ in the sector, \cref{eq:cayley-torus,eq:cayley-grid-error} give
\begin{equation*}
    \norm{A_M f}\leq D\big(\norm{H_M f}+\eta\norm f+\alpha(\norm{A_M f}+\norm f)\big),
\end{equation*}
where $A_M f=A_\ell f$. Since $D\alpha\leq1/4$, we obtain $\norm{A_M f}\leq2D(\norm{H_M f}+\eta\norm f)$. Substituting $B_M=H_M-A_M$ gives $\norm{B_M f}\leq(2D+1)(\norm{H_M f}+\eta\norm f)$.

Use the interpolant of a normalized grid ground state as a trial state on the torus. Applying \cref{eq:cayley-grid-error} gives
\begin{equation*}
    E_\ell+s-E_M\leq\alpha\big(2D(|E_M|+\eta)+1\big),\quad
    |E_M|\leq D\eta+|E_M-(E_\ell+s)|.
\end{equation*}
If $E_\ell+s\geq E_M$, absorb $2D\alpha(E_\ell+s-E_M)$ on the left using $2D\alpha\leq1/2$. Together with the upper bound, this gives
\begin{equation}\label{eq:cayley-grid-energy-difference}
    |E_M-(E_\ell+s)|\leq 10D^2\alpha\eta,\quad |E_M|\leq4D\eta.
\end{equation}
Thus $C=5D$ suffices for both bounds.
\end{proof}

\section{Spatial discretization error}\label{app:cayley-spatial}

We now prove \cref{eq:cayley-spatial-errors} for all three cases in \cref{thm:cayley}. Let $E_{\rm cont}$ be the infimum of the whole-space spectrum in the prescribed symmetry sector. For fixed nuclei, both $E_{\rm cont}$ and $E_\ell$ exclude nuclear repulsion, so the corresponding grid energy is $E_M-s$. We estimate the grid error $|E_M-(E_\ell+s)|$ and the finite-box error $|E_\ell-E_{\rm cont}|$ separately.

In~\cite[Eq.~(12) and Theorem~13]{FangZhang2026}, we obtained a plane-wave Galerkin error of $\Or(\eta^{27/4}\Lambda_m^{-3})$ in the ground-state energy for neutral systems with fixed nuclei when $\Lambda_m\gtrsim\eta^{9/4}$. The $\Lambda_m^{-3}$ rate for a fixed periodic system (see also~\cite[Theorems~A.1 and~B.1]{BerryTikkuSimonBabbush2026}) is sharp in general, as illustrated by the one-electron examples discussed in~\cite[Sec.~1.2]{FangZhang2026}.

Here we use a Fourier pseudospectral discretization, applying the kinetic phase in the plane-wave basis and the potential phase on the position grid. In addition to the basis truncation error, we need to estimate the error due to sampling the Coulomb potential on the grid, including the treatment of collisions and the rounding of nuclear positions.

For the grid error, we only prove an $\Or(\Lambda_m^{-1/2})$ bound, which may well be far from sharp. We have not attempted to optimize it since our gate count depends only polylogarithmically on $M=\Theta((\ell\Lambda_m)^3)$. To retain the powers of the particle number and $1/\epsilon$ in \cref{thm:cayley}, it suffices to prove any positive algebraic rate in $\Lambda_m$ with a prefactor polynomial in the particle number. For this purpose, we use the periodic Hardy and plane-wave projection estimates from~\cite[Lemmas~8, 10 and~36]{FangZhang2026}.

\subsection{Spatial discretization error for the Hamiltonian}

We start with the error in applying the Hamiltonian to a given wave function. Since $A_M f=A_\ell f$ on the retained modes and the shift cancels, it suffices to estimate the error in the Coulomb potential.

\begin{lemma}\label{lem:grid-spatial}
Let $\ell\geq1$ and $\Lambda_m\geq1$. Consider a trigonometric polynomial $f$ with momentum indices in $\{-m,\ldots,m\}^{3N}$ for general systems or $\{-m,\ldots,m\}^{3\eta}$ for fixed nuclei. In the three cases of \cref{thm:cayley}, we have
\begin{equation}\label{eq:cayley-grid-error}
    \norm{H_M f-(H_\ell+sI)f}_{2,\mathbb T_\ell}
    \leq \alpha\big(\norm{A_M f}_{2,\mathbb T_\ell}+\norm{f}_{2,\mathbb T_\ell}\big),
\end{equation}
where
\begin{equation*}
    \alpha=\frac{C_{\rm a}}{\sqrt{\Lambda_m}}
    \begin{cases}
        N^2 & \text{for general systems},\\
        \eta^2 & \text{for fixed nuclei},
    \end{cases}
\end{equation*}
and $C_{\rm a}\geq1$ is independent of the particle number, $M$ and $\ell$.
\end{lemma}
\begin{proof}
We first consider a single pair with unit charge product. Following the frequency decomposition in~\cite[Appendix~A.2]{FangZhang2026}, we separate the high frequencies of the Coulomb kernel from those of the wave function. Here we need to control the high frequencies of the kernel both on the torus and at the grid points. For this proof only, we normalize both the volume and counting measures to have mass one. This rescales both sides of \cref{eq:cayley-grid-error} by the same factor.

\emph{Step 1. High frequencies of the Coulomb kernel.}
Choose a smooth even cutoff $\chi$ equal to one on $[-1,1]^3$ and zero outside $[-2,2]^3$, and take $\widehat G_*(\nu)=\chi(8\nu/n)\widehat G_\ell(\nu)$. This cutoff is used only in the proof. By Parseval's identity,
\begin{equation*}
    \norm{G_\ell-G_*}_{2,\mathbb T_\ell^3}^2
    \leq\frac{C}{\ell^2}\sum_{\norm{\nu}_\infty>n/8}\frac{1}{|\nu|^4}
    \leq\frac{C}{\ell^2 n}.
\end{equation*}

We next prove the same bound on the grid, where the value of $G_\ell$ at a collision is set to zero. For $y\in\mathbb T_\ell^3$ and $j=1,2,3$, the second differences of the Fourier coefficients of $G_\ell-G_*$ are the Fourier coefficients of $(1-e^{2\pi i y_j/\ell})^2(G_\ell-G_*)$. Their absolute sum is at most
\begin{equation*}
    \frac{C}{\ell}\sum_{\nu\in\mathbb Z^3}\frac{1}{(n+|\nu|)^4}
    \leq\frac{C}{\ell n}.
\end{equation*}
Indeed, the smooth extension of $(1-\chi(8\nu/n))/(\pi\ell|\nu|^2)$ to real $\nu$, set to zero at the origin, has second derivatives bounded by $C/(\ell(n+|\nu|)^4)$. Integrating twice over unit intervals gives the bound on the second differences.

The resulting Fourier series converges absolutely. For $k\in\{-m,\ldots,m\}^3\setminus\{0\}$, choose $j$ such that $|k_j|=\norm{k}_\infty$. Since $|1-e^{2\pi i k_j/n}|\geq 4|k_j|/n$, we obtain
\begin{equation*}
    |(G_\ell-G_*)(\ell k/n)|
    \leq \frac{C}{\ell n|1-e^{2\pi i k_j/n}|^2}
    \leq \frac{Cn}{\ell\norm{k}_\infty^2}.
\end{equation*}
At a collision the grid error is $|G_*(0)|\leq Cn/\ell$. It follows that
\begin{equation*}
    \frac{1}{n^3}\sum_{k\in\{-m,\ldots,m\}^3}
    \left|(G_\ell-G_*)(\ell k/n)\right|^2
    \leq\frac{C}{\ell^2 n}\left(1+\sum_{k\in\mathbb Z^3\setminus\{0\}}\norm{k}_\infty^{-4}\right)
    \leq\frac{C}{\ell^2 n}.
\end{equation*}

For an electron-nucleus interaction, we apply this grid bound at the rounded nuclear position. We then translate $G_*$ back to the original nuclear position. The displacement is at most $C\ell/n$, so the additional error in the normalized $L^2$ norm is bounded by
\begin{equation*}
    \frac{C\ell}{n}\norm{\nabla G_*}_{2,\mathbb T_\ell^3}
    \leq\frac{C\ell}{n}\left(\frac{1}{\ell^4}
    \sum_{0<\norm{\nu}_\infty\leq n/4}\frac{1}{|\nu|^2}\right)^{1/2}
    \leq\frac{C}{\ell\sqrt n}.
\end{equation*}
The grid and torus norms of this difference agree by Fourier orthogonality.

\emph{Step 2. Multiplication by the wave function.}
Fix all but one moving coordinate $x_i$ of a pair. Cauchy-Schwarz in its Fourier index gives, both on the grid and on the torus,
\begin{equation*}
    \left\|\sup_{x_i}|f|\right\|_{L^2_{\widehat x_i}}
    \leq\left(\sum_{k\in\mathbb Z^3}(1+|k|^2/\ell^2)^{-2}\right)^{1/2}
         C\big(\norm{A_M f}+\norm f\big)
    \leq C\ell^{3/2}\big(\norm{A_M f}+\norm f\big),
\end{equation*}
where $\widehat x_i$ denotes all remaining variables. For fixed $\widehat x_i$, the bounds in Step~1 apply in the variable $x_i$, uniformly in the position of the other particle. Thus each error in Step~1 contributes at most
\begin{equation*}
    \frac{C}{\ell\sqrt n}\left\|\sup_{x_i}|f|\right\|_{L^2_{\widehat x_i}}
    \leq C\sqrt{\frac{\ell}{n}}\big(\norm{A_Mf}+\norm f\big)
    \leq\frac{C}{\sqrt{\Lambda_m}}\big(\norm{A_Mf}+\norm f\big).
\end{equation*}
On the grid we use that the norm of the interpolant equals the norm of the sampled values.

\emph{Step 3. High frequencies of the wave function.}
It remains to compare $G_* f$ with the trigonometric polynomial obtained from its grid values. If every momentum index of $f$ has maximum norm at most $n/8$, then the indices of the product have maximum norm at most $n/8+n/4=3n/8$. The grid therefore represents this product exactly.

Every other input mode has kinetic energy at least $c\Lambda_m^2$, since the masses are bounded above. The norm of this part of the input is at most $C\Lambda_m^{-2}\norm{A_M f}$. Since $\norm{G_*}_\infty\leq C\Lambda_m$, multiplying this part by $G_*$ gives a norm of at most $C\Lambda_m^{-1}\norm{A_M f}$ both on the torus and on the grid. Since $\Lambda_m\geq1$, this error is bounded by the estimate in Step~2. Summing over all pairs gives \cref{eq:cayley-grid-error}, since the sum of the absolute charge products is $\Or(N^2)$ for general systems and $\binom{\eta}{2}+\eta Z_{\rm tot}=\Or(\eta^2)$ for fixed nuclei.
\end{proof}

\subsection{Spatial discretization error for the ground-state energy}

We again note that the convergence rate and the dependence on the particle number may be suboptimal, as we apply the Hamiltonian error bound in \cref{lem:grid-spatial} directly without fully exploiting the inner product structure of the energy error as in~\cite{FangZhang2026}.

\begin{lemma}\label{lem:grid-energy}
Under the system and grid assumptions of \cref{thm:cayley}, suppose $\Lambda_m\geq1$ and the fixed nuclei, if present, lie in $[-\ell/8,\ell/8]^3$. Then the two spatial errors satisfy
\begin{equation*}
\begin{aligned}
    |E_M-E_\ell|&\leq\frac{C N^2 b}{\sqrt{\Lambda_m}}, & |E_\ell-E_{\rm cont}|&\leq\frac{C N^3}{\ell} &&\text{for general systems},\\
    |E_M-(E_\ell+s)|&\leq\frac{C \eta^2 b}{\sqrt{\Lambda_m}}, & |E_\ell-E_{\rm cont}|&\leq\frac{C \eta^3}{\ell} &&\text{for fixed nuclei}.
\end{aligned}
\end{equation*}
Here $b$ is given in \cref{eq:cayley-parameters}.
\end{lemma}

\begin{proof}
\emph{Step 1. The grid error $|E_M-(E_\ell+s)|$.}
In the third case, the first bound follows from \cref{eq:cayley-grid-energy-difference} and the choice of $b$ in \cref{eq:cayley-parameters}. We prove it for the first two cases. Recall that $s=0$ in these cases. Let $g$ be a normalized ground state of $H_\ell$ and let $f$ be the trigonometric polynomial representing a normalized ground state of $H_M$. The proofs of \cref{lem:grid-general,lem:grid-fermions} give
\begin{equation*}
    |E_\ell|+|E_M|+\norm{A_\ell g}+\norm{A_M f}\leq C C_{\mathrm{CH}}^2.
\end{equation*}
Using $f$ as a trial state on the torus and applying \cref{lem:grid-spatial}, we obtain
\begin{equation*}
    E_\ell-E_M
    \leq \braket{f,(H_\ell-H_M)f}
    \leq \alpha(\norm{A_M f}+1)
    \leq C\alpha C_{\mathrm{CH}}^2.
\end{equation*}

For the reverse inequality, let $g_m$ be the Fourier truncation of $g$ to the retained modes. By the plane-wave projection estimate~\cite[Lemmas~10 and~36]{FangZhang2026},
\begin{equation*}
    \norm{g-g_m}\leq\min\left\{1,\frac{C C_{\mathrm{CH}}^2}{\Lambda_m^2}\right\}
    \leq\frac{C C_{\mathrm{CH}}}{\Lambda_m}\leq C\alpha,
\end{equation*}
where the last inequality uses $\Lambda_m\geq1$ together with $C_{\mathrm{CH}}=\Or(N^{3/2})$ in the first case or $C_{\mathrm{CH}}=\Or(\eta^{7/6})$ in the second. If $\norm{g_m}<1/2$, then $1/2\leq\norm{g-g_m}\leq C\alpha$, and the desired bound follows from $|E_\ell|+|E_M|\leq C C_{\mathrm{CH}}^2$.

Otherwise we use $g_m/\norm{g_m}$ as a trial state on the grid. Since $\norm{A_M g_m}=\norm{A_\ell g_m}\leq\norm{A_\ell g}$, the periodic Hardy bound from the proofs of \cref{lem:grid-general,lem:grid-fermions} gives $\norm{V_\ell g_m}\leq C C_{\mathrm{CH}}^2$. As in the proof of \cref{lem:grid-neutral}, the kinetic energy has no cross term between $g_m$ and $g-g_m$. Thus
\begin{equation*}
\begin{aligned}
    E_M-E_\ell
    &\leq\frac{\braket{g_m,(H_M-H_\ell)g_m}
    -\braket{V_\ell g_m,g-g_m}}{\norm{g_m}^2}\\
    &\leq\alpha\left(\frac{\norm{A_M g_m}}{\norm{g_m}}+1\right)
    +\frac{\norm{V_\ell g_m}\norm{g-g_m}}{\norm{g_m}^2}
    \leq C\alpha C_{\mathrm{CH}}^2.
\end{aligned}
\end{equation*}
Combining the two inequalities and substituting $\alpha$ from \cref{lem:grid-spatial} and $b$ from \cref{eq:cayley-parameters} proves the grid error bound.

\emph{Step 2. The finite-box error $|E_\ell-E_{\rm cont}|$.}
As in~\cite[proof of Theorem~14]{FangZhang2026}, we use the variational principle in both directions. Here we localize groups of particles separately. This allows us to work with the infimum of the spectrum without assuming the existence of a localized ground state.

We first consider fixed nuclei and bound the kinetic energy cost of localizing the electrons. Let $L=\ell/(100\eta)$. In either domain, choose smooth translates of a fixed bump on a cubic lattice of spacing $L$, each supported in a cube of radius $L$ in the maximum norm. Normalize them pointwise so that their squares sum to one. Take products over the $\eta$ electrons. To preserve exchange symmetry, group products related by permutations of identical particles and take the square root of the sum of their squares in each group. Denote the resulting functions by $\chi_j$. By Cauchy-Schwarz, grouping can only decrease the sum of the squared gradients. Thus
\begin{equation*}
    \sum_j\chi_j^2=1,\quad \sum_j|\nabla\chi_j|^2\leq C\eta/L^2.
\end{equation*}
For a normalized trial state $\psi$ in the whole-space form domain, the product rule and $\sum_j\chi_j\nabla\chi_j=0$ give, in the sense of quadratic forms,
\begin{equation*}
    \sum_j\braket{\chi_j\psi,A\chi_j\psi}
    =\braket{\psi,A\psi}
    +\sum_{i,j}\frac{\norm{(\nabla_{x_i}\chi_j)\psi}^2}{2}
    \leq\braket{\psi,A\psi}+C\eta/L^2.
\end{equation*}
On the torus the same identity holds with $A_\ell$ in place of $A$. Since $\sum_j\chi_j^2=1$, localization preserves the sum of the potential energies. Thus at least one of the normalized states $\chi_j\psi/\norm{\chi_j\psi}$ has energy at most $C\eta/L^2$ above that of $\psi$.

We next transfer this localized state to the other domain. The key is to preserve the distances between particles that can approach each other on its support. The products in this localized state have the same $\eta$ cube centers up to permutation. Join two centers whenever their distance in the maximum norm is at most $4L$. Each connected group of $k$ centers, including its supporting cubes, spans at most $4kL$ in each direction. Different groups are separated by at least $2L$. On the torus each group can be lifted to ordinary Euclidean coordinates by following a spanning tree, since the total length of its edges is at most $4\eta L<\ell/2$.

Keep in place every group with a center within $4L$ of a fixed nucleus. Since the nuclei lie in $[-\ell/8,\ell/8]^3$, these groups lie in $[-\ell/5,\ell/5]^3$ after lifting. Translate the other groups into the slab $[\ell/4,3\ell/8]\times[-\ell/8,\ell/8]^2$ of the target domain, placing them side by side with gaps of $2L$ and centering them in the other two directions. There is room since the total width, including gaps, is at most $6\eta L<\ell/8$. We use the same piecewise translation for every particle, extending by zero across the gaps. The supports of the groups have disjoint neighborhoods, so this preserves the norm, kinetic energy and exchange symmetry.

It remains to bound the change in the potential energy. Within a group the distances are unchanged, and the local expansion of $G_\ell$ in~\cite[Lemma~4]{FangZhang2026} bounds the difference between the two kernels by $C/\ell$. For the interaction between a fixed nucleus and a group kept in place, the same bound follows by scaling since $G_1(x)-1/|x|$ is bounded on the centered unit cube. All other interacting pairs have distance at least $2L$ in both domains, so their interaction changes by at most $C/L$ per unit charge product. Summing over the absolute charge products, the change in potential energy is at most $C\eta^2/L$.

Starting with a sequence of normalized trial states whose energies approach $E_{\rm cont}$ gives $E_\ell-E_{\rm cont}\leq C(\eta/L^2+\eta^2/L)$. Starting on the torus gives the reverse bound. Substituting $L=\ell/(100\eta)$, we obtain
\begin{equation*}
    |E_\ell-E_{\rm cont}|\leq C\left(\frac{\eta}{L^2}+\frac{\eta^2}{L}\right)
    \leq \frac{C\eta^3}{\ell},
\end{equation*}
where we used $\ell\geq1$. For a general system of $N$ particles, take $L=\ell/(100N)$. The kinetic energy cost is at most $CN/L^2$ since the masses are bounded away from zero. All groups can be translated since there are no fixed nuclei, and the change in potential energy is at most $CN^2/L$. This gives $|E_\ell-E_{\rm cont}|\leq CN^3/\ell$ and proves \cref{eq:cayley-spatial-errors}.
\end{proof}

\section{Circuit implementation}\label{app:cayley-circuit}

\subsection{Reversible fast multipole-type summation}\label{app:cayley-sum}

We now show how to compute $V_{\rm grid}(x)+s$ to absolute error $\zeta\in(0,1/2)$ using $\Or(N\,\polylog(2N n/\zeta))$ gates for general systems and $\Or(\eta\,\polylog(2\eta n/\zeta))$ gates for fixed nuclei. Denote the fractional grid positions by $z_a\in[0,1)^3$ and the signed charges by $q_a$. For general systems there are $N$ charges and $\sum_a|q_a|=\Or(N)$. For fixed nuclei there are $\eta+N_{\rm nuc}\leq\eta+Z_{\rm tot}=\Or(\eta)$ charges and $\sum_a|q_a|=\eta+Z_{\rm tot}$. We separate the long-range Fourier modes from a sum of spatially localized terms. At each length scale we compute the interaction between cells from their moments, as in fast multipole methods~\cite{GreengardRokhlin1987,BerryWanBaczewskiEklundTikkuEtAl2026}.

\paragraph{Decomposition into length scales.}
For $z\notin\mathbb Z^3$, we have
\begin{equation}\label{eq:cayley-periodic}
    \ell G_\ell(\ell z)=-1+\sum_{\nu\ne0}\frac{e^{-\pi|\nu|^2}}{\pi|\nu|^2}e^{2\pi i\nu\cdot z}
    +2\int_1^\infty\sum_{j\in\mathbb Z^3}e^{-\pi t^2|z+j|^2}\dd t.
\end{equation}
Indeed, integrate $\sum_\nu e^{-\pi t|\nu|^2}e^{2\pi i\nu\cdot z}-1$ over $t>0$. For $0<t<1$, apply Poisson summation and substitute $1/\sqrt t$ for the integration variable. This gives the last term and the constant $-1$.

Take $p=\lceil C\log(2N n/\zeta)\rceil$ for general systems and $p=\lceil C\log(2\eta n/\zeta)\rceil$ for fixed nuclei. Keep $\norm{\nu}_\infty\leq p$ and truncate the integral at a power of two $u_{\max}\in[np,2np)$. For distinct grid points and $t\geq1$, the Gaussian sum is at most $C e^{-\pi t^2/(2n^2)}$. Indeed, $|z+j|\geq1/n$ and the sum with half the exponent is uniformly bounded. Thus the two omitted tails are bounded by $Cn e^{-cp^2}$ per distinct pair. In the ordered sum over all pairs, including the diagonal, the constant term contributes $-(\sum_a q_a)^2$. Each retained Fourier mode contributes its coefficient times $|\sum_a q_a e^{2\pi i\nu\cdot z_a}|^2$, which can be computed by one scan.

\paragraph{Summing over pairs of cells.}
For $u=1,2,4,\ldots,u_{\max}/2$, write $uz_a=c_a+y_a$, where $c_a$ is the integer cell index and $y_a\in[0,1)^3$. The contribution from the interval $[u,2u]$ for an image of a pair $(a,a')$ is
\begin{equation*}
    2u\int_1^2 e^{-\pi t^2|j+y_a-y_{a'}|^2}\dd t,\quad
    j\equiv c_a-c_{a'}\pmod u.
\end{equation*}
Each offset $j$ in this congruence class corresponds to one periodic image. We retain every $\norm{j}_\infty\leq p$, including different offsets with the same residue modulo $u$. The discarded images contribute at most $Cu e^{-cp^2}$ per pair.

For fixed $u,j$, the exponent satisfies $0\leq x=\pi t^2|j+y_a-y_{a'}|^2\leq48\pi p^2$. Approximate $e^{-x}$ by its Taylor polynomial of degree $D=\lceil96\pi e p^2\rceil$. The remainder is at most $x^{D+1}/(D+1)!\leq2^{-D}$. Integrating the polynomial gives a sum of products $\sum_{\alpha,\beta}p_{\alpha\beta} y_a^\alpha y_{a'}^\beta$ with $|\alpha|+|\beta|\leq2D$. The coefficients include the factor $2u$ and depend only on $u$ and $j$. The total error per distinct pair over all offsets and scales is at most $Cu_{\max}(e^{-cp^2}+p^3 2^{-D})$.

By \cref{eq:cayley-cells}, it suffices to compute the moments of each occupied cell,
\begin{equation*}
    T_\alpha(c)=\sum_{a:c_a=c}q_a y_a^\alpha,\quad
    \sum_{c,\alpha,\beta}p_{\alpha\beta}T_\alpha(c)T_\beta(c-j\bmod u)
\end{equation*}
where the second expression gives the contribution of this offset to the ordered sum. We sort the charges by cell index and use a segmented scan to accumulate the moments. We mark only the last record of each occupied cell as valid. Sorting these records together with a copy whose cell indices are shifted by $j$ modulo $u$ places matching records next to each other. A scan then computes the sum above. We keep the lists padded to a fixed length proportional to the number of charges so that the circuit is the same for every configuration in superposition.

\paragraph{Coincident pairs and finite precision.}
For coincident charges, $c_a=c_{a'}$ and $y_a=y_{a'}$ at every scale, so the truncated sum in \cref{eq:cayley-periodic} has the same value at every coincident pair. We sort by grid position and subtract this value times $\sum_z(\sum_{a:z_a=z}q_a)^2$ from the ordered sum before dividing by $2\ell$. This removes all coincident pairs, including the diagonal. For fixed nuclei we subtract the classically computed contribution of the rounded nuclei alone, using the same truncation and collision convention. This gives $V_{\rm grid}(x)$. In Case~3 we then add $s$ evaluated at the original nuclear positions as in \cref{eq:cayley-shift}.

For a grid coordinate $k/n$ the local coordinate is $(uk\bmod n)/n$. With $w$ fractional bits for the charges, the moments $T_\alpha(c)$ have common denominator $2^w n^{|\alpha|}$ for each $\alpha$. Thus their numerators need $\Or(w+D\log n+p)$ bits. For fixed $u,j$, the multinomial formula gives $\sum_{\alpha,\beta}|p_{\alpha\beta}|\leq u_{\max}(Cp)^{CD}$, and $\sum_c|T_\alpha(c)|\leq\sum_a|q_a|$. We can therefore accumulate the polynomial terms with polynomially many bits in $p$, including guard bits. In particular, rounding each coefficient to $w$ fractional bits introduces at most $C(\sum_a|q_a|)^2 p^4(D+1)^6 2^{-w}$ total error. The coefficient bound requires only $\Or(D\log(2p)+\log(2u_{\max}))$ integer bits. The Fourier phases can be reduced modulo $2\pi$ using the integer grid indices before evaluating the trigonometric functions.

For the potential phase take $\zeta=\min\{1/4,b\epsilon_{\rm op}/8\}$. We reserve half of this tolerance for input rounding, classical constants and reversible arithmetic. For the truncation error we require
\begin{equation*}
    \frac{C u_{\max}}{2\ell}\big(e^{-cp^2}+p^3 2^{-D}\big)\left(\sum_a |q_a|\right)^2\leq\frac{\zeta}{2}.
\end{equation*}
This requires only polynomially many bits in $p$. In particular, the kernel on distinct grid points is bounded by $Cn/\ell$, so the required absolute precision of the charges is inverse polynomial in the number of charges, $n$ and $1/\zeta$.

\paragraph{Gate count.}
There are $\Or(p)$ length scales, $\Or(p^3)$ offsets per scale and $\Or((D+1)^6)$ moment products per offset, with $D=\Or(p^2)$. A bitonic sorting network on the padded lists uses $\Or(N\log^2(2N))$ compare-and-swap operations for general systems and $\Or(\eta\log^2(2\eta))$ for fixed nuclei. Each scan is linear in the number of charges. We save the swap bits and reverse the computation after applying the phase. Each operation costs polynomially many gates in $p$. Including the $\Or(p^3)$ Fourier modes, the total cost is $\Or(N\,\polylog(2N n/\zeta))$ gates for general systems and $\Or(\eta\,\polylog(2\eta n/\zeta))$ gates for fixed nuclei. Both counts use only one- and two-qubit gates and require no quantum random access memory.

We take the fixed nuclear grid indices as exact classical data. The charges, inverse masses, $1/\ell$ and the shift $s$ are supplied to the required precision. Since squared momentum indices are bounded by $3m^2$ and $b\geq1$, $\Or(\log(2NM/\epsilon_{\rm op}))$ bits of absolute input precision for general systems and $\Or(\log(2\eta M/\epsilon_{\rm op}))$ for fixed nuclei suffice, with the additional internal guard bits described above. Classical preprocessing and trial-state preparation are excluded from the quantum gate count.

\section{Proof of the Spectral Comparison Theorem}\label{app:comparison}

We prove \cref{thm:comparison} by estimating the action of the filter on entire spectral subspaces. This allows us to control interference between different energy components of an arbitrary normalized input $\psi$. Throughout this appendix, $R=b\gamma/(128C)$, $|E|\leq R$ and $0<h\leq R/3$.

\subsection{Operator identity and perturbation bound}\label{app:comparison-identity}

To compare the two spectral windows, we express the energy and phase residuals in the same units and estimate the error in replacing $I+iB_M/b$ by the kinetic filter. Write
\begin{equation*}
    G=I+i\frac{B_M}{b},\quad D_E=\frac{b}{2i}(I-U_E).
\end{equation*}
Since $(I+\mathcal C(B_M))G=2I$ and $I+\mathcal C(A_M-EI)=2F_E$, multiplying \cref{eq:cayley-identity} on the right by $G$ gives
\begin{equation}\label{eq:cayley-factor}
    D_E G=F_E(H_M-EI).
\end{equation}
Since $U_E$ is unitary, $D_E$ is normal with eigenvalues of magnitude $b|\sin(\theta_j/2)|$ by \cref{eq:cayley-singular}. Thus $\Pi_a$ in \cref{eq:cayley-window} projects onto the subspace where this magnitude is at most $ah$.

The difference $G-F_E$ can be controlled by the energy residual and the potential. Substituting $A_M=H_M-B_M$ into $I-F_E=iF_E(A_M-EI)/b$ gives
\begin{equation*}
    G-F_E=\frac{i}{b}\big(F_E(H_M-EI)+(I-F_E)B_M\big).
\end{equation*}
Both $F_E$ and $I-F_E$ are contractions, since they equal $(I\pm\mathcal C(A_M-EI))/2$, respectively. By \cref{eq:cayley-energy,eq:cayley-parameters,eq:cayley-scales} and $C\geq1$, every vector $v$ in the sector satisfies
\begin{equation*}
    \norm{B_Mv}\leq C\big(\norm{H_Mv}+R\norm v\big)
    \leq C\big(\norm{(H_M-EI)v}+2R\norm v\big).
\end{equation*}
Using $2CR/b=\gamma/64$, we obtain
\begin{equation}\label{eq:cayley-difference}
\begin{aligned}
    \norm{(G-F_E)v}
    &\leq\frac{\norm{(H_M-EI)v}+\norm{B_Mv}}{b}\\
    &\leq\frac{2C}{b}\norm{(H_M-EI)v}+\frac{\gamma}{64}\norm v.
\end{aligned}
\end{equation}

\subsection{Preservation of nearby spectral weight}

To prove the lower bound in \cref{eq:comparison}, we first show that $G$ maps the nearby energy subspace almost entirely into the inner phase window. On the range of $P_{\leq h}$ the energy residual has norm at most $h$, so $\norm{H_MP_{\leq h}}\leq |E|+h\leq R+h$. The extra $h$ is needed because $[E-h,E+h]$ may extend beyond $[-R,R]$. By \cref{lem:cayley-energy} and the choice of $R$, we have $\norm{B_MP_{\leq h}}\leq C(2R+h)$. By the first inequality in \cref{eq:cayley-difference} and the definition of $G$,
\begin{equation*}
    \norm{(G-F_E)P_{\leq h}}\leq\frac{h+C(2R+h)}{b},\quad
    \norm{GP_{\leq h}}\leq1+\frac{C(2R+h)}{b}.
\end{equation*}

The separation between the residual bounds $h$ and $3h/2$ controls the part of $GP_{\leq h}$ outside the inner phase window. Let $L=\norm{(I-\Pi_{3/2})GP_{\leq h}}$. On the range of $I-\Pi_{3/2}$, every eigenvalue of $D_E$ has magnitude greater than $3h/2$. Since $D_E$ commutes with $\Pi_{3/2}$ and $H_M$ commutes with $P_{\leq h}$, \cref{eq:cayley-factor} gives
\begin{equation*}
\begin{aligned}
    \frac{3h}{2}L
    &\leq\norm{D_E(I-\Pi_{3/2})GP_{\leq h}}
    =\norm{(I-\Pi_{3/2})F_EP_{\leq h}(H_M-EI)P_{\leq h}}\\
    &\leq h\norm{(I-\Pi_{3/2})F_EP_{\leq h}}
    \leq h\big(L+\norm{(G-F_E)P_{\leq h}}\big).
\end{aligned}
\end{equation*}
Rearranging yields $L\leq2\norm{(G-F_E)P_{\leq h}}$.

To control interference from the other energy components of $\psi$, we use $P_{\leq h}G^\dagger$ to recover $P_{\leq h}\psi$ up to a small error from the full filtered state $F_E\psi$. The identity $G^\dagger=F_E^{-1}-i(H_M-EI)/b$ implies
\begin{equation*}
    P_{\leq h}G^\dagger F_E-P_{\leq h}=-\frac{i}{b}P_{\leq h}(H_M-EI)F_E,\quad
    \norm{P_{\leq h}G^\dagger F_E-P_{\leq h}}\leq\frac{h}{b}.
\end{equation*}
We insert $I=\Pi_{3/2}+(I-\Pi_{3/2})$ between $G^\dagger$ and $F_E$. Since $\norm{P_{\leq h}G^\dagger(I-\Pi_{3/2})}=L$ and $\norm{F_E\psi}\leq1$, we obtain
\begin{equation*}
\begin{aligned}
    \norm{P_{\leq h}\psi}
    &\leq \norm{GP_{\leq h}}\norm{\Pi_{3/2}F_E\psi}+L+\frac{h}{b}\\
    &\leq \norm{\Pi_{3/2}F_E\psi}+\frac{6CR+3Ch+3h}{b}\\
    &\leq \norm{\Pi_{3/2}F_E\psi}+\frac{8CR}{b}
    =\norm{\Pi_{3/2}F_E\psi}+\frac{\gamma}{16}.
\end{aligned}
\end{equation*}
The last inequality uses $h\leq R/3$ and $C\geq1$.

\subsection{Suppression of distant spectral weight}

To prove the upper bound in \cref{eq:comparison}, we control the signal in the outer phase window from all energies at distance at least $3h$ from $E$. On the range of $I-P_{<3h}$ the eigenvalues of $H_M-EI$ have magnitude at least $3h$, so we can invert $H_M-EI$ there and extend the inverse $S$ by zero on the orthogonal complement. Thus
\begin{equation*}
    S=(I-P_{<3h})S,\quad (H_M-EI)S=I-P_{<3h},\quad \norm S\leq\frac{1}{3h}.
\end{equation*}
This construction is valid even when $E$ is an eigenvalue, since its eigenspace lies in the range of $P_{<3h}$.

The restricted inverse allows us to bound the perturbation uniformly over the distant energies. Applying \cref{eq:cayley-difference} to $Sv$ for unit vectors $v$ gives
\begin{equation}\label{eq:cayley-inverse}
    \norm{(G-F_E)S}
    \leq\frac{2C}{b}+\frac{\gamma}{192h}
    \leq\frac{\gamma}{96h},
\end{equation}
where $3h\leq R=b\gamma/(128C)$ gives the last inequality.

The outer phase cutoff $2h$ and the energy cutoff $3h$ yield a factor of $2/3$ in the estimate for $\norm{\Pi_2F_E(I-P_{<3h})}$. Multiplying \cref{eq:cayley-factor} by $S$ gives $F_E(I-P_{<3h})=D_EGS$. Since $D_E$ commutes with $\Pi_2$ and $\norm{D_E\Pi_2}\leq2h$, we obtain
\begin{equation*}
\begin{aligned}
    \norm{\Pi_2 F_E(I-P_{<3h})}
    &\leq 2h\norm{\Pi_2 GS}\\
    &\leq 2h\norm{\Pi_2 F_E(I-P_{<3h})}\norm S+2h\norm{(G-F_E)S}\\
    &\leq \frac{2}{3}\norm{\Pi_2 F_E(I-P_{<3h})}+\frac{\gamma}{48}.
\end{aligned}
\end{equation*}
Here the second line uses $S=(I-P_{<3h})S$ and the last uses \cref{eq:cayley-inverse}. Moving the first term on the right to the left gives $\norm{\Pi_2 F_E(I-P_{<3h})}\leq\gamma/16$.

Splitting the input into its two energy components now gives the upper bound for arbitrary $\psi$. Since $\Pi_2 F_E$ is a contraction and $\norm\psi=1$,
\begin{equation*}
    \norm{\Pi_2 F_E\psi}
    \leq\norm{\Pi_2 F_EP_{<3h}\psi}+\norm{\Pi_2 F_E(I-P_{<3h})\psi}
    \leq\norm{P_{<3h}\psi}+\frac{\gamma}{16}.
\end{equation*}
The middle inequality in \cref{eq:comparison} follows from $\Pi_{3/2}\leq\Pi_2$, completing the proof of \cref{thm:comparison}.

\section{Auxiliary Proofs for Fermionic Cayley Splitting}\label{app:fc}

\subsection{The effect of fixing the two groups of electrons}\label{sec:fc-fluctuation}

We prove \cref{lem:fc-fluctuation} by first considering the same partition on the continuous torus. We establish the continuum estimates in \cref{sec:fc-screening,sec:fc-individual} and pass to the grid in \cref{app:fc-grid}. We use physical volume measure and the corresponding grid measure, and suppress the spin sums. Write $A_i=-\Delta_{x_i}/2$ and use $G_{ij}$ and $V_i$ with the original nuclear positions. For a fermionic $f\in H^2((\mathbb T_\ell^3)^\eta)$ let $r_f=\norm{(H_\ell-E_\ell I)f}+\norm f$.

\begin{lemma}[Individual electron energies and pair interactions]\label{lem:fc-individual}
Under the assumptions of \cref{thm:fc}, on the continuous torus we have
\begin{equation}\label{eq:fc-individual}
    \sum_i\big(\norm{A_i f}^2+\norm{V_i f}^2\big)
    \leq C\eta\log^p(2\eta)r_f^2,\quad
    \sum_{i<j}\norm{G_{ij}f}^2\leq C\eta^{4/3}r_f^2,
\end{equation}
where $C$ and $p$ are independent of $\eta$ and $\ell$.
\end{lemma}

Let $H_S$ be the torus version of \cref{eq:fc-half} and allow $S$ to range uniformly over subsets of size $n_x$. By antisymmetry the norm of $(H_S-H_\ell-sI)f$ is the same for every $S$. We can thus compute its square by averaging. The fixed group size makes the inclusion of different labels dependent.

Set $t=n_p/n_x$, $e_i=(\eta/n_x)\mathbf 1_{\{i\in S\}}-1$ and $c=n_x(\eta-1)/(\eta(n_x-1))$. The kinetic coefficient in $H_S-H_\ell-sI$ is $-e_i/t$, and the coefficient of $G_{ij}$ in $H_S$ is $c(1+e_i)(1+e_j)$. Since the latter has mean one,
\begin{equation}\label{eq:fc-decomposition}
\begin{aligned}
    (H_S-H_\ell-sI)f
    &=\sum_i e_i\left(V_i-\frac{A_i}{t}+(c-1)\sum_{j\ne i}G_{ij}\right)f\\
    &\quad+c\sum_{i<j}(e_i e_j-\mathbb E e_i e_j)G_{ij}f .
\end{aligned}
\end{equation}
The linear term contains the potential of each electron, including its interactions with both groups.

To bound the two sums, let $m_j=\mathbb E(e_1\cdots e_j)$ for distinct labels, with $m_0=1$ and $m_1=0$. Since $\sum_i e_i=0$ and $e_i^2=t+(t-1)e_i$, multiplication of the first identity by $e_1\cdots e_{j-1}$ gives
\begin{equation*}
    (\eta-j+1)m_j=-(j-1)\big(t m_{j-2}+(t-1)m_{j-1}\big),\quad 2\leq j\leq4 .
\end{equation*}
Thus $m_2=-t/(\eta-1)$ and $|m_3|+|m_4|\leq C/\eta^2$. The covariance matrix of the $e_i$ has bounded absolute row sums. The same holds for the products $e_i e_j$. Indeed, for a fixed pair, the covariance is $\Or(1)$ with itself, $\Or(1/\eta)$ with each of the $\Or(\eta)$ pairs sharing one index, and $\Or(1/\eta^2)$ with each disjoint pair.

Expanding each squared norm and using $2|\braket{u,v}|\leq\norm u^2+\norm v^2$ thus bounds its expectation by a constant times the sum of the squared norms of its vector coefficients. Since $|c-1|\leq C/\eta$ and $t$ is bounded away from zero, Cauchy-Schwarz in $j$ and \cref{lem:fc-individual} give
\begin{equation}\label{eq:fc-torus-partition}
\begin{aligned}
    \norm{(H_S-H_\ell-sI)f}^2
    &\leq C\sum_i\big(\norm{A_i f}^2+\norm{V_i f}^2\big)+C\sum_{i<j}\norm{G_{ij}f}^2\\
    &\leq C\eta^{4/3}r_f^2,
\end{aligned}
\end{equation}
where we used $\log^p(2\eta)\leq C_p\eta^{1/3}$ for fixed $p$. It is the sum of the individual squares in this estimate that allows us to improve the particle-number dependence.

\subsection{The potential seen by one electron}\label{sec:fc-screening}

To prove \cref{lem:fc-individual}, we need to understand how much each electron contributes to the energy. The stability estimate for the total energy in \cref{app:cayley-grid} alone does not give this information. We first control the minimum of the electrostatic potential after smoothing the charges on a fixed length scale. Both the smoothing and the changes in particle number below are confined to the proof. The circuit evaluates the original grid potential with the weights in \cref{eq:fc-half}.

\begin{lemma}[Minimum of the smoothed potential]\label{lem:fc-minimum}
Suppose that $\ell\geq1$, $Z_{\rm tot}=\eta\geq2$, $1\leq Z_\kappa\leq Z_{\max}$ and the periodic distance between distinct nuclei is at least $d>0$. For $q=\eta-1,\eta,\eta+1$, let $H_\ell^{(q)}$ be the periodic Hamiltonian of $q$ electrons with the same nuclear repulsion $s$ in all three cases. We work on the full fermionic space with fixed one-electron spin multiplicity, without restricting the total spin. Thus $H_\ell^{(\eta)}=H_\ell+sI$ has ground-state energy $E_\ell+s$.

Let $\tau$ be a fixed smooth nonnegative radial probability density supported in a ball of radius $r_0<\min(1,d)/16$ about the origin. For $X=(x_1,\ldots,x_q)$, define
\begin{equation}\label{eq:fc-smoothed-field}
\begin{aligned}
\phi_X(y)&=\sum_{i=1}^q(G_\ell*\tau)(y-x_i)-\sum_\kappa Z_\kappa(G_\ell*\tau)(y-R_\kappa),\\
m_*(X)&=\min_y\phi_X(y),\quad D_X(y)=1+\phi_X(y)-m_*(X).
\end{aligned}
\end{equation}
Then, with $L=\log(2\eta)$, we have
\begin{equation}\label{eq:fc-minimum}
H_\ell^{(\eta-1)}\geq (E_\ell+s-CL^p)I,\quad
\norm{m_*f}\leq C\big(\norm{(H_\ell^{(\eta)}-(E_\ell+s)I)f}+L^p\norm{f}\big)
\end{equation}
for every fermionic $f\in H^2((\mathbb T_\ell^3)^\eta)$. Here $C$ and $p$ are independent of $\eta$ and $\ell$.
\end{lemma}

\begin{proof}
The signs in \cref{eq:fc-smoothed-field} correspond to the potential energy of an additional electron. Since $G_\ell$ has mean zero, $m_*\leq0$. We compare the energy cost of adding an electron near the minimum of $\phi_X$ with the energy recovered by removing one near its maximum. We allow $C$ and $p$ to increase by fixed amounts. When a multiplier singles out electron $i$, we use the quadratic form of the same differential operator on functions antisymmetric in the other electrons.

\emph{Local estimates.} Let $n_X(y,R)$ count the electrons within distance $R$ of $y$. We first show that
\begin{equation}\label{eq:fc-local-count}
\begin{aligned}
n_X(y,R)&\leq CR(D_X(y)+R^2),\quad R\geq1,\\
|\nabla_y\phi_X(y)|&\leq CD_X(y),\quad |\nabla_X\phi_X(y)|^2\leq CD_X(y).
\end{aligned}
\end{equation}
By nuclear separation,
\begin{equation*}
\Delta_y\phi_X(y)=4\pi\left(\sum_\kappa Z_\kappa\tau(y-R_\kappa)-\sum_i\tau(y-x_i)+\frac{q-\eta}{\ell^3}\right)\leq C.
\end{equation*}
For $4R<\ell/2$, the mean value inequality applied to $D_X(z)-C|z-y|^2/6$ gives
\begin{equation*}
    \int_{B_{4R}(y)}D_X(z)\dd z\leq CR^3(D_X(y)+R^2).
\end{equation*}
Test the Poisson equation against a nonnegative smooth cutoff equal to one on $B_{2R}(y)$ and supported in $B_{4R}(y)$, with Laplacian bounded by $C/R^2$. Moving the Laplacian onto the cutoff and using $\Delta_y\phi_X=\Delta_y D_X$ gives the first estimate in \cref{eq:fc-local-count}. For larger radii it follows from $q\leq C\ell^3$ by nuclear separation and neutrality.

On a ball of fixed radius $1/8$ about $y$, the count bound gives $\norm{\Delta D_X}_{L^\infty}\leq CD_X(y)$, and the mean value inequality gives $\norm{D_X}_{L^1}\leq CD_X(y)$. The interior gradient estimate for the Poisson equation now bounds $|\nabla_y\phi_X(y)|$. For the remaining estimate, use $|\nabla(G_\ell*\tau)(z)|\leq C(1+|z|)^{-2}$ and sum over the unit ball and dyadic shells to obtain
\begin{equation*}
|\nabla_X\phi_X(y)|^2\leq C\sum_i(1+|x_i-y|)^{-4}\leq CD_X(y).
\end{equation*}
In particular $|\nabla_y\log D_X|\leq C$ and $|\nabla_Xm_*|\leq C$ almost everywhere. Indeed, $m_*$ is Lipschitz for each finite system. At a differentiability point, comparison with $\phi_X(y)$ at any fixed minimizer gives $\nabla_Xm_*=\nabla_X\phi_X(y)$, where $D_X(y)=1$.

\emph{Removing an electron.} For $q=\eta+1$, $\Delta_y\phi_X>0$ outside the electron clouds. Thus a maximum of $\phi_X$ lies within $r_0$ of some $x_i$. Since $\max_y\phi_X(y)\geq0$ and $|\nabla_y\log D_X|\leq C$, we have $\max_i D_i\geq c(1-m_*)$, where $D_i=D_X(x_i)$. Set $a=\lceil\log(2q)\rceil$ and $g_i=D_i^{a/2}/(\sum_jD_j^a)^{1/2}$. Then
\begin{equation*}
\sum_i g_i^2 D_i=\frac{\sum_iD_i^{a+1}}{\sum_iD_i^a}\geq q^{-1/a}\max_iD_i,\quad
\sum_i|\nabla_Xg_i|^2\leq CL^2.
\end{equation*}
The first inequality follows from the power mean inequality and the second by differentiating the normalized weights, since $|\nabla_X\log D_i|\leq C$ by \cref{eq:fc-local-count}, including the derivative through $x_i$. Hence $\sum_i g_i^2\phi_X(x_i)\geq (1-c)m_*-C$ for some $0<c<1$.

Let $A_i=-\Delta_{x_i}/2$ and let $V_i$ include all Coulomb interactions of electron $i$ with the other charges. As quadratic forms, $A_i+V_i\geq\phi_X(x_i)-C$. Indeed, by \cref{eq:cayley-average} the short-range corrections to the smoothed electron-electron repulsions are nonnegative. The self term is bounded, and the periodic constants sum to at most $C(q+\eta)/\ell^3$. The short-range nuclear attractions are absorbed into $A_i+C$ by the localized Hardy inequality on the disjoint nuclear balls, as in \cref{eq:cayley-local-hardy}.

For fermionic $f$, $g_i f$ is antisymmetric in all electrons other than $i$. Thus $H_\ell^{(\eta+1)}-A_i-V_i$ is bounded below by $E_\ell+s$ on $g_i f$. Summing over $i$ and subtracting the kinetic localization error $\frac12\int\sum_i|\nabla_X g_i|^2|f|^2\dd X$ gives
\begin{equation}\label{eq:fc-remove}
H_\ell^{(\eta+1)}\geq(E_\ell+s-CL^2)I+(1-c)m_*.
\end{equation}
It is important here that the coefficient of $m_*$ is strictly less than one.

\emph{Locating the minimum.} For $q=\eta-1$ or $\eta$, $\Delta_y\phi_X\leq0$ outside the nuclear balls. By the minimum principle a minimum can be chosen within $r_0$ of a nucleus. It follows that $\min_\kappa D_X(R_\kappa)\leq C$ by the bound on $|\nabla_y\log D_X|$. Let $\chi$ be a smooth cutoff equal to one on $[0,1]$ and zero on $[2,\infty)$. Set
\begin{equation*}
h_\kappa=e^{-D_X(R_\kappa)/2}\chi\left(\frac{D_X(R_\kappa)}{C_1L}\right),\quad
g_\kappa=\frac{h_\kappa}{(\sum_\nu h_\nu^2)^{1/2}},
\end{equation*}
where $C_1L$ is at least the preceding upper bound on $\min_\kappa D_X(R_\kappa)$ and $C_1\geq4$. The denominator is bounded below by a positive constant. On the support of $h_\kappa$, $|\nabla_X D_X(R_\kappa)|\leq C\sqrt L$ by \cref{eq:fc-local-count}. When the derivative falls on $\chi$, the exponential contributes at most $e^{-C_1 L/2}$. Thus $\sum_\kappa|\nabla_X g_\kappa|^2\leq CL^p$. Moreover, only $\Or(L)$ electrons lie within any fixed distance of $R_\kappa$ on the support of $g_\kappa$.

\emph{Adding an electron while preserving antisymmetry.} Fix $\kappa$ and let $v$ be a fermionic vector in the form domain supported where $D_X(R_\kappa)\leq 2C_1L$. We construct maps $T_j$ into the $(q+1)$-electron sector satisfying $\sum_j\norm{T_jv}^2=\norm{v}^2$ and
\begin{equation}\label{eq:fc-insert}
\begin{aligned}
\sum_j\braket{T_jv,H_\ell^{(q+1)}T_jv}
\leq\braket{v,H_\ell^{(q)}v}+\braket{v,m_*v}+CL^p\norm{v}^2,\\
\left|\sum_j\braket{T_jv,m_*T_jv}-\braket{v,m_*v}\right|
\leq CL^p\norm{v}^2 .
\end{aligned}
\end{equation}
In the second line $m_*$ is evaluated in the corresponding particle sector.

Let $\Omega=B(R_\kappa,2r_0)$. Take $J=\Or(L)$ strictly larger than the upper bound for the number of electrons in $\Omega$ where $D_X(R_\kappa)\leq3C_1L$. We can choose $J$ orthonormal smooth spin orbitals $u_j$ supported in $\Omega$, with $\norm{u_j}_\infty+\norm{\Delta u_j}\leq CL^p$, by rescaling a fixed bump on disjoint balls of radius comparable to $r_0J^{-1/3}$. We add the electron to the first unoccupied orbital. With the fermionic creation and annihilation operators, put
\begin{equation*}
    n_j=a^\dagger(u_j)a(u_j),\quad T_j=a^\dagger(u_j)\prod_{k<j}n_k .
\end{equation*}
The $n_j$ are commuting projections. Since $\sum_j n_j$ is bounded by the number of electrons in $\Omega$ and commutes with that number,
\begin{equation*}
    \sum_j T_j^\dagger T_j v
    =\sum_j(I-n_j)\prod_{k<j} n_k v
    =\left(I-\prod_{k=1}^J n_k\right)v=v .
\end{equation*}
This construction also applies to a superposition of different occupations.

For the potential estimates, fix the number $n$ of electrons in $\Omega$ and the exterior coordinates. We need only consider choices admitting an interior configuration in the support of $v$. Denote by $\mu$ the value of $\phi_X(R_\kappa)$ with the $n$ interior electrons omitted. On each such fiber the occupation projections act only on the interior variables. For any rearrangement of the $n$ interior positions, also after adding one more electron inside, we have $|m_*-\mu|\leq CL$. Indeed the original difference is at most $2C_1L+Cn$, and changing one interior position alters the smoothed potential uniformly by at most a constant. This proves the second estimate in \cref{eq:fc-insert} by the normalization on each fiber.

By the bound on $|\nabla_y\log D_X|$ for the original configuration, the smoothed potential of the exterior electrons and nuclei differs from $\mu$ by at most $CL$ throughout $\Omega$. Let $V_{\rm ins}(y)$ be the full interaction of an electron at $y\in\Omega$ with the other particles. Uniformly in the other interior positions, before or after insertion,
\begin{equation}\label{eq:fc-local-interaction}
\norm{V_{\rm ins}-\mu}_{L^2(\Omega)}\leq CL .
\end{equation}
Indeed the interior electrons contribute at most $C(n+1)$ in this norm. Restoring the Coulomb poles of the exterior charges involves only $\Or(L)$ nearby charges by \cref{eq:fc-local-count}, each with bounded local $L^2$ norm. The periodic constants contribute at most $C(q+\eta+1)/\ell^3$ by \cref{eq:cayley-average}.

We first work on the operator domain. The kinetic commutator with $n_j$ is bounded by $\norm{\Delta u_j}$ by the canonical anticommutation relations. For the potential commutator, write $n_j$ on each fiber as the sum of the $n$ one-coordinate projections onto $u_j$. Only interactions involving the projected coordinate enter its commutator. After subtracting $\mu$, multiplication by these interactions following the projection costs at most $CL\norm{u_j}_\infty$ in operator norm by \cref{eq:fc-local-interaction}. Taking the adjoint bounds the opposite order. Consequently $\norm{[H_\ell^{(q)},n_j]v}\leq CL^p\norm v$. The same bound holds with $n_j$ replaced by $\prod_{k<j}n_k$ by the product rule, since the projections preserve the allowed fibers and $J=\Or(L)$. The kinetic commutator was evaluated on the whole torus before fixing the exterior coordinates, so no derivatives of an indicator of $\Omega$ enter the argument.

For the creation operator itself, the kinetic commutator creates $-\Delta u_j/2$. The potential commutator inserts $u_j(y)V_{\rm ins}(y)$ and antisymmetrizes. On a fiber with $n$ electrons in $\Omega$, the creation formula on the interior variables is a signed sum over $n+1$ choices with prefactor $1/\sqrt{n+1}$. This follows by decomposing the exterior power of the one-electron space according to the numbers of electrons in $\Omega$ and its complement. After subtracting $\mu a^\dagger(u_j)$, \cref{eq:fc-local-interaction} thus bounds the potential contribution by $CL\sqrt{n+1}\norm{u_j}_\infty$ times the input norm. Together these bounds give
\begin{equation*}
    \norm{H_\ell^{(q+1)}T_jv-T_j H_\ell^{(q)}v-\mu T_jv}\leq CL^p\norm v .
\end{equation*}
Here $\mu$ depends only on the exterior coordinates and is unchanged by $T_j$. Pairing with $T_jv$, summing over $j$ and using the normalization and $|\mu-m_*|\leq CL$ proves the first estimate in \cref{eq:fc-insert}. For the form version, approximate $v$ in $H^1$ by smooth fermionic functions supported where $D_X(R_\kappa)<3C_1L$. Periodic mollification preserves antisymmetry for a permutation-invariant mollifier. The enlarged support is covered by the choice of $J$, and the finite products of orbital operators preserve $H^1$.

\emph{Conclusion.} For $q=\eta-1$ apply \cref{eq:fc-insert} to $g_\kappa f$ and use $H_\ell^{(\eta)}\geq(E_\ell+s)I$ on the outputs. Since $m_*\leq0$, summation and kinetic localization give the first bound in \cref{eq:fc-minimum}.

For $q=\eta$, take $w=(1-m_*)^{1/2}$ and $v_\kappa=g_\kappa wf$. By \cref{eq:fc-remove,eq:fc-insert},
\begin{equation*}
\begin{aligned}
c\sum_\kappa\braket{v_\kappa,(-m_*)v_\kappa}
&\leq\sum_\kappa\braket{v_\kappa,(H_\ell^{(\eta)}-(E_\ell+s)I)v_\kappa}+CL^p\norm{wf}^2\\
&\leq\Re\braket{w^2f,(H_\ell^{(\eta)}-(E_\ell+s)I)f}+CL^p\norm{wf}^2.
\end{aligned}
\end{equation*}
In the last inequality, the localization error is $\frac12\int\sum_\kappa|\nabla_X(wg_\kappa)|^2|f|^2\dd X\leq CL^p\norm{wf}^2$ by the gradient bounds above. Since $(-m_*)w^2=w^4-w^2$ and $\norm{wf}^2\leq\norm{w^2f}\norm{f}$, division by $\norm{w^2f}$ for $f\ne0$ proves the second bound in \cref{eq:fc-minimum}.
\end{proof}

\subsection{Individual electron energies and pair interactions}\label{sec:fc-individual}

\begin{proof}[Proof of \cref{lem:fc-individual}]
By homogeneity we may take $\norm f=1$. Put $L=\log(2\eta)$. By \cref{eq:cayley-torus}, $\norm{A_\ell f}\leq C(\eta+r_f)$. We first prove
\begin{equation}\label{eq:fc-torus-electron}
    \sum_i\left(\norm{A_i f}^2+\norm{V_i f}^2\right)\leq C\eta L^p r_f^2 ,
\end{equation}
where in the torus estimates $A_i=-\Delta_{x_i}/2$ and $V_i$ uses the original nuclear positions. As in the proof of \cref{lem:fc-minimum}, $p$ denotes a fixed power that can increase from line to line.

\emph{Step 1. The kinetic energy of each electron.}
Let $m_{-i}$ be the minimum in \cref{eq:fc-smoothed-field} with electron $i$ omitted. Since $G_\ell*\tau$ is uniformly bounded, $|m_{-i}-m_*|\leq C$ and $\norm{m_{-i}f}\leq CL^p r_f$ by \cref{lem:fc-minimum}. Split $V_i=V_{r,i}+V_{s,i}$, putting only the singular nuclear attractions in $V_{s,i}$ as in the proof of \cref{lem:grid-neutral}. Use a smooth cutoff equal to one on the support of the correction in \cref{eq:cayley-average} for the density $\tau$ in \cref{lem:fc-minimum}. Then
\begin{equation*}
    V_{r,i}\geq m_{-i}-C,\quad \Delta_{x_i}V_{r,i}\leq C,\quad
    \sum_i\norm{V_{s,i}f}^2\leq C(\eta+r_f).
\end{equation*}
The first bound follows from the sign of the repulsive correction and $(\eta+Z_{\rm tot})/\ell^3\leq C$. The second holds in the distributional sense since the repulsive poles contribute nonpositively and the nuclear cutoff regions are disjoint. For the last bound, apply the one-electron localized Hardy inequality from the proof of \cref{lem:grid-neutral} before summing in $i$. This gives $\sum_i\norm{V_{s,i}f}^2\leq C(\eta+\braket{f,A_\ell f})$ without the extra factor $\eta$ for the square of the total potential.

Since $m_{-i}$ is independent of $x_i$, integration by parts gives
\begin{equation*}
\begin{aligned}
    \Re\braket{A_i f,V_{r,i}f}
    &=\frac12\int V_{r,i}|\nabla_{x_i}f|^2\dd X-\frac14\langle\Delta_{x_i}V_{r,i},|f|^2\rangle\\
    &\geq\Re\braket{A_i f,(m_{-i}-C)f}-C\geq-CL^p r_f\norm{A_i f}-C.
\end{aligned}
\end{equation*}
The lower bound extends from smooth functions to $H^2$ by Hardy's inequality and density. The operator $H_\ell+sI-A_i-V_i$ acts on the other electrons and commutes with $A_i$. By \cref{eq:fc-minimum} its contribution to $\Re\braket{A_i f,(H_\ell-E_\ell I)f}$ after subtracting $E_\ell+s$ is bounded below by $-CL^p\braket{f,A_i f}$. Summing over $i$ and writing $a^2=\sum_i\norm{A_i f}^2$ gives
\begin{equation*}
    a^2\leq CL^p\big((\eta+r_f)r_f+\sqrt\eta\,r_f a+\eta\big)+C(\eta+r_f)^{1/2}a .
\end{equation*}
Young's inequality gives $a^2\leq C\eta L^p r_f^2$.

\emph{Step 2. The smoothed potential at the electrons.}
For every real Lipschitz function $g$, integration by parts gives
\begin{equation}\label{eq:fc-localize}
    \braket{gf,(H_\ell-E_\ell I)gf}
    =\Re\braket{g^2 f,(H_\ell-E_\ell I)f}+\frac12\int|\nabla_X g|^2|f|^2\dd X .
\end{equation}
Set $D_i=D_X(x_i)$ as in \cref{eq:fc-smoothed-field}. On functions antisymmetric in the electrons other than $i$, \cref{eq:fc-minimum} and $A_i+V_i\geq\phi_X(x_i)-C$ give
\begin{equation*}
    H_\ell-E_\ell I\geq D_i+m_*-CL^p .
\end{equation*}
Apply this inequality to $gf$ with $g=\sqrt{D_i}$. By \cref{eq:fc-local-count}, $|\nabla_X\sqrt{D_i}|^2\leq CD_i$. Using \cref{eq:fc-localize,eq:fc-minimum} yields
\begin{equation*}
    \norm{D_i f}^2\leq CL^p r_f\norm{D_i f},\quad
    \sum_i\norm{\phi_X(x_i)f}^2\leq C\eta L^p r_f^2.
\end{equation*}
By \cref{eq:fc-local-count} the same sum of squares bound holds for the numbers of neighbors within any fixed radius of the electrons.

\emph{Step 3. The density of electron pairs.}
For a possibly unnormalized fermionic vector $f$ set
\begin{equation*}
    J_f=\eta\norm f^2+\sum_i\norm{A_i f}^2,\quad
    \rho_f(v)=\sum_{i\ne j}\int\delta(x_i-x_j-v)|f(X)|^2\dd X.
\end{equation*}
We claim that
\begin{equation}\label{eq:fc-density}
    \sup_v\rho_f(v)\leq C J_f
\end{equation}
both on the torus and on the grid, where $d_g=\ell/(2m+1)$ and the grid delta is $d_g^{-3}$ times the indicator of zero displacement. We use the physical volume measure and its grid counterpart with weight $d_g^3$ per electron.

In terms of fermionic annihilation fields, $\rho_f(v)$ is the integral of $\norm{a(x+v)a(x)f}^2$ over $x$, summed over both spin indices. Split each field into dyadic shells of physical momenta $K=1,2,4,\ldots$, including all momenta below two in the first shell. Counting modes and applying the canonical anticommutation relations gives $\norm{a_K(x)}\leq CK^{3/2}$. By Parseval's identity, $\int\norm{a_K(x)f}^2\dd x$ is the expected occupation of the shell, bounded by $CJ_f/K^4$ since $A_i^2$ has multiplier equal to one fourth of the fourth power of the momentum magnitude. The term $\eta\norm f^2$ covers the first shell. Anticommuting the two annihilators, we can always apply the pointwise bound to the lower frequency. Consequently,
\begin{equation*}
    \sqrt{\rho_f(v)}\leq C\sqrt{J_f}\sum_K K^{-2}\sum_{Q\leq K}Q^{3/2}
    \leq C\sqrt{J_f}\sum_K K^{-1/2}\leq C\sqrt{J_f}.
\end{equation*}
Both sums are dyadic. Applying the estimate to differences of Fourier truncations gives convergence of the slices in $L^2$ uniformly in $v$, giving the claimed representative of $\rho_f$. On the grid the same calculation uses the retained modes and the volume weight $d_g^3$ in place of integration. No energy bound was used in \cref{eq:fc-density}.

\emph{Step 4. Restoring the Coulomb singularities.}
Return to normalized $f$. By Step~1, $J_f\leq C\eta L^p r_f^2$. The repulsive correction $R_\tau$ in \cref{eq:cayley-average} is at least $1/(2|x|)$ for $0<|x|\leq2a_0$, for some fixed $a_0>0$, since the smoothed kernel is bounded. Take a smooth cutoff $\xi$ equal to one on the unit ball, supported on the ball of radius two, with $0\leq\xi\leq1$. For $0<r\leq a_0$ put
\begin{equation*}
    F_i=\frac1r\sum_{j\ne i}\xi^2((x_i-x_j)/r).
\end{equation*}
Retaining the positive contribution on this support in Step~2 gives $H_\ell-E_\ell I\geq c F_i+m_*-CL^p$ on the same space. The gradient of the Euclidean norm of a vector of functions is bounded by the Euclidean norm of their gradients. Thus
\begin{equation*}
    \sum_i\int|\nabla_X\sqrt{F_i}|^2|f|^2\dd X
    \leq Cr^{-3}\int_{|v|\leq2r}\rho_f(v)\dd v\leq C J_f .
\end{equation*}
Applying \cref{eq:fc-localize} with $g=\sqrt{F_i}$ and summing over $i$ gives
\begin{equation*}
    \sum_i\norm{F_i f}^2\leq CL^p r_f\sqrt\eta\left(\sum_i\norm{F_i f}^2\right)^{1/2}
    +CJ_f\leq\frac12\sum_i\norm{F_i f}^2+C\eta L^p r_f^2.
\end{equation*}
The correction on each shell $r/2<|x_i-x_j|\leq r$, summed over $j$, is bounded by $2F_i$. Sum the norms over dyadic shells from $a_0$ down to the first radius $r_*\leq1/\eta$. This costs at most $\Or(L)$ in the norm. Below $r_*$, Cauchy-Schwarz in $j$ and \cref{eq:fc-density} give
\begin{equation*}
    \sum_i\norm{\sum_{j\ne i}\frac{\mathbf1_{\{|x_i-x_j|\leq r_*\}}}{|x_i-x_j|}f}^2
    \leq\eta\int_{|v|\leq r_*}\frac{\rho_f(v)}{|v|^2}\dd v\leq C J_f .
\end{equation*}
The remaining correction outside radius $a_0$ is bounded by a constant times the neighbor count in Step~2. The attractive corrections satisfy the localized Hardy bound of Step~1. Together with Step~2 this proves \cref{eq:fc-torus-electron}.

\emph{Step 5. The sum over pairs.}
For distances at most one, \cref{eq:fc-density} gives
\begin{equation*}
    \sum_{i<j}\norm{\mathbf 1_{\{|x_i-x_j|\leq1\}}G_{ij} f}^2
    \leq C J_f \int_{|v|\leq1}|v|^{-2}\dd v\leq C\eta L^p r_f^2 .
\end{equation*}
For the remaining pairs use the local count in \cref{eq:fc-local-count}. For dyadic $1\leq R\leq\eta^{1/3}$, we have pointwise
\begin{equation*}
    \sum_{j:\,R<|x_i-x_j|\leq 2R}|G_{ij}|^2
    \leq C R^{-2}n_X(x_i,2R)\leq C(D_i/R+R).
\end{equation*}
The sum over these shells is bounded by $C(D_i+\eta^{1/3})$. All distances greater than $\eta^{1/3}$ together contribute at most $C\eta^{1/3}$ per electron. By Step~2, $\sum_i\braket{f,D_i f}\leq C\eta L^p r_f$. This gives the second bound in \cref{eq:fc-individual}, since $\eta L^p\leq C_p\eta^{4/3}$.
\end{proof}

\subsection{Passage from the continuous torus to the grid}\label{app:fc-grid}

\begin{proof}[Proof of \cref{lem:fc-fluctuation}]
It remains to transfer \cref{eq:fc-torus-partition} to the grid. To keep the cutoff $\Lambda_m\geq C_{\rm grid}\eta^4$, we sum the squared errors over pairs before applying Cauchy-Schwarz. We identify a fermionic grid vector $f$ with its trigonometric interpolant. This identification preserves antisymmetry since every electron has the same set of Fourier modes. In addition to \cref{eq:fc-density}, we use the analogous bound for the electron-nucleus terms,
\begin{equation}\label{eq:fc-nuclear-density}
    \sup_v\sum_{i,\kappa}\int\delta(x_i-R'_\kappa-v)|f(X)|^2\dd X\leq C J_f ,
\end{equation}
on the torus whenever the centers $R'_\kappa$ have periodic separation at least $d/2$, and on the grid for rounded centers and grid displacements. Indeed, for fixed $i$ and fixed remaining coordinates, apply the local $H^2$ bound on point values in disjoint balls of fixed radius about $R'_\kappa+v$. Summing over $\kappa$ and integrating the remaining variables gives a bound by $C(\norm f^2+\norm{A_i f}^2)$. On the grid the same argument applies to the interpolant, since the sum over the remaining coordinates agrees with the integral by Fourier orthogonality. This proves \cref{eq:fc-nuclear-density}. By our choice of $C_{\rm grid}$ the separation condition holds along the straight paths from the nuclear positions to their rounded values, taking the shortest periodic displacements.

Let $G_*$ be the truncated kernel in Step~1 of the proof of \cref{lem:grid-spatial}. With physical volume measure, the estimates there read
\begin{equation*}
    \int|G_\ell-G_*|^2\dd v+d_g^3\sum_{v\ {\rm on\ the\ grid}}|G_\ell(v)-G_*(v)|^2\leq C/\Lambda_m,\quad
    \int|\nabla G_*|^2\dd v\leq C\Lambda_m .
\end{equation*}
The collision convention applies to the grid sum. Multiplying the squared kernel errors by the densities in \cref{eq:fc-density,eq:fc-nuclear-density} bounds the sum of the squared errors acting on $f$ by $CJ_f/\Lambda_m$. For the smooth kernel, we first translate the nuclei on the continuous torus from the original to the rounded positions. This contributes at most $Cd_g^2J_f\int|\nabla G_*|^2\dd v\leq CJ_f/\Lambda_m$ to the same sum. This follows by integrating the gradient along the paths and applying Cauchy-Schwarz and \cref{eq:fc-nuclear-density} at each intermediate set of centers.

It remains to compare each smooth product with the interpolant of its grid values, using the rounded centers in both. As in Step~3 of the proof of \cref{lem:grid-spatial}, only input modes with kinetic energy at least $c\Lambda_m^2$ can contribute to this difference. Since $\norm{G_*}_\infty\leq C\Lambda_m$, the error is at most $C\norm{A_M f}/\Lambda_m$ per pair. All pair coefficients in \cref{eq:fc-half} are bounded uniformly. Applying Cauchy-Schwarz to the sum over $\Or(\eta^2)$ pairs therefore gives, for the full and the partitioned Hamiltonians,
\begin{equation}\label{eq:fc-grid-transfer}
    \norm{H_M f-(H_\ell+sI)f}+\norm{H_{\rm half}f-H_S f}
    \leq C\left(\frac{\eta\sqrt{J_f}}{\sqrt{\Lambda_m}}
        +\frac{\eta^2}{\Lambda_m}\norm{A_M f}\right).
\end{equation}
Only the input $f$ needs to be fermionic in this estimate. Here $J_f\leq\eta\norm f^2+\norm{A_M f}^2$ by positivity and commutativity of the kinetic terms. Put $R_f=\norm{(H_M-E_MI)f}+\norm f$. By \cref{lem:grid-neutral}, $\norm{A_M f}\leq C\eta R_f$. Hence the right-hand side of \cref{eq:fc-grid-transfer} is at most $C R_f$ when $\Lambda_m\geq C_{\rm grid}\eta^4$.

We also need $|E_M-(E_\ell+s)|\leq C$ to compare the two energy residuals. For the lower bound on $E_M$ apply \cref{eq:fc-grid-transfer} to a normalized grid ground state. For the upper bound use the Fourier truncation $g_m$ of a normalized torus ground state $g$ as in the proof of \cref{lem:grid-neutral}. There $\norm{g_m}\geq1/2$, $\norm{A_M g_m}\leq C\eta$ and
\begin{equation*}
    \left|\braket{g_m,(H_\ell-E_\ell I)g_m}\right|
    \leq\norm{V_\ell g_m}\norm{g-g_m}\leq C\eta^4/\Lambda_m^2 .
\end{equation*}
For $g_m/\norm{g_m}$ we bound $J_f$ directly by $C\eta^2$ using $\norm{A_M g_m}\leq C\eta$. Thus \cref{eq:fc-grid-transfer} and the variational principle give $E_M\leq E_\ell+s+C$.

It follows that $r_f\leq C R_f$. Combining \cref{eq:fc-grid-transfer,eq:fc-torus-partition}, we obtain
\begin{equation*}
    \norm{(H_{\rm half}-H_M)f}
    \leq \norm{(H_S-H_\ell-sI)f}+C R_f
    \leq C\eta^{2/3}R_f ,
\end{equation*}
as claimed.
\end{proof}

\subsection{Comparison of spectral weights for fermionic Cayley splitting}\label{app:fc-comparison}

We prove \cref{eq:comparison} for the operators in \cref{eq:fc-unitary,eq:fc-filter} and the scale $b_h$ in \cref{eq:fc-scale}. We follow \cref{app:comparison} with $G=I+iV_E/b_h$ and $D_E=b_h(I-U_E)/(2i)$. Here \cref{eq:fc-local} bounds $V_E$ directly in terms of $H_M-EI$, so we do not need $|E|\leq R_h$.

For $Pf=f$, \cref{eq:fc-compression,eq:fc-filter} give
\begin{equation*}
    (G-F_E)f=\frac{i}{b_h}\big(F_E(H_M-EI)f+(I-F_E)V_E f\big).
\end{equation*}
Both $F_E$ and $I-F_E$ are contractions. Thus \cref{eq:fc-local} gives \cref{eq:cayley-difference} with $C,R,b$ replaced by $\beta,R_h,b_h$. For the lower bound we use the projected identity
\begin{equation*}
    PG^\dagger F_E=P-\frac{i}{b_h}(H_M-EI)F_E,
\end{equation*}
which follows from $P V_E P=[H_M-EI-\lambda(A_M-EI)]P$. In particular, at $E=E_M$ its adjoint gives $F_{E_M}^\dagger G\psi_0=\psi_0$, so the kinetic filter retains the ground-state overlap as before. On the near energy window the error is at most $h/b_h$, without inverting $F_E$ outside the fermionic space. Thus the loss in the lower bound of \cref{eq:comparison} is at most $(6\beta R_h+3\beta h+3h)/b_h\leq\gamma/16$. For the upper bound the restricted inverse in \cref{eq:cayley-inverse} takes values in the fermionic space, so \cref{eq:fc-identity} applies directly. Since $3h\leq R_h$, the bound $\gamma/(96h)$ in \cref{eq:cayley-inverse} is unchanged. This proves the claim.

\subsection{A coherent test of antisymmetry}\label{app:fc-sorting}

We implement the kinetic phase in \cref{eq:fc-unitary} using reversible sorting as in fermionic state preparation~\cite{BerryKieferovaSchererEtAl2018}. The uniform average of all signed permutations is the orthogonal projection $P$ onto the fermionic subspace.

Prepare $\eta$ independent uniform $r$-bit keys in superposition, sort them reversibly and record the swaps. Apply the recorded permutation to the electron registers, including spin, with a factor $-1$ for every transposition. Undo the sorting on the keys and the record alone, then undo the key preparation. Denote this unitary by $W$ and the isometry adjoining the clean workspace by $J$. Conditional on distinct keys, the sorting permutation is uniform. Hence
\begin{equation*}
    J^\dagger WJ=(1-q)P+qD,\quad \norm D\leq1,\quad
    q\leq\binom{\eta}{2}2^{-r},
\end{equation*}
where $q$ is the collision probability. Every signed permutation fixes every fermionic vector, even on collisions. Thus $WJf=Jf$ for $Pf=f$, whereas $\norm{J^\dagger WJf}\leq q\norm f$ for $Pf=0$.

After $W$, apply $\mathcal C(\lambda(A_M-EI))$ on the all-zero workspace branch and $-I$ otherwise, then apply $W^\dagger$. On fermionic inputs this implements $U_A$ exactly with ideal arithmetic. On the orthogonal complement the difference from $-I$ has norm at most $2q$ on clean inputs. The same bound holds for the adjoint and controlled queries. Use a reversible sorting network with $\Or(\eta\log^2(2\eta))$ comparators and take $r=\lceil\log_2(4\eta^2/\epsilon_{\rm op})\rceil$, so $2q\leq\epsilon_{\rm op}/4$. Each swap acts on registers of $\Or(r+\log M)$ bits. We allocate the remaining $3\epsilon_{\rm op}/4$ to the basis changes, arithmetic and phase rotations as in \cref{sec:cayley-phases}. Since all weights in \cref{eq:fc-half} are bounded and $b_h\geq1$, the resulting cost per controlled query is
\begin{equation*}
    \Or\!\left(\eta\polylog\frac{2\eta M}{\epsilon_{\rm op}}\right).
\end{equation*}
In the telescoping argument of \cref{sec:cayley-total}, put the ideal operations to the right of each difference. The workspace is then clean at the input to that difference.

\end{document}